\documentclass{style/nseJournal}

\usepackage{tikz}
\usetikzlibrary{shapes.geometric, arrows.meta, positioning}

\usepackage{booktabs}
\usepackage{amssymb}
\usepackage{placeins}   

\AtBeginDocument{%
  \hypersetup{bookmarksnumbered=true}%
  \captionsetup{justification=centering,singlelinecheck=false}%
}

\begin{document}

\title{TAIHANG: A Newly Developed 3-D Multi-physics Fully-coupled Analysis Platform for High-Temperature Gas-cooled Reactors}

\makeatletter
\def\@authors{Lixun Liu$^{\text{a}}$, Han Zhang$^{\ast,}$$^{\text{a}}$, Yingjie Wu$^{\text{a}}$, Jiong Guo$^{\text{a}}$, and Fu Li$^{\text{a}}$}
\def\@affiliations{\tabularnewline\tabularnewline$^{\text{a}}$Institute of Nuclear and New Energy Technology (INET), \\ Key Laboratory of Advanced Reactor Engineering and Safety, \\ Ministry of Education, Tsinghua University Beijing 100084, China}
\def\@correspondingEmail{han-zhang@mail.tsinghua.edu.cn}
\makeatother

\addKeyword{Pebble-bed HTGR}
\addKeyword{Multi-physics coupling}
\addKeyword{Multi-scale coupling}
\addKeyword{Multi-component coupling}
\addKeyword{Jacobian-Split Newton-Krylov}
\addKeyword{Nonlinear elimination}
\addKeyword{Code verification}

\titlePage

\begin{abstract}
TAIHANG is a self-developed 3-D multi-physics fully-coupled analysis platform for pebble-bed high-temperature gas-cooled reactors (HTGRs) in INET, tsinghua university. It adopts the Jacobian-Split Newton-Krylov (JSNK) method as its foundational numerical framework, treating multi-physics, multi-scale, and multi-component coupling within a single unified nonlinear system. Key newly developed
numerical features include a globally convergent modified Newton method with Rayleigh quotient positivity preservation and backtracking line search, an equivalent low-order nonlinear elimination (NLE-EL) method that resolves the accuracy-efficiency trade-off in multi-batch pebble temperature elimination, and multiplicative acceleration via adaptive time stepping and Jacobian lagging. A layered software architecture with a unified abstract physics-solver interface separates physical modeling from numerical solution, supporting both 2-D $(r,z)$ and 3-D $(r,z,\theta)$ cylindrical geometry as well as future multi-circuit and multi-module plant configurations. The platform's physical models mirror those of the industry-standard TINTE code, ensuring engineering-grade fidelity. Comprehensive code-to-code verification against TINTE demonstrates near-identical results: steady-state $k_{\mathrm{eff}}$ agrees to $-0.002$\,pcm, all field maxima differ by less than $10^{-3}$\,\%, and transient histories match across control rod withdrawal, loss of heat sink, and DLOFC scenarios. Against the reference code, TAIHANG is faster, more robust and more capable.
At matched time steps on a single core, a control rod withdrawal transient completes 10--11$\times$ faster while reducing the peak fuel kernel temperature error by 1.7--4.4$\times$; at matched accuracy the advantage is 20--34$\times$.
On a loss-of-forced-cooling transient with natural circulation and tightly coupled temperature and flow fields, the reference code fails to converge, whereas TAIHANG completes it.
A 3-D core model resolving 30 discrete control rod channels and 30 cold helium channels captures the azimuthal asymmetry induced by the heterogeneous channel layout and by the withdrawal of a single control rod. The platform provides a unified computational framework supporting the design, safety analysis, and licensing of current and future pebble-bed HTGR systems.
\end{abstract}

\section{Introduction}\label{sec:introduction}

Pebble-bed High-Temperature Gas-cooled Reactors (HTGRs) are a Generation-IV nuclear technology distinguished by inherent safety, online refueling, and high-temperature process heat capability suitable for hydrogen production and industrial applications.
China has constructed the 10\,MW\textsubscript{th} HTR-10 test reactor and the 200\,MWe HTR-PM demonstration plant---the world's first operational pebble-bed HTGR nuclear power station.
Loss-of-cooling tests at the HTR-PM plant have experimentally confirmed that pebble-bed HTGRs can survive a complete loss of forced cooling with the fuel kernel temperature remaining below the regulatory limit~\cite{zhang_loss_2024}. This milestone demonstrates the technology's maturity. It also highlights the computational challenge that remains: the underlying phenomena are strongly nonlinear and tightly coupled, so predicting whole-plant behavior across the full spectrum of normal and accident conditions is correspondingly demanding.

The development trend for commercial HTGR plants is the ``multi-module with one turbine'' configuration: multiple independent Nuclear Steam Supply System (NSSS) modules, each comprising a reactor core, a steam generator (SG), a helium circulator, and connecting gas ducts, supply steam to a single turbine-generator set through a shared feedwater heating system.
The coupled system of an HTGR plant is characterized by five nested levels of coupling that a comprehensive simulation platform must address:

\begin{enumerate}
\item \textbf{Multi-physics coupling:} the neutron field, pebble bed temperature and helium temperature fields, velocity and pressure fields, and chemical corrosion with multi-component gas transport are tightly coupled within each reactor core.
\item \textbf{Multi-scale coupling:} the TRIstructural ISOtropic (TRISO) coated fuel particle (mm scale), multi-batch fuel pebbles (cm scale), and heterogeneous pebble-bed core (m scale) interact through heat transfer and neutronics, with pebbles of different batches coupled to one another by radiative exchange at their outer surfaces and with continuous online refueling linking the batch residence times to the core-wide power history. The peak TRISO fuel kernel temperature is the quantity tracked against the regulatory safety limit in both steady-state and transient analyses.
\item \textbf{Multi-component coupling:} the reactor core, helium circulator, safety valves, and steam generator, form a connected primary circuit network with component-level mass, momentum, and energy exchange.
\item \textbf{Multi-circuit coupling:} the primary and secondary circuits are coupled through the steam generator, with heat transfer across the circuit boundary governing the energy conversion from nuclear heat to turbine work.
\item \textbf{Multi-module coupling:} multiple NSSS modules are connected to a shared turbine-generator and feedwater system---the defining architecture of the HTR-PM600 (High-Temperature gas-cooled Reactor Pebble-bed Module, 600 MWe) commercial HTGR plant~\cite{zhang_htrpm600_2022}.
\end{enumerate}

\begin{figure}[h!]
	\centering
	\includegraphics[width=\textwidth]{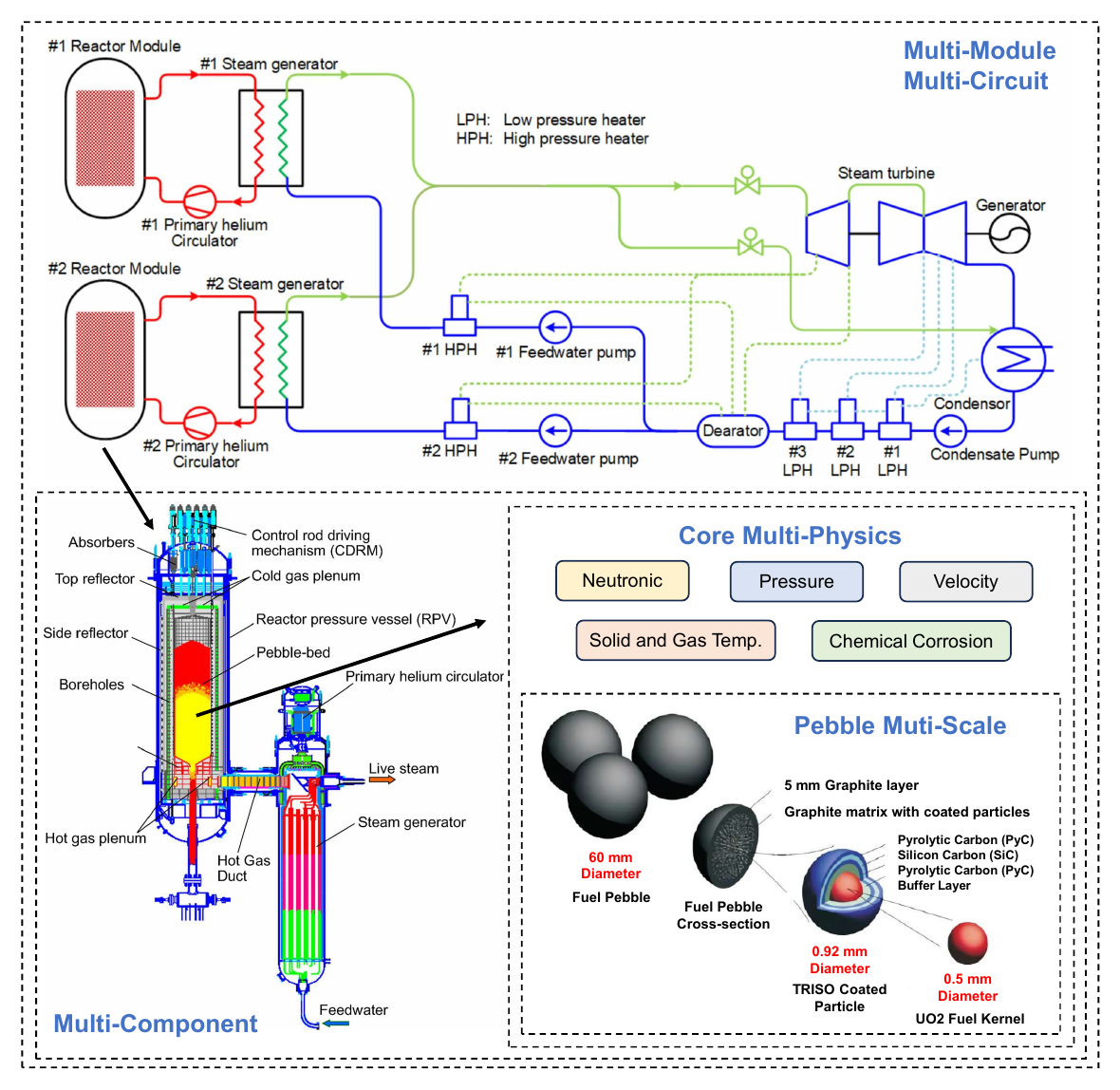}
	\caption{Hierarchical five-level coupling architecture of HTGR plants, spanning multi-scale fuel pebble physics, multi-physics core coupling, multi-component primary circuit, multi-circuit heat exchange, and multi-module plant configuration.}
	\label{fig:coupling-hierarchy}
\end{figure}

These five levels are hierarchical (Fig.~\ref{fig:coupling-hierarchy}): each level introduces additional physical interactions, degrees of freedom, and numerical stiffness.
Traditional operator-split (Picard-type) approaches that solve individual physics fields sequentially can handle isolated coupling levels but degrade in convergence or diverge under strong cross-level feedback.
A unified \textbf{fully-coupled computational platform} that treats multiple coupling levels within a single nonlinear system is therefore essential for credible safety analysis and design optimization of multi-module HTGR plants.

Existing simulation codes for pebble-bed HTGRs span several institutions and decades.
The dominant lineage originates at Forschungszentrum Jülich (Germany): the THERMIX code~\cite{chen_benchmark_2009} established 2-D R-Z thermal-hydraulics with point kinetics; its successor TINTE~\cite{gerwin_tinte_2009} added 2-group neutron diffusion, a multi-batch fuel pebble model with intra-pebble radial temperature resolution and particle overheating, non-local heat release, decay heat, and chemical corrosion.
Extensively validated against AVR experiments, TINTE remains the established reference code for pebble-bed HTGR analysis.
However, TINTE adopts an operator-splitting coupling strategy: each physics field is solved to convergence internally, but the neutronics and thermal-hydraulics fields are not iterated to mutual consistency within a time step---and is restricted to 2-D R-Z geometry.
Its 3-D extension, MGT-3D~\cite{shi_extension_2015}, retains the same operator-split architecture and lacks domain-decomposition parallel computing, limiting its modeling scale.

In the United States, the MOOSE multi-physics framework~\cite{permann_moose_2020} has been applied to HTGR analysis through coupled SAM/Griffin models~\cite{ooi_modeling_2022,ooi_coupled_2023}.
SAM provides 2-D core thermal-hydraulics with 1-D/0-D primary circuit components, while Griffin handles neutronics; coupling is achieved through Picard iteration via the MOOSE MultiApps system.
Although MOOSE offers a modular platform, it was not designed for HTGR-specific physics: it lacks a detailed multi-batch fuel pebble model with intra-pebble radial temperature resolution, has no non-local heat release capability, and does not include steam generator secondary-side phase change; its coupling is limited to the primary circuit.
At Tsinghua University, the engineering simulation system for HTR-PM~\cite{sui_engineering_2014} operate under real-time constraints with low-fidelity, operator-split models.
The recently developed DAYU3D code~\cite{zhang_dayu3d_2026} achieves 3-D thermal-hydraulic simulation of HTGRs with multi-batch pebble modeling, but is thermal-only---neutronics is provided through one-way input-file coupling, and the Picard-iteration coupling is limited to the core region.
Other codes---ATTICA3D + TORT-TD (IKE Stuttgart)~\cite{seubert_torttd_2012}, NECP-Panda (Xi'an Jiaotong)~\cite{wu_necp_panda_2024}, and PHANTOM-SN + OPERA (TU Delft)~\cite{van_den_berg_phantom_2025}---each address subsets of the coupling problem, but all employ operator-split or Picard-iteration strategies.

A central gap emerges: no existing code combines (a) a fully-coupled, Newton-based simultaneous solution, avoiding the inefficiency and the stability limits of operator-split and Picard coupling; (b) native 3-D geometry, which resolves finer physical phenomena; (c) a multi-batch fuel pebble model with intra-pebble temperature resolution, which tracks the hottest kernel rather than a batch-averaged value; (d) primary circuit components with full implicit coupling, so that loop-wide behavior is solved together with the core; (e) an extensible architecture capable of accommodating multi-module plant configurations, as the multi-module trend requires.
Every existing code compromises on at least two of these five dimensions.

TAIHANG is a self-developed platform that directly addresses this gap.
It adopts the Jacobian-Split Newton-Krylov (JSNK) method~\cite{liu_jacobian_2025} as its foundational numerical algorithm, establishing a general, efficient coupling framework that treats multi-physics, multi-scale, and multi-component coupling within a \textbf{single unified nonlinear system}.
All fields across the coupled system are solved simultaneously rather than sequentially.
By converging all physics fields simultaneously, the fully-coupled approach eliminates operator-splitting errors entirely. This enables accurate whole-plant predictions and reduces the unnecessary safety margins that accumulate from decoupled conservative assumptions.

The platform's modular architecture (Section~\ref{sec:framework}) is designed for extensibility.
This paper presents and rigorously verifies coupling levels 1 through 3 (multi-physics, multi-scale, multi-component) in Section~\ref{sec:verification}.
Levels~4 (multi-circuit) and~5 (multi-module) are implemented in the code base and handled by the same coupling framework. Their physical models await the rigorous verification presented here for levels~1--3 and will be reported separately.
Beyond HTGR applications, the architecture supports extension to Very-High-Temperature Gas-cooled Reactors (VHTGR), nuclear-hydrogen-electricity-heat cogeneration plants, and other advanced energy systems.
New physics modules plug into the same abstract solver interface without re-engineering the coupling framework, substantially shortening the development cycle for next-generation simulation tools.

This paper is a comprehensive methodology paper that presents the mathematical foundation, solution methodology, software architecture, and verification of the TAIHANG platform.
Section~\ref{sec:models} formulates the mathematical and physical models: multi-group neutron diffusion, core thermal-hydraulics, heterogeneous multi-batch fuel pebble heat transfer, primary circuit component models, and transient boundary control.
Section~\ref{sec:methodology} describes the coupling solving methodology: spatial-temporal discretization forming a unified nonlinear system, the JSNK solution framework, stabilization and acceleration techniques (backtracking line search, sequential field initialization, nonlinear elimination variants for multi-batch pebbles, adaptive time stepping and Jacobian lagging), and convergence criteria.
Section~\ref{sec:architecture} presents the layered software architecture, the unified abstract physics-solver interface, and the extensible coupling framework, together with the capabilities implemented in the current version.
Section~\ref{sec:verification} provides code-to-code verification against TINTE (steady-state, control rod withdrawal, loss of heat sink, and DLOFC transients), a numerical performance evaluation quantifying the JSNK framework and multiplicative acceleration mechanisms, and a 3-D capability demonstration via an asymmetric single-rod withdrawal transient on a model featuring 30 discrete control rod and helium channels.
Section~\ref{sec:conclusion} summarizes the contributions and outlines future work.

\section{Mathematical and Physical Models}\label{sec:models}

This section formulates the governing equations and constitutive relations for each physical domain simulated by TAIHANG: neutronics (§\ref{sec:neutronic}), core thermal-hydraulics (§\ref{sec:thermal-hydraulic}), heterogeneous multi-batch pebble heat transfer (§\ref{sec:pebbles-temp}), primary circuit components (§\ref{sec:primary-circuit}), and transient boundary control ramps (§\ref{sec:boundary-control}). The models presented here constitute the physics layer of the TAIHANG platform, providing the unknown variables, residual functions, and Jacobian sparsity patterns that the coupling-solving framework of Section~\ref{sec:methodology} assembles into a unified nonlinear system.

\subsection{Neutronic Model}\label{sec:neutronic}
\subsubsection{Neutron Diffusion Equation}\label{sec:diffusion}
The time-dependent multi-group neutron diffusion equation is expressed as:
\begin{equation}\label{eq:diffusion}
\frac{1}{v_g}\frac{\partial\phi_g}{\partial t}=
\nabla\cdot D_g\nabla\phi_g-\Sigma_{r,g}\phi_g
+\sum_{g'=1}^{G}\Sigma_{s,g'\rightarrow g}\phi_{g'}
+(1-\beta)\chi_g\sum_{g'=1}^{G}\nu\Sigma_{f,g'}\phi_{g'}
+\chi_g\sum_{i=1}^{6}\lambda_iC_i
\end{equation}
where $\phi_g$ is the neutron flux in energy group $g$, $v_g$ is the neutron velocity, $D_g$ is the diffusion coefficient, $\Sigma_{r,g}$ is the removal cross-section, $\Sigma_{s,g'\rightarrow g}$ is the scattering cross-section from group $g'$ to $g$, $\nu\Sigma_{f,g'}$ is the neutron production cross-section, $\chi_g$ is the fission spectrum, $\beta$ is the total delayed neutron fraction, $\beta_i$ and $\lambda_i$ are the delayed neutron fraction and decay constant of precursor group $i$, $C_i$ is the precursor concentration.

The concentration of delayed neutron precursors is governed by the following equation:
\begin{equation}\label{eq:precursor}
\frac{\partial C_i(t)}{\partial t}=
\beta_i\sum_{g'=1}^{G}\bigl(\nu\Sigma_{f,g'}\phi_{g'}\bigr)
-\lambda_i C_i(t)
\end{equation}

To rigorously eliminate the numerical stiffness associated with the widely varying decay constants $\lambda_i$ during transient analysis, an analytical integration approach is adopted within each temporal interval $\Delta = t_{n+1} - t_n$. For brevity, the total fission production rate at time node $t$ is defined as:
\begin{equation}\label{eq:production-rate-def}
P(t) = \sum_{g'=1}^{G}\nu\Sigma_{f,g'}\phi_{g'}(t)
\end{equation}

By assuming that $P(t)$ varies linearly over the interval $\Delta$ (from $P_n$ to $P_{n+1}$), Eq.~\eqref{eq:precursor} can be integrated analytically across the time step. This yields the condensed explicit formulation for the terminal precursor concentration $C_{i, n+1}$:
\begin{equation}\label{eq:precursor-end}
\lambda_i C_{i, n+1} = \beta_i P_{n+1} + \left(\lambda_i C_{i,n} - \beta_i P_n\right)e^{-\lambda_i\Delta} - \beta_i \frac{P_{n+1} - P_n}{\lambda_i\Delta}\left(1 - e^{-\lambda_i\Delta}\right)
\end{equation}

Correspondingly, the time-averaged precursor concentration over the step, defined as $\overline{C}_i = \frac{1}{\Delta}\int_{t_n}^{t_{n+1}} C_i(t)\,dt$, directly enters the active source term of the primary multi-group neutron diffusion equation~\eqref{eq:diffusion}. Its closed-form expression is evaluated analytically as:
\begin{equation}\label{eq:precursor-mean}
\lambda_i\overline{C}_i = \lambda_i C_{i,n} \frac{1 - e^{-\lambda_i\Delta}}{\lambda_i\Delta}
+ \beta_i P_n \left[ \frac{1}{2} + \frac{e^{-\lambda_i\Delta} - \frac{1-e^{-\lambda_i\Delta}}{\lambda_i\Delta}}{\lambda_i\Delta} \right]
+ \beta_i P_{n+1} \left[ \frac{1}{2} - \frac{1 - \frac{1-e^{-\lambda_i\Delta}}{\lambda_i\Delta}}{\lambda_i\Delta} \right]
\end{equation}

By substituting this analytical expression of $\overline{C}_i$ from Eq.~\eqref{eq:precursor-mean} directly back into the time-dependent diffusion equation~\eqref{eq:diffusion}, the spatial precursor distributions are implicitly tied to the current neutron flux field via $P_{n+1}$. This eliminates the precursor concentrations from the global system, reducing both dimensionality and numerical stiffness.

For steady-state calculations the time derivatives vanish. A time-independent solution exists only when the fission source is scaled by the effective multiplication factor $k_{\mathrm{eff}}$, which turns the balance into a standard eigenvalue problem. Scaling the fission production rate by $1/k_{\mathrm{eff}}$ and setting $\partial C_i/\partial t = 0$ in Eq.~\eqref{eq:precursor} gives the equilibrium concentration of delayed neutron precursors:
\begin{equation}\label{eq:precursor-steady}
\lambda_i C_{i} = \beta_i P = \frac{\beta_i}{k_{\mathrm{eff}}}\sum_{g'=1}^{G}\nu\Sigma_{f,g'}\phi_{g'}
\end{equation}

By substituting the steady-state precursor balance from Eq.~\eqref{eq:precursor-steady} into the steady-state diffusion balance and utilizing the identity $\sum_{i=1}^{6}\beta_i = \beta$, the delayed fission source couples linearly with the prompt fission source. This elimination removes the explicit precursor dependency, yielding the classic steady-state eigenvalue formulation:
\begin{equation}\label{eq:steady}
\nabla\cdot D_g\nabla\phi_g-\Sigma_{r,g}\phi_g
+\sum_{g'=1}^{G}\Sigma_{s,g'\rightarrow g}\phi_{g'}
+\frac{\chi_g}{k_{\mathrm{eff}}}\sum_{g'=1}^{G}\nu\Sigma_{f,g'}\phi_{g'}=0
\end{equation}

The global power constraint, which couples the neutronic solution to the prescribed thermal power, is expressed as:
\begin{equation}\label{eq:power}
\iiint_{V} \dot{q}_{\mathrm{nuc}}^{\prime\prime\prime}\,\mathrm{d}V - P_{\mathrm{target}} = 0
\end{equation}
where $\dot{q}_{\mathrm{nuc}}^{\prime\prime\prime}$ represents the nuclear power density in each macro mesh cell (W/m$^3$), as defined in Section~\ref{sec:heat-production}. For steady-state calculations, $P_{\mathrm{target}} = P_{\mathrm{th}}$ is the prescribed total thermal power of the reactor (W). For transient power-ramp scenarios, $P_{\mathrm{target}}(t)$ becomes a time-dependent target, and the nuclear power density $\dot{q}_{\mathrm{nuc}}^{\prime\prime\prime}(k_t, \phi, \Sigma_{\mathrm{f}})$ depends implicitly on the instantaneous multiplication factor $k_t$. Under these conditions, Eq.~\eqref{eq:power} serves as the governing constraint that determines $k_t$ at each time step within the Newton-Krylov framework (Section~\ref{sec:boundary-control}).

\subsubsection{Boundary Conditions for Neutron Diffusion}\label{sec:bc}

The neutron diffusion equations are closed by the following boundary conditions in cylindrical coordinates $(r, \theta, z)$:

\paragraph{Radial:} Reflective at the central axis ($r = 0$): $\partial\phi/\partial r|_{r=0} = 0$. Vacuum at the outer periphery ($r = R$) to simulate leakage through the radial reflector.

\paragraph{Axial:} Vacuum conditions at the top and bottom boundaries ($z = 0$, $z = Z$), treating the surroundings as a non-reentrant domain.

\paragraph{Azimuthal:} Vacuum for sector-symmetric models; periodic ($\phi(\theta) = \phi(\theta + 2\pi)$) for full $360^\circ$ core representations.

Vacuum boundaries are implemented via the extrapolated boundary method, which assumes the flux extrapolates to zero at a distance $\lambda_{\mathrm{extrap}}$ beyond the physical surface:

\begin{equation}\label{eq:vacuum-bc}
\phi(r_{\mathrm{surface}}, t) + \lambda_{\mathrm{extrap}} \left. \frac{\partial\phi}{\partial\mathbf{n}} \right|_{r_{\mathrm{surface}}} = 0
\end{equation}

where $\mathbf{n}$ is the outward normal. For an unreflected medium, $\lambda_{\mathrm{extrap}}$ is proportional to the transport mean free path:

\begin{equation}\label{eq:extrap-length}
\lambda_{\mathrm{extrap}} = 0.7104\,\Sigma_{\mathrm{tr}}^{-1} = 2.1312\,D
\end{equation}

where $\Sigma_{\mathrm{tr}}$ is the macroscopic transport cross-section and $D$ is the diffusion coefficient.

\subsubsection{Neutron Poisons Model}\label{sec:poisons}
\begin{figure}[h!]
\centering
\includegraphics[width=0.5\textwidth]{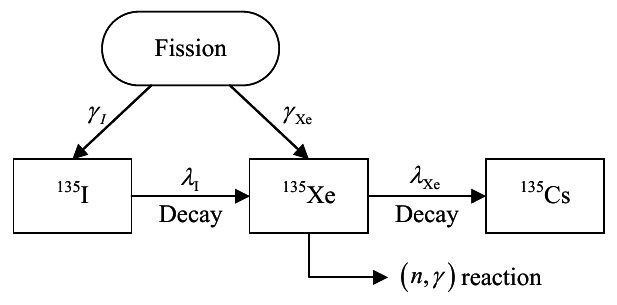}
\caption{Simplified decay chain of $^{135}\mathrm{Xe}$.}
\label{fig:xe-chain}
\end{figure}

Fission products such as $^{135}\mathrm{Xe}$ and $^{149}\mathrm{Sm}$ act as neutron poisons, parasitically absorbing neutrons and shifting the core reactivity balance. TAIHANG tracks four poison chains: $^{135}\mathrm{I} \rightarrow {}^{135}\mathrm{Xe}$, $^{149}\mathrm{Pm} \rightarrow {}^{149}\mathrm{Sm}$, $^{151}\mathrm{Pm} \rightarrow {}^{151}\mathrm{Sm}$, and $^{157}\mathrm{Eu} \rightarrow {}^{157}\mathrm{Gd}$. Taking $^{135}\mathrm{Xe}$ as representative (Fig.~\ref{fig:xe-chain}), its concentration is governed by the balance of fission production, $^{135}\mathrm{I}$ decay, neutron capture, and its own radioactive decay, as described by Eqs.~\eqref{eq:iodine} and~\eqref{eq:xenon}.
\begin{equation}\label{eq:iodine}
\frac{dN_{\mathrm{I}}}{dt}=
\gamma_{\mathrm{I}}\bigl(\Sigma_{f1}\phi_1+\Sigma_{f2}\phi_2\bigr)-\lambda_{\mathrm{I}}N_{\mathrm{I}}
\end{equation}
\begin{equation}\label{eq:xenon}
\frac{dN_{\mathrm{Xe}}}{dt}=
\gamma_{\mathrm{Xe}}\bigl(\Sigma_{f1}\phi_1+\Sigma_{f2}\phi_2\bigr)+\lambda_{\mathrm{I}}N_{\mathrm{I}}
-\bigl(\lambda_{\mathrm{Xe}}+\sigma_{\mathrm{Xe}135}\,\phi_2\bigr)N_{\mathrm{Xe}}
\end{equation}
where $N_{\mathrm{I}}$ and $N_{\mathrm{Xe}}$ represent the atom densities (cm$^{-3}$); $\gamma_{\mathrm{I}}$ and $\gamma_{\mathrm{Xe}}$ denote the fission yields; $\lambda_{\mathrm{I}}$ and $\lambda_{\mathrm{Xe}}$ are the decay constants (s$^{-1}$); and $\sigma_{\mathrm{Xe}135}$ designates the microscopic absorption cross-section (barn) of $^{135}\mathrm{Xe}$.

The remaining three poison chains follow the same structure. Their numerical treatment during transients is identical to the analytical elimination of delayed neutron precursors (Section~\ref{sec:diffusion}) and is not repeated here.

Once the isotopic concentrations of all considered poisons are determined from the aforementioned rate equations, the total macroscopic absorption cross-section contributed by the neutron poisons can be evaluated according to Eq.~\eqref{eq:poison}:

\begin{equation}\label{eq:poison}
\Sigma_{\mathrm{poison}} = \sum_{i} N_i \sigma_i, 
\text{\small$i = {}^{135}\mathrm{Xe},\, {}^{149}\mathrm{Sm},\, {}^{151}\mathrm{Sm},\, {}^{157}\mathrm{Gd}$}
\end{equation}

\subsubsection{Cross-Section Feedback Model}\label{sec:cross-section}
Cross-sections are parameterized as polynomial functions of four feedback variables---fuel temperature $T_{\mathrm{fue}}$, moderator temperature $T_{\mathrm{mod}}$, $^{135}\mathrm{Xe}$ concentration $N_{\mathrm{Xe}}$, and buckling $B$---neglecting long-term burn-up effects for the short- to medium-term transients of interest:
\begin{align}\label{eq:xs-feedback}
\Sigma_x(T_{\mathrm{fue}}, T_{\mathrm{mod}}, N_{\mathrm{Xe}}, B)
&= \Sigma_x^{\mathrm{ref}} + \sum_{k=1}^{n} a_k (T_{\mathrm{fue}} - T_{\mathrm{fue}}^{\mathrm{ref}})^k \notag \\
&\quad + \sum_{k=1}^{n} b_k (T_{\mathrm{mod}} - T_{\mathrm{mod}}^{\mathrm{ref}})^k \notag \\
&\quad + \sum_{k=1}^{n} c_k (N_{\mathrm{Xe}} - N_{\mathrm{Xe}}^{\mathrm{ref}})^k \notag \\
&\quad + \sum_{k=1}^{n} d_k (B - B^{\mathrm{ref}})^k
\end{align}
where the subscript $x$ designates the specific cross-section type. The parameters $a_n$, $b_n$, $c_n$, and $d_n$ represent the fitting polynomial coefficients; $T_{\mathrm{fue}}^{\mathrm{ref}}$, $T_{\mathrm{mod}}^{\mathrm{ref}}$, $N_{\mathrm{Xe}}^{\mathrm{ref}}$, and $B^{\mathrm{ref}}$ denote the reference states for the fuel temperature, moderator temperature, $^{135}\mathrm{Xe}$ concentration, and buckling, respectively; and $\Sigma_x^{\mathrm{ref}}$ signifies the base nuclear cross-section evaluated at these specific reference conditions. These critical polynomial coefficients are predetermined by the pebble-bed HTGR physics code VSOP~\cite{rutten_vsop_2005} and subsequently imported as fixed input parameters.

\subsubsection{Heat Production Model}\label{sec:heat-production}

The total nuclear heat generation is decomposed into prompt fission heat and decay heat:

\begin{equation}\label{eq:total-heat}
\dot{q}_{\mathrm{nuc}}^{\prime\prime\prime} = \dot{q}_{\mathrm{prompt}}^{\prime\prime\prime} + \dot{q}_{\mathrm{decay}}^{\prime\prime\prime}
\end{equation}

The prompt contribution is proportional to the instantaneous fission rate:

\begin{equation}\label{eq:prompt-heat}
\dot{q}_{\mathrm{prompt}}^{\prime\prime\prime} = E_p \sum_{g=1}^{G} \Sigma_{f,g} \phi_g
\end{equation}

However, a significant fraction of this prompt energy is carried by gamma photons whose mean free path in the porous pebble bed is on the order of meters. These photons transport energy far beyond their point of origin---into the graphite reflector, core support structures, and reactor pressure vessel---so that the local solid-phase heat source depends not only on the local fission rate, but on a weighted integral over the surrounding fission source distribution. This non-local gamma transport is modeled via a convolution integral:

\begin{equation}\label{eq:gamma-heat}
\dot{q}_{\gamma}^{\prime\prime\prime}(\mathbf{r}) = \iiint_{V} \kappa(\mathbf{r}, \mathbf{r}') \, \nu\Sigma_f(\mathbf{r}') \phi(\mathbf{r}') \,\mathrm{d}V'
\end{equation}

where $\kappa(\mathbf{r}, \mathbf{r}')$ is the gamma energy deposition kernel. The non-local coupling expressed by Eq.~\eqref{eq:gamma-heat} is structurally important: because the solid-phase energy residual at each mesh cell depends on neutron flux variables across an extended spatial domain, the associated Jacobian blocks are dense. Their treatment within the JSNK framework is described in Section~\ref{sec:jsnk}.

The decay heat component, driven by the accumulated fission product inventory, follows the German standard DIN~25485~\cite{DIN25485}, which partitions the post-shutdown power into five contributions:

\begin{equation}\label{eq:decay-heat}
\dot{q}_{\mathrm{decay}}^{\prime\prime\prime} = \dot{q}_S^{\prime\prime\prime} + \dot{q}_B^{\prime\prime\prime} + \dot{q}_A^{\prime\prime\prime} + \dot{q}_{\mathrm{Cs}}^{\prime\prime\prime} + \dot{q}_E^{\prime\prime\prime}
\end{equation}

where $\dot{q}_S^{\prime\prime\prime}$ accounts for fission products, $\dot{q}_B^{\prime\prime\prime}$ and $\dot{q}_A^{\prime\prime\prime}$ for actinides and transuranics, $\dot{q}_{\mathrm{Cs}}^{\prime\prime\prime}$ for neutron capture in $^{134}\mathrm{Cs}$, and $\dot{q}_E^{\prime\prime\prime}$ for activation of structural materials. All five components are parameterized by the operational history period $T$ and the post-shutdown interval $t$.

\subsubsection{Control Rod Model}\label{sec:control-rod}

\begin{figure}[htbp]
\centering
\includegraphics[width=0.75\columnwidth]{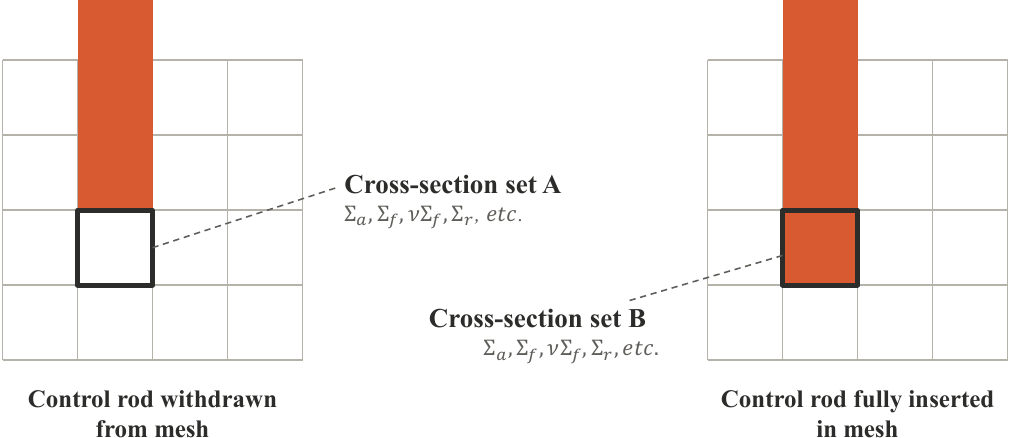}
\caption{Schematic representation of the overlaid cross-section model for control rod movement simulation.}
\label{fig:control-rod}
\end{figure}

To simulate the continuous movement of control rods within a discrete spatial mesh without dynamically altering the structural geometry, the TAIHANG platform adopts an overlaid cross-section model~\cite{gerwin_tinte_2009}, as schematically illustrated in Fig.~\ref{fig:control-rod}. For any given material mesh intersected by a control rod path, its homogenized nuclear cross-sections are evaluated by linearly interpolating between two bounding reference states: the fully withdrawn state and the fully inserted state. The effective macroscopic cross-section $\Sigma_{x}$ within the partially inserted mesh is formulated as Eq.~\eqref{eq:control-rod}:
\begin{equation}\label{eq:control-rod}
\Sigma_x = \left(1-\zeta\right)\Sigma_{x, \mathrm{A}} + \zeta\Sigma_{x, \mathrm{B}}
\end{equation}
Where the subscript $x$ denotes the specific nuclear data type (e.g., $\Sigma_{tr}$, $\Sigma_a$, $\nu\Sigma_f$, $\Sigma_s$); $\Sigma_{x, \mathrm{A}}$ and $\Sigma_{x, \mathrm{B}}$ represent the unique base cross-section sets pre-defined for the rod-withdrawn and rod-inserted reference configurations, respectively.

The insertion fraction $\varsigma$ ($0 \le \varsigma \le 1$) designates the effective insertion fraction within the localized mesh unit. It should be noted that $\varsigma$ exhibits a non-linear dependence on the physical control rod position to precisely preserve the integral rod worth. Similar to the cross-section feedback processing, TAIHANG does not directly compute the differential control rod worth; instead, the user is expected to supply the specialized overlaid cross-section sets ($\Sigma_{x, \mathrm{A}}$ and $\Sigma_{x, \mathrm{B}}$) mapped to individual material zones as invariant inputs.

\subsection{Core Thermal-Hydraulic Model}\label{sec:thermal-hydraulic}

TAIHANG models the thermal-hydraulic behavior of the helium coolant in the pebble-bed core as a compressible, porous-medium flow. The governing equations are established within a three-dimensional cylindrical coordinate system $(r, z, \theta)$, where $r$, $z$, and $\theta$ denote the radial position, axial height, and azimuth angle, respectively.
The helium properties, the pebble-bed flow resistance coefficient, and the convective heat transfer coefficient are evaluated from the KTA rules, consistent with TINTE: KTA~3102.1~\cite{kta_3102_1} for the helium properties, KTA~3102.3~\cite{kta_3102_3} for the flow resistance coefficient, and KTA~3102.2~\cite{kta_3102_2} for the convective heat transfer coefficient.

\subsubsection{Global Coolant Flow and Pressure Poisson Model}\label{sec:coolant-flow}

By employing the semi-empirical porous-medium resistance laws to characterize the drag force exerted by the pebble bed on the coolant, the gas momentum conservation equations are simplified into Darcy-like velocity-pressure relations. The directional superficial velocity components --- $U$ (radial), $V$ (axial), and $W$ (azimuthal) --- are formulated as follows:
\begin{align}
U &= -\frac{1}{K} \frac{\partial p}{\partial r} \label{eq:radial-velocity} \\
V &= -\frac{1}{K} \frac{\partial p}{\partial z} + \frac{1}{K} \rho_g g \label{eq:axial-velocity} \\
W &= -\frac{1}{K} \frac{1}{r} \frac{\partial p}{\partial \theta} \label{eq:azimuthal-velocity}
\end{align}
where $p$ represents the helium coolant pressure ($\mathrm{Pa}$); $\rho_g$ is the gas density ($\mathrm{kg/m}^3$); $g$ designates the gravitational acceleration ($\mathrm{m/s}^2$); and $K$ signifies the localized coolant resistance coefficient ($\mathrm{kg}/(\mathrm{m}^3 \cdot \mathrm{s})$), which is dynamically updated based on the local Reynolds number and bed porosity.

The transient mass conservation equation for the gas phase within the compressible porous framework is expressed as:
\begin{equation}\label{eq:mass-conservation}
\frac{\partial (\varepsilon \rho_g)}{\partial t} = -\nabla \cdot (\varepsilon \rho_g \vec{U}) + S_m
\end{equation}
where $\varepsilon$ denotes the bed porosity, $\vec{U} = (U, V, W)^T$ is the velocity vector, and $S_m$ represents the mass source or sink term ($\mathrm{kg}/(\mathrm{m}^3 \cdot \mathrm{s})$).

To optimize numerical stability and eliminate explicit velocity-pressure coupling overhead, the momentum relations are substituted into the divergence term of the mass conservation equation. This elimination yields a non-linear Poisson equation dedicated to solving the comprehensive pressure distribution:
\begin{equation}\label{eq:pressure-poisson}
\frac{\partial (\varepsilon \rho_g)}{\partial t} = \nabla \cdot \left[ \frac{\varepsilon \rho_g}{K} \left( \vec{\nabla} p - \rho_g \vec{g} \right) \right] + S_m
\end{equation}
where $\vec{g} = (0, g, 0)^T$ represents the gravitational acceleration vector oriented along the negative axial direction.

\subsubsection{Global Thermal-Hydraulic Temperature Model}\label{sec:global-temp}

A local thermal non-equilibrium (LTNE) framework is adopted, solving the gas and solid temperature fields independently. The solid phase $T_s$ is treated as a generalized continuum spanning all structural regions --- from the volume-averaged pebble bed and graphite reflectors to the steel RPV and the outermost concrete shield.

\paragraph{Solid Domain Energy Conservation Equation}
The generalized transient heat transport within the global solid domain, incorporating macroscopic heat conduction, localized volumetric fission heat deposition, and spatial interphase convective heat transfer where the gas phase is present, is formulated as:
\begin{equation}\label{eq:solid-energy}
\frac{\partial \left[ (1 - \varepsilon)\rho_s c_{p,s} T_s \right]}{\partial t} = \nabla \cdot \left( \lambda_s \vec{\nabla} T_s \right) + \alpha_{\mathrm{conv}} (T_g - T_s) + \dot{q}_{\mathrm{nuc}}^{\prime\prime\prime}
\end{equation}
where $T_s$ and $T_g$ denote the temperatures ($\mathrm{K}$) of the solid domain and the helium coolant, respectively.
Within the pebble-bed region of the core, the solid domain comprises the fuel pebbles, and $T_s$ represents their surface temperature.
The model is described in detail in Section~\ref{sec:pebbles-temp}.

\paragraph{Gas Domain Energy Conservation Equation}
Concurrently, within the fluid domain, the energy conservation equation governing the compressible gaseous helium coolant accounts for macroscopic thermal conduction, interphase convection, and directional fluid advection:

\begin{equation}\label{eq:gas-energy}
\frac{\partial \left( \varepsilon \rho_g c_{p,g} T_g \right)}{\partial t} = \nabla \cdot \left( \lambda_g \vec{\nabla} T_g \right)
+ \alpha_{\mathrm{conv}} (T_s - T_g) - \varepsilon \rho_g c_{p,g} \left( \vec{U} \cdot \vec{\nabla} T_g \right)
\end{equation}
where $\rho_g$ is the helium coolant density ($\mathrm{kg/m}^3$); $c_{p,g}$ represents the gas specific heat capacity ($\mathrm{J}/(\mathrm{kg} \cdot \mathrm{K})$); and $\lambda_g$ signifies the effective thermal conductivity of the coolant ($\mathrm{W}/(\mathrm{m} \cdot \mathrm{K})$). The velocity vector $\vec{U} = (U, V, W)^T$ consists of the radial ($U$), axial ($V$), and azimuthal ($W$) superficial velocity components ($\mathrm{m/s}$) resolved implicitly from the momentum-pressure Poisson solver outlined in Section~\ref{sec:coolant-flow}.

\subsubsection{Cavity Radiation Heat Transfer Model}\label{sec:cavity-radiation}

Narrow gaps at structural interfaces (e.g., between reflectors and the top plenum) transfer heat primarily by thermal radiation during PLOFC and DLOFC accidents, where passive decay heat removal dominates. TAIHANG adopts an equivalent thermal conductivity model from TINTE~\cite{gerwin_tinte_2009}, which avoids the cost of explicit view-factor integration by reformulating cavity radiation as a non-linear heat conduction problem.

\begin{figure}[h!]
\centering
\includegraphics[width=0.4\columnwidth]{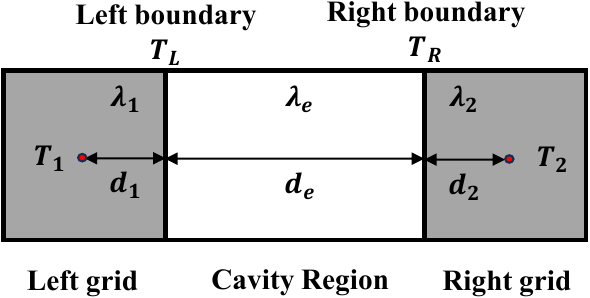}
\caption{Schematic of the cavity radiation heat transfer model.}
\label{fig:gap-radiation}
\end{figure}

As illustrated in Fig.~\ref{fig:gap-radiation}, a cavity between two adjacent mesh cells with temperatures $T_1$ and $T_2$, boundary temperatures $T_L$ and $T_R$, mesh-center-to-boundary distances $d_1$, $d_2$, and cavity width $d_e$ satisfies heat flux continuity at the interfaces:
\begin{align}
\frac{\lambda_1}{d_1} (T_1 - T_L) &= \epsilon \sigma (T_L^4 - T_R^4) \label{eq:cavity-left} \\
\frac{\lambda_2}{d_2} (T_R - T_2) &= \epsilon \sigma (T_L^4 - T_R^4) \label{eq:cavity-right} \\
\frac{\lambda_e}{d_e} (T_L - T_R) &= \epsilon \sigma (T_L^4 - T_R^4) \label{eq:cavity-equivalent}
\end{align}

where $\lambda_1$ and $\lambda_2$ represent the pure solid-phase thermal conductivities of the left and right structural meshes ($\mathrm{W}/(\mathrm{m} \cdot \mathrm{K})$), respectively; $\epsilon$ denotes the surface emissivity of the cavity walls; and $\sigma$ signifies the Stefan-Boltzmann constant ($\mathrm{W}/(\mathrm{m}^2 \cdot \mathrm{K}^4)$).

By exploiting the algebraic identity for the difference of two fourth-power terms, the net radiative heat flux expression can be factored as:
\begin{equation}\label{eq:fourth-power}
T_L^4 - T_R^4 = (T_L - T_R)(T_L + T_R)(T_L^2 + T_R^2)
\end{equation}

Substituting this factorization into the boundary interface relation yields the expression for the equivalent thermal conductivity $\lambda_e$:
\begin{equation}\label{eq:lambda-e}
\lambda_e = \epsilon \sigma d_e (T_L + T_R)(T_L^2 + T_R^2)
\end{equation}

The resulting $\lambda_e$ is superposed onto the gas thermal conductivity in the cavity and incorporated into the global solid temperature equation (Eq.~\ref{eq:solid-energy}), enabling cavity radiation to be solved within the standard conduction framework.

\subsection{Heterogeneous Multi-Batch Fuel Pebble Temperature Model}\label{sec:pebbles-temp}

\begin{figure}[h!]
	\centering
	\includegraphics[width=1.0\textwidth]{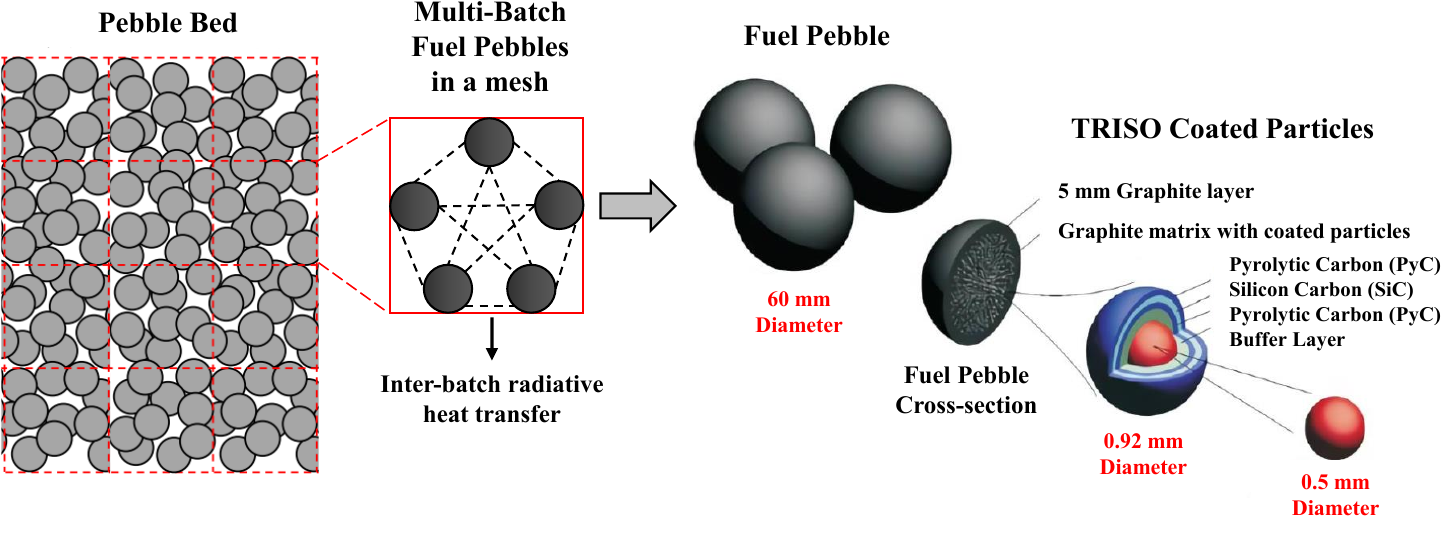}
	\caption{Multi-scale topology of the heterogeneous multi-batch fuel pebble temperature model.}
	\label{fig:multibatch-pebbles}
\end{figure}

The establishment of a sub-grid multi-batch pebble temperature model is indispensable for the high-fidelity safety assessment of a pebble-bed HTGR, the multi-scale topology of which is schematically illustrated in Fig.~\ref{fig:multibatch-pebbles}. Under typical PLOFC or DLOFC accident scenarios, the reactor relies entirely on passive mechanisms for decay heat removal. During these severe transients, evaluating the peak thermal margins of the microscopic TRISO fuel elements represents the ultimate safety criterion to verify repository containment integrity. Because the online continuous recirculating refueling scheme inherently allows fresh and highly-burned pebbles to co-exist within the same computational mesh, a conventional single-pebble homogenization approach severely obscures the localized power peaks of the low-pass, high-fission-density batches. Resolving inter-batch temperature differences is therefore essential for tracking the hottest TRISO kernel temperature against the regulatory $1600\,^{\circ}\mathrm{C}$ safety limit.

\subsubsection{Temperature Distribution within Pebbles}\label{sec:pebble-temp-dist}

To determine the temperature profile within a specific fuel pebble belonging to batch $k$, a transient one-dimensional heat conduction equation is established across the spherical radial coordinate:
\begin{equation}\label{eq:pebble-conduction}
\frac{\partial}{\partial t}\bigl[(\rho c_p)_{b,k} T_{b,k}(r,t)\bigr] = \frac{1}{r^2}\frac{\partial}{\partial r}\left(\lambda_{b,k} r^2 \frac{\partial T_{b,k}(r,t)}{\partial r}\right) + q_{b,k}
\end{equation}
where $T_{b,k}(r,t)$ denotes the radial ($0 \le r \le R$) temperature distribution of the graphite matrix within a fuel pebble of batch $k$ at time $t$ ($^{\circ}\mathrm{C}$); $(\rho c_p)_{b,k}$ is the product of density and specific heat capacity of the pebble matrix of batch $k$ ($\mathrm{J}{\cdot}\mathrm{m}^{-3}{\cdot}\mathrm{K}^{-1}$); $\lambda_{b,k}$ is the temperature-dependent thermal conductivity of the pebble matrix of batch $k$ ($\mathrm{W}{\cdot}\mathrm{m}^{-1}{\cdot}\mathrm{K}^{-1}$), which varies discontinuously between the inner TRISO-dispersion fuel zone and the outer graphite shell; and $q_{b,k}$ is the volumetric heat source density of batch $k$ ($\mathrm{W}{\cdot}\mathrm{m}^{-3}$).

The heat source $q_{b,k}$ is related to the macroscopic fission power density $\dot{q}_{\mathrm{nuc}}^{\prime\prime\prime}$ (defined in Section~\ref{sec:heat-production}) through the batch-specific fission power fraction $f_k$ and volume fraction $p_k$:
\begin{equation}\label{eq:pebble-heat-source}
q_{b,k} = \frac{f_k}{p_k}\frac{\dot{q}_{\mathrm{nuc}}^{\prime\prime\prime}}{1-\varepsilon},\qquad \sum_{k=1}^{N} f_k = 1,\qquad \sum_{k=1}^{N} p_k = 1
\end{equation}
where $\varepsilon$ is the porosity of the pebble bed and $N$ is the total number of co-existing pebble batches. The parameters $f_k$ and $p_k$ are supplied by the external spectrum code VSOP and serve as known input parameters to TAIHANG.

At the pebble center ($r = 0$), a zero-flux boundary condition is applied due to geometric symmetry:
\begin{equation}\label{eq:pebble-center-bc}
\left.\frac{\partial T_{b,k}(r,t)}{\partial r}\right|_{r = 0} = 0
\end{equation}

At the pebble outer surface ($r = R$), three heat transfer mechanisms are active --- conduction and radiation to adjacent macroscopic meshes, convection to the helium coolant, and inter-batch radiative exchange:
\begin{equation}\label{eq:pebble-surface-bc}
\begin{aligned}
p_k A_{\mathrm{peb}}\,\lambda_{b,k}\left.\frac{\partial T_{b,k}}{\partial r}\right|_{r = R}
&= p_k\!\sum_{\mathrm{adj}} \lambda_{\mathrm{eff},b} \frac{A_{\mathrm{adj}}}{h_{\mathrm{adj}}} \bigl(T_{s,\mathrm{adj}} - T_{b,k}(R)\bigr) \\
&\quad + p_k\,\alpha_{\mathrm{conv}} \bigl(T_g - T_{b,k}(R)\bigr)\,\Delta V_{\mathrm{mac}} \\
&\quad + p_k A_{\mathrm{peb}}\,\frac{\epsilon_k}{\sum_{m=1}^{N} p_m \epsilon_m}
   \sum_{m=1}^{N} p_m \epsilon_m \sigma \bigl(T_{b,m}^4(R) - T_{b,k}^4(R)\bigr)
\end{aligned}
\end{equation}
where $A_{\mathrm{peb}}$ is the total surface area of all pebbles within a macroscopic mesh cell, satisfying the geometric relation:
\begin{equation}\label{eq:area-relation}
\frac{A_{\mathrm{peb}}}{4\pi R^2} = \frac{\Delta V_{\mathrm{mac}}(1 - \varepsilon)}{4\pi R^3 / 3}
\end{equation}

$\lambda_{\mathrm{eff},b}$ is the effective thermal conductivity of the pebble bed, computed via the Zehner--Schl\"{u}nder model~\cite{zehner_waermeleitfaehigkeit_1970} and accounting for both contact conduction and radiation within the packed bed; the subscript ``$\mathrm{adj}$'' denotes quantities associated with adjacent macroscopic meshes ($h_{\mathrm{adj}}$ and $A_{\mathrm{adj}}$ are the distance and interface area to the adjacent cell); $T_{s,\mathrm{adj}}$ is the macroscopic solid temperature in the adjacent mesh; $T_{b,k}(R)$ is the surface temperature of batch $k$; $T_{b,m}(R)$ is the surface temperature of batch $m$; $\alpha_{\mathrm{conv}}$ is the gas--solid convective heat transfer coefficient; $\Delta V_{\mathrm{mac}}$ is the volume of the macroscopic mesh cell; $\epsilon_k$ is the surface emissivity of batch $k$, a nonlinear function of the pebble surface temperature; and $\sigma$ is the Stefan--Boltzmann constant ($\sigma = 5.67 \times 10^{-8}\,\mathrm{W}{\cdot}\mathrm{m}^{-2}{\cdot}\mathrm{K}^{-4}$).

In the third term of Eq.~\eqref{eq:pebble-surface-bc}, the inter-batch radiative exchange is expressed in terms of the batch volume fractions $p_m$ and emissivities $\epsilon_m$. The net radiative exchange summed over all batches within a single cell is identically zero.

\subsubsection{Macroscopic-Pebble Temperature Equivalence}\label{sec:macro-pebble-equivalence}

Integrating the one-dimensional pebble conduction equation (Eq.~\eqref{eq:pebble-conduction}) over the whole pebble domain and performing a batch-weighted summation using the volume fractions $p_k$ yields a governing equation structurally analogous to the macroscopic solid temperature equation (Eq.~\eqref{eq:solid-energy} in Section~\ref{sec:global-temp}). This derivation establishes a fundamental identity: the average surface temperature of all pebble batches within a mesh must equal the macroscopic solid temperature~\cite{liu_nlem_el}:
\begin{equation}\label{eq:temp-equivalence}
\overline{T_b(R)} \triangleq \sum_{k=1}^{N} p_k T_{b,k}(R) \equiv T_s
\end{equation}

To preserve this equivalence throughout transient simulations, the time-derivative term in the macroscopic solid temperature equation is modified by the cumulative heat capacity of the multi-batch pebbles. Two auxiliary quantities are defined:
\begin{equation}\label{eq:eff-heat-capacity}
(\rho c_p)_{s,\mathrm{eff}} \triangleq \frac{\sum_{k=1}^{N} \bigl(p_k \int_{0}^{R} (\rho c_p)_{b,k} \, 4\pi r^2 \mathrm{d}r\bigr)}{4\pi R^3 / 3}
\end{equation}
\begin{equation}\label{eq:q-rhoc}
q_{\rho c} \triangleq \frac{\partial}{\partial t}\Bigl(\sum_{k=1}^{N} \bigl(p_k \int_{0}^{R} (\rho c_p)_{b,k} T_{b,k} \, 4\pi r^2 \mathrm{d}r\bigr)\Bigr) \frac{1-\varepsilon}{4\pi R^3/3}
- \frac{\partial}{\partial t}\bigl((\rho c_p)_{s,\mathrm{eff}} \,\overline{T_b(R)}\,(1-\varepsilon)\bigr)
\end{equation}

The macroscopic solid temperature equation in the pebble-bed region is then modified to:
\begin{equation}\label{eq:modified-solid}
\frac{\partial}{\partial t}\bigl((\rho c_p)_{s,\mathrm{eff}} T_s (1-\varepsilon)\bigr) \Delta V_{\mathrm{mac}}
= \sum_{\mathrm{adj}} \lambda_{\mathrm{eff},b} \frac{A_{\mathrm{adj}}}{h_{\mathrm{adj}}} (T_{s,\mathrm{adj}} - T_s)
+ \alpha_{\mathrm{conv}} (T_g - T_s) \Delta V_{\mathrm{mac}}
+ (\dot{q}_{\mathrm{nuc}}^{\prime\prime\prime} + q_{\rho c})\Delta V_{\mathrm{mac}}
\end{equation}

The two parameters, $(\rho c_p)_{s,\mathrm{eff}}$ and $q_{\rho c}$, are dynamically recomputed upon the completion of each multi-batch pebble temperature solve and fed back into the macroscopic solid temperature calculation. This ensures that the converged macroscopic solid temperature remains identical to the ensemble average of the multi-batch pebble surface temperatures at every time step, establishing a tight bidirectional coupling between the pebble-scale and macro-scale temperature fields.

\subsubsection{TRISO Fuel Kernel Temperature Model}\label{sec:coated-particle}

To evaluate whether the critical fuel kernels breach the regulatory safety margins during severe transients, a transient sub-grid overheating model is coupled for the micro-scale TRISO coated particles~\cite{gerwin_tinte_2009}. In the steady state, the fuel kernel temperature of batch $k$, $T_{\mathrm{fue},k}$, is related to the local graphite matrix temperature and the volumetric heat source via a lumped thermal resistance parameter $\Omega$ ($\mathrm{K}{\cdot}\mathrm{m}^{3}{\cdot}\mathrm{W}^{-1}$):
\begin{equation}\label{eq:triso-steady}
T_{\mathrm{fue},k} = T_{b,k} + q_{b,k}\,\Omega
\end{equation}
where $T_{b,k}$ denotes the graphite matrix temperature at the radial layer where the micro-scale TRISO particles reside.

In the transient state, the heat capacity of the fuel kernel can no longer be neglected. The temperature evolution is governed by a first-order ordinary differential equation:
\begin{equation}\label{eq:triso-transient}
(\rho c)_{\mathrm{fue}} \frac{\mathrm{d} T_{\mathrm{fue},k}(t)}{\mathrm{d}t} = q_{b,k}(t) - \frac{T_{\mathrm{fue},k}(t) - T_{b,k}(t)}{\Omega}
\end{equation}
where $(\rho c)_{\mathrm{fue}}$ denotes the volumetric heat capacity of the $\mathrm{UO}_2$ fuel kernel. Assuming that $q_{b,k}(t)$ and $T_{b,k}(t)$ vary linearly over the discrete temporal step $\Delta t$, Eq.~\eqref{eq:triso-transient} can be solved analytically in closed form.

\subsubsection{Representative Fuel Kernel and Moderator Temperature}\label{sec:fuel-moderator-temp}

Once the pebble temperature profiles are determined, a volume-weighted averaging over all pebble batches and radial layers yields the representative moderator temperature $T_{\mathrm{mod}}$ and fuel kernel temperature $T_{\mathrm{fue}}$ for the current macroscopic mesh, which provide the temperature feedback to the neutron cross-sections (Eq.~\eqref{eq:xs-feedback}):
\begin{equation}\label{eq:rep-moderator-temp}
T_{\mathrm{mod}} = \sum_{k=1}^{N} \left[ p_k \frac{\sum_{i} V_i T_{b,k,i}}{\sum_{i} V_i} \right]
\end{equation}
\begin{equation}\label{eq:rep-fuel-temp}
T_{\mathrm{fue}} = \sum_{k=1}^{N} \left[ p_k \frac{\sum_{i} V_i T_{\mathrm{fue},k,i}}{\sum_{i} V_i} \right]
\end{equation}
where $p_k$ is the volume fraction of batch $k$; $V_i$ is the volume of the $i$-th radial layer; $T_{b,k,i}$ is the average graphite matrix temperature in the $i$-th radial layer of a batch $k$ pebble; and $T_{\mathrm{fue},k,i}$ is the corresponding fuel kernel temperature as determined in Section~\ref{sec:coated-particle}.

Through this multi-scale mapping, the neutronics, thermal-hydraulics, and multi-batch pebble fields are tightly linked and updated together within each time step. The macroscopic neutronics field yields the fission power density $\dot{q}_{\mathrm{nuc}}^{\prime\prime\prime}$ that, via the batch-specific fractions $f_k$ and $p_k$, determines the pebble-level heat sources $q_{b,k}$ (Eq.~\eqref{eq:pebble-heat-source}). The thermal-hydraulic fields provide the convective and conductive boundary conditions for intra-pebble conduction (Eq.~\eqref{eq:pebble-surface-bc}), and the macroscopic-pebble equivalence formulation (Eqs.~\eqref{eq:temp-equivalence}--\eqref{eq:modified-solid}) ensures strict energy conservation between the micro- and macro-scales. In turn, the representative temperatures $T_{\mathrm{mod}}$ and $T_{\mathrm{fue}}$ instantly feed back to update the neutron cross-sections.

\subsection{Primary Circuit Component Models}\label{sec:primary-circuit}

The primary circuit transports nuclear heat from the core to the secondary side while confining the high-pressure helium inventory within the reactor and steam generator pressure vessels. TAIHANG models its key components---hot and cold helium ducts, helium circulator, steam generator primary side, and pressure relief valves---as described in the following subsections.
TAIHANG represents the circuit as an equivalent one-dimensional flow network, in which each flow passage is represented by a component and each junction by a node.
The network and the component and node identifiers used throughout this paper are labelled in Fig.~\ref{fig:htrpm-geometry}.

\subsubsection{Component Model}\label{sec:component}

The Component Model is developed to simulate the extensive network of gas flow passages within the primary circuit, encompassing the cold helium ducts, hot helium ducts, and the primary side of the steam generator. This model dynamically accounts for the gas flow velocity, gas temperature, and tube wall structure temperature. The corresponding governing conservation equations are formulated as follows:

\paragraph{Gas Momentum Conservation Equation}
The pressure drop and mass flow rate relation within the flow channel is governed by the one-dimensional simplified momentum equation:
\begin{equation}\label{eq:flow-momentum}
\frac{\dot{m}}{A} + W \frac{\Delta p}{L} + W \rho_{\mathrm{g}} g = 0
\end{equation}
where $\dot{m}$ is the gas mass flow rate ($\mathrm{kg/s}$), $A$ is the flow cross-sectional area ($\mathrm{m}^2$), $W$ is the flow resistance coefficient ($\mathrm{s}$), $\Delta p$ is the axial pressure drop across the length $L$ ($\mathrm{m}$), $\rho_{\mathrm{g}}$ is the gas density ($\mathrm{kg/m}^3$), and $g$ is the gravitational acceleration ($\mathrm{m/s}^2$).

\paragraph{Gas Energy Conservation Equation}
Neglecting axial conduction within the fluid, the steady-state convective heat transport of the gas along the flow channel length is expressed as:
\begin{equation}\label{eq:flow-gas-energy}
\dot{m} c_{p,\mathrm{g}} \frac{\mathrm{d}T_{\mathrm{g}}}{\mathrm{d}x} = \frac{K_{\mathrm{g}}}{L} (T_{\mathrm{w}} - T_{\mathrm{g}})
\end{equation}
where $c_{p,\mathrm{g}}$ is the gas specific heat capacity ($\mathrm{J/(kg}\cdot\mathrm{K)}$), $T_{\mathrm{g}}$ and $T_{\mathrm{w}}$ are the localized gas and wall temperatures ($^\circ\mathrm{C}$), and $K_{\mathrm{g}}$ is the integrated gas-to-wall thermal conductance ($\mathrm{W/K}$).

The path-averaged gas temperature, $\overline{T_{\mathrm{g}}}$, is defined as:
\begin{equation}\label{eq:flow-avg-temp}
\overline{T_{\mathrm{g}}} = \frac{1}{L} \int_{0}^{L} T_{\mathrm{g}}(x) \,\mathrm{d}x
\end{equation}

\begin{figure}[h!]
\centering
\includegraphics[width=0.5\columnwidth]{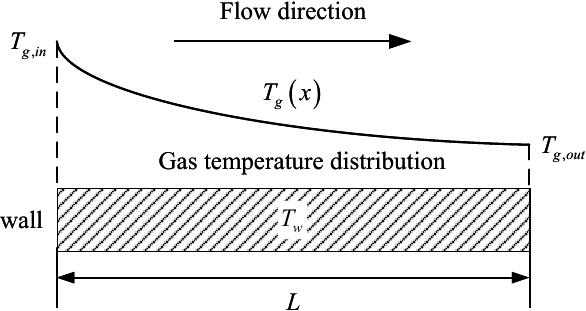}
\caption{Schematic of gas-wall thermal coupling in the Component Model.}
\label{fig:component-temperature}
\end{figure}

The thermal coupling between the gas flow and the solid wall structure is schematically illustrated in Fig.~\ref{fig:component-temperature}.

\paragraph{Solid Wall Energy Conservation Equation}
Applying a lumped-parameter approach for the channel wall, its transient thermal response is governed by:
\begin{equation}\label{eq:flow-wall-energy}
\rho_{\mathrm{w}} c_{p,\mathrm{w}} V_{\mathrm{w}} \frac{\mathrm{d}T_{\mathrm{w}}}{\mathrm{d}t} = K_{\mathrm{g}} (\overline{T_{\mathrm{g}}} - T_{\mathrm{w}}) + K_{\mathrm{env}} (T_{\mathrm{env}} - T_{\mathrm{w}}) + Q_{\mathrm{ex}}
\end{equation}
where $\rho_{\mathrm{w}}$, $c_{p,\mathrm{w}}$, and $V_{\mathrm{w}}$ denote the wall density ($\mathrm{kg/m}^3$), specific heat capacity ($\mathrm{J/(kg}\cdot\mathrm{K)}$), and volume ($\mathrm{m}^3$), respectively; $K_{\mathrm{env}}$ is the effective heat loss conductance to the ambient environment ($\mathrm{W/K}$); $T_{\mathrm{env}}$ is the environment temperature ($^\circ\mathrm{C}$); and $Q_{\mathrm{ex}}$ is the external heat source ($\mathrm{W}$).

\subsubsection{Node Model}\label{sec:node}

The Node Model is formulated to connect the distinct flow components described above, thereby constructing a comprehensive fluid network for the primary circuit. Each node can link multiple flow channels, whereas each flow channel is bounded by exactly one node at its inlet and outlet, respectively. The governing conservation equations for a node are specified below:

\paragraph{Gas Mass Conservation (Pressure Poisson Equation)}
The transient mass accumulation within the node volume is governed by the continuous conservation of mass:

\begin{equation}\label{eq:node-mass}
\frac{\partial}{\partial t}(\rho_{\mathrm{g}} V_{\mathrm{g}}) = \sum_{i=1}^{I} \dot{m}_{i} + Q_{m,\mathrm{in}}
\end{equation}

where $V_{\mathrm{g}}$ represents the effective internal volume of the node ($\mathrm{m}^3$), which is defined as half of the total volume sum of all adjacent connected channels; $\rho_{\mathrm{g}}$ is the gas density within the node ($\mathrm{kg/m}^3$); and $Q_{m,\mathrm{in}}$ signifies an external mass source term ($\mathrm{kg/s}$). The term $\dot{m}_{i}$ denotes the mass flow rate ($\mathrm{kg/s}$) of the $i$-th connected channel flowing into ($+$) or out of ($-$) the node, where $I$ is the total number of connected channels.

By substituting the momentum equation (Eq.~\eqref{eq:flow-momentum})---which correlates $\dot{m}_{i}$ with pressure drops---into this continuity equation, a Pressure Poisson Equation is derived to implicitly solve for the node pressures across the fluid network:
\begin{equation}\label{eq:node-pressure-poisson}
\frac{\partial}{\partial t}(\rho_{\mathrm{g}} V_{\mathrm{g}}) = -\sum_{i=1}^{I} A_i W_i \left( \frac{\Delta p_i}{L_i} + \rho_{\mathrm{g}} g \right) + Q_{m,\mathrm{in}}
\end{equation}
where $A_i$, $W_i$, and $L_i$ denote the flow cross-sectional area, resistance coefficient, and length of the $i$-th connected channel, respectively; $\Delta p_i = p_{\mathrm{node}} - p_{\mathrm{neighbor},i}$ is the pressure drop across each channel, implicitly coupling the node pressure to those of its adjacent neighbors via the fluid network.

\paragraph{Gas Energy Conservation}
Assuming perfect mixing of the incoming fluid streams within the node volume, the dynamic thermal energy conservation is formulated as:

\begin{equation}\label{eq:node-energy}
\frac{\partial}{\partial t}(\rho_{\mathrm{g}} c_{p,\mathrm{g}} T_{\mathrm{g}} V_{\mathrm{g}}) = \sum_{i=1}^{I} \left(\dot{m} c_{p} T_{\mathrm{g}}\right)_{\mathrm{out}, i} + Q_{h,\mathrm{in}}
\end{equation}

where $T_{\mathrm{g}}$ and $c_{p,\mathrm{g}}$ represent the mixed gas temperature ($^\circ\mathrm{C}$) and specific heat capacity ($\mathrm{J/(kg}\cdot\mathrm{K)}$) inside the node, respectively. $Q_{h,\mathrm{in}}$ denotes the auxiliary external heat source power ($\mathrm{W}$) injected into the node. For the $i$-th adjoining channel, $\left(\dot{m} c_{p} T_{\mathrm{g}}\right)_{\mathrm{out}, i}$ characterizes the enthalpy transport rate evaluated at the respective channel outlet boundary connected to this node.

\subsubsection{Helium Circulator Model}\label{sec:helium-circulator}

The Helium Circulator Model in the TAIHANG platform simulates the driving component that provides the necessary mechanical head to sustain coolant circulation across the primary circuit under arbitrary mass flow rates. Beyond serving as a pressure source, the model accounts for the temperature rise across the circulator induced by the mechanical work exerted on the helium gas. Assuming an adiabatic compression process, the specific work input by the circulator is converted into an enthalpy increase ($\Delta h$) of the fluid. The relationship between the specific enthalpy increment and the temperature rise ($\Delta T$) is given by:
\begin{equation}\label{eq:circulator-enthalpy}
\Delta h = c_{p,\mathrm{g}} \Delta T
\end{equation}

In fluid machinery theory, the actual specific work ($w$) transferred to a unit mass of fluid, accounting for irreversibilities via the adiabatic (isentropic) efficiency, is formulated as:
\begin{equation}\label{eq:circulator-work}
w = \frac{\Delta p}{\eta \rho_{\mathrm{g}}}
\end{equation}
where $\Delta p$ represents the pressure rise delivered by the circulator ($\mathrm{Pa}$); $\rho_{\mathrm{g}}$ is the gas density ($\mathrm{kg/m}^3$); and $\eta$ denotes the adiabatic (isentropic) efficiency of the circulator.

By equating the specific work input to the fluid enthalpy rise ($\Delta h = w$), the temperature lift across the circulator inlet and outlet is derived as:
\begin{equation}\label{eq:circulator-delta-t}
\Delta T = \frac{\Delta p}{\eta \rho_{\mathrm{g}} c_{p,\mathrm{g}}}
\end{equation}

The TAIHANG platform utilizes Eq.~\eqref{eq:circulator-delta-t} to dynamically evaluate the fluid temperature rise across the circulator based on real-time operating conditions. Additionally, to facilitate benchmark verification against the legacy TINTE code, the platform supports an alternative mode where the circulator temperature rise can be user-specified as a constant value.

\subsubsection{Pressure Relief Valve Flow Model}\label{sec:pressure-relief-valve}

In a pebble-bed HTGR, the pressure relief valve (PRV) serves as a critical safety barrier designed to maintain the structural integrity of the primary pressure boundary. During severe anticipated transients or accidents---such as a Pressurized Loss of Forced Cooling Accident (PLOFC), circulator trip, or inadvertent control rod withdrawal---the imbalance between core heat generation and heat removal causes a rapid rise in helium temperature. According to the ideal gas law, this thermal excursion induces a sharp pressure spike within the primary circuit. Under such overpressure conditions, the PRV automatically actuates, discharging a portion of the helium inventory to limit the peak system pressure and prevent catastrophic physical bursting or creep failure of the reactor pressure vessels.

The TAIHANG platform adopts the classic Saint-Venant and Wantzel formula~\cite{anderson2020modern,gerwin_tinte_2009} to evaluate the compressible helium flow rate through the valve under adiabatic nozzle expansion conditions. The theoretical mass flow rate ($\dot{m}$) is formulated as:
\begin{equation}\label{eq:prv-flow}
\dot{m} = A_{\mathrm{eff}} \sqrt{2 \frac{\gamma}{\gamma - 1} p_1 \rho_1 \left[ \left( \frac{p_2}{p_1} \right)^{\frac{2}{\gamma}} - \left( \frac{p_2}{p_1} \right)^{\frac{\gamma+1}{\gamma}} \right]}
\end{equation}

The expansion behavior and critical flow thresholds are governed by the critical pressure ratio ($r_{\mathrm{cr}}$), a fundamental characteristic of compressible fluid dynamics defined as:
\begin{equation}\label{eq:prv-crit-ratio}
r_{\mathrm{cr}} = \left( \frac{2}{\gamma + 1} \right)^{\frac{\gamma}{\gamma - 1}}
\end{equation}
where $\gamma$ denotes the specific heat ratio (isentropic exponent), which equals $5/3$ for monatomic gases like helium; $p_1$ and $\rho_1$ represent the absolute pressure ($\mathrm{Pa}$) and fluid density ($\mathrm{kg/m}^3$) at the valve inlet, respectively; and $A_{\mathrm{eff}}$ is the effective discharge flow area ($\mathrm{m}^2$) of the valve.

The throat pressure $p_2$ ($\mathrm{Pa}$) depends heavily on whether the flow transitions into a choked state, which is determined by comparing the critical pressure $p_{\mathrm{cr}} = p_1 r_{\mathrm{cr}}$ with the ambient backpressure $p_0$ ($\mathrm{Pa}$):

\paragraph{Choked Flow Configuration ($p_{\mathrm{cr}} \ge p_0$)}
The fluid velocity at the valve throat reaches the local speed of sound, and the mass flow rate achieves its maximum theoretical limit. In this regime, the throat pressure is decoupled from the downstream backpressure and is constrained to the critical pressure:
\begin{equation}\label{eq:prv-choked}
p_2 = p_{\mathrm{cr}}
\end{equation}

\paragraph{Subsonic Flow Configuration ($p_{\mathrm{cr}} < p_0$)}
The pressure expansion ratio across the valve is insufficient to accelerate the gas to sonic velocity. The flow remains entirely subsonic, and the throat pressure equilibrates with the downstream backpressure:
\begin{equation}\label{eq:prv-subsonic}
p_2 = p_0
\end{equation}

\subsubsection{Global Primary Circuit Mass Conservation and Reference Pressure Model}\label{sec:ref-pressure}

The system pressure within the primary circuit fluctuates dynamically in response to temperature variations and gas generation or leakage events. TAIHANG enforces a global helium mass conservation constraint to dynamically determine a system reference pressure $p_{\mathrm{ref}}$, ensuring strict mass balance at each time step.

The initial total gas mass under steady-state conditions is:

\begin{equation}\label{eq:ref-mass-initial}
\oint_{\Omega} \rho_g \,\mathrm{d}V = m_0, \quad \text{at } t = 0
\end{equation}

where $\Omega$ is the primary circuit domain, $\rho_g$ is the local helium density ($\mathrm{kg/m}^3$), and $m_0$ is the nominal steady-state coolant inventory ($\mathrm{kg}$).

During transients, the total helium inventory evolves with boundary source and sink terms:

\begin{equation}\label{eq:ref-mass-transient}
\frac{\partial}{\partial t} \oint_{\Omega} \rho_g(t) \,\mathrm{d}V = \dot{m}_{\mathrm{in}} - \dot{m}_{\mathrm{out}}
\end{equation}

where $\dot{m}_{\mathrm{in}}$ and $\dot{m}_{\mathrm{out}}$ are the mass flow rates ($\mathrm{kg/s}$) entering or leaving the primary circuit (e.g., gas injection, purges, accident-induced leakage).

The local density is coupled to $p_{\mathrm{ref}}$ through the real-gas equation of state, with the local pressure decomposed as $p_{\mathrm{local}}(\vec{r}) = p_{\mathrm{ref}} + \Delta p(\vec{r})$, where $\Delta p(\vec{r})$ is obtained from the pressure Poisson equation (Eq.~\ref{eq:pressure-poisson}).

\subsection{Transient Boundary Control and Ramp Models}\label{sec:boundary-control}

TAIHANG provides a set of prescribed ramp functions for simulating transient boundary conditions and reactivity variations. The available ramp models are summarized in Table~\ref{tab:Ramp-models}; each is controlled by a user-specified time-dependent parameter whose mathematical form is given in the table.

\begin{table}[htbp]
\centering
\caption{Summary of transient ramp models in the TAIHANG platform.}
\label{tab:Ramp-models}
\small
\begin{tabular}{p{4.5cm} p{4.5cm} p{4.5cm}}
\toprule
\textbf{Ramp Model} & \textbf{Mathematical Operation} & \textbf{Description} \\
\midrule
Reactivity Ramp & $\nu\Sigma_f(t) = k_t(t) \cdot \nu\Sigma_{f,0}$ & SCRAM, absorber ball injection \\
Nuclear Power Ramp & $P_{\mathrm{n}}(t) = P_{\mathrm{n},0} \pm \dot{P}_{\mathrm{ramp}} \cdot t$ & Load-following, power ascent/descent \\
Overlaid Cross-Section Ramp & Eq.~\eqref{eq:control-rod} & Control rod insertion or withdrawal \\
Inlet Temperature Ramp & $T_{\mathrm{in}}(t) = T_{\mathrm{in},0} \pm \dot{T}_{\mathrm{ramp}} \cdot t$ & Heat sink degradation \\
Inlet Mass Flow Rate Ramp & $\dot{m}_{\mathrm{in}}(t) = \dot{m}_{\mathrm{in},0} \pm \ddot{m}_{\mathrm{ramp}} \cdot t$ & PLOFC, pump coast-down \\
External Heat Source Ramp & $Q_{\mathrm{ex}}(t) = Q_{\mathrm{ex},0} \pm \dot{Q}_{\mathrm{ramp}} \cdot t$ & Loss of secondary heat sink \\
Flow Resistance Ramp & $W(t) = W_0 \pm \dot{W}_{\mathrm{ramp}} \cdot t$ & Valve actuation, flow blockage \\
\bottomrule
\end{tabular}
\end{table}

Of these, the two neutronic ramps warrant brief elaboration. The reactivity ramp introduces a time-dependent modulation factor $k_t(t)$ that scales the fission production cross-section:
\begin{equation}\label{eq:reactivity-insertion}
\nu\Sigma_f(\mathbf{r}, t) = k_t(t) \cdot \nu\Sigma_{f,0}(\mathbf{r})
\end{equation}
The nuclear power ramp instead prescribes the total power $P_{\mathrm{n}}(t)$, treating $k_t(t)$ as an implicit variable solved within the global Newton-Krylov system via the power constraint of Eq.~\eqref{eq:power}. The overlaid cross-section ramp is described in Section~\ref{sec:control-rod}.

\section{Coupling Solving Methodology}\label{sec:methodology}

Given the governing equations of Section~\ref{sec:models}, this section describes how TAIHANG transforms them into a solvable algebraic system and solves the resulting nonlinear problem. The key steps are: space-time discretization and assembly of the global solution vector and residual (§\ref{sec:discretization}); the JSNK framework that efficiently handles the dense rows and blocks inherent to the coupled system (§\ref{sec:jsnk}); stabilization and acceleration techniques that ensure robust convergence (§\ref{sec:stabilization-acceleration}); and the numerical settings that govern the solver behavior (§\ref{sec:settings}). An overview of the complete computational workflow is provided in §\ref{sec:workflow}.

\subsection{Discretization and Forming Nonlinear Equations}\label{sec:discretization}

\subsubsection{Spatial and Temporal Discretization Schemes}\label{sec:spatial-temporal}

\paragraph{Temporal.} All physical fields are advanced implicitly and simultaneously within a single nonlinear system.
The solid-domain energy equation and the intra-pebble conduction equation are both advanced with a second-order Crank--Nicolson scheme; the remaining fields---neutronics, coolant flow, and the primary circuit---use the first-order backward Euler scheme.

\paragraph{Spatial---Neutronics and Solid Temperature.} The neutron diffusion and solid temperature equations are discretized via the Finite Volume Method (FVM). Intra-pebble heat conduction is resolved using a 1-D spherical Radial Nodal Method with high-order polynomial basis functions, achieving grid-independent fuel kernel temperatures with few spatial nodes.

\paragraph{Spatial---Fluid Dynamics.} The coolant flow equations use a staggered grid: scalar quantities ($p$, $T_{\mathrm{g}}$, $\rho$) at cell centers, velocity components at cell faces. Convective terms support First-Order Upwind (FOU), Second-Order Upwind (SOU), QUICK~\cite{leonard1979stable}, and TINTE's exponential scheme~\cite{gerwin1987tinte} for direct code-to-code verification.

\subsubsection{Definition of the Global Solution Vector}\label{sec:solution-vector}

All primary unknowns are assembled into a unified global solution vector $\mathbf{x}$, organized in three blocks:
\begin{equation}\label{eq:global-solution-vector}
\mathbf{x} = \begin{bmatrix} \mathbf{x}_{\mathrm{neut}} \\[0.5em] \mathbf{x}_{\mathrm{ther}} \\[0.5em] \mathbf{x}_{\mathrm{circ}} \end{bmatrix}
\end{equation}

\paragraph{Neutronic Sub-Vector ($\mathbf{x}_{\mathrm{neut}}$)}
This sub-vector encapsulates the neutronic state variables, as defined in Eq.~\eqref{eq:neutronic-sub-vector}:
\begin{equation}\label{eq:neutronic-sub-vector}
\mathbf{x}_{\mathrm{neut}} = \begin{cases} [\mathbf{\phi}, k_{\mathrm{eff}}]^{\mathrm{T}}, & \text{for steady-state} \\[0.5em] [\mathbf{\phi}, k_{\mathrm{t}}]^{\mathrm{T}}, & \text{for transient power-ramp} \end{cases}
\end{equation}
where $\mathbf{\phi}$ represents the multi-group neutron flux vector, $k_{\mathrm{eff}}$ is the effective multiplication factor for steady-state analysis, and $k_{\mathrm{t}}$ is the instantaneous multiplication factor under transient power-ramp, as introduced in Eq.~\eqref{eq:power}.
It is noted that auxiliary variables such as delayed neutron precursor concentrations and fission product poison concentrations are not included; they are analytically integrated and eliminated within the discrete framework, as detailed in Section~\ref{sec:diffusion} and Section~\ref{sec:poisons}.

\paragraph{Core Thermal-Hydraulic Sub-Vector ($\mathbf{x}_{\mathrm{ther}}$)}
This component encapsulates the thermal-hydraulic state within the reactor core, as defined in Eq.~\eqref{eq:core-sub-vector}:
\begin{equation}\label{eq:core-sub-vector}
\mathbf{x}_{\mathrm{ther}} = \begin{cases}
\left[ \mathbf{T}_{\mathrm{s}},\; \mathbf{T}_{\mathrm{g}},\; \mathbf{u},\; \mathbf{v},\; \mathbf{w},\; \mathbf{p} \right]^{\mathrm{T}}, & \text{for steady-state} \\[0.5em]
\left[ \mathbf{T}_{\mathrm{s}},\; \mathbf{T}_{\mathrm{g}},\; \mathbf{u},\; \mathbf{v},\; \mathbf{w},\; \mathbf{p},\; p_{\mathrm{ref}} \right]^{\mathrm{T}}, & \text{for transient}
\end{cases}
\end{equation}
where $\mathbf{T}_{\mathrm{s}}$ and $\mathbf{T}_{\mathrm{g}}$ denote the macroscopic solid and gas temperature fields, respectively; $\mathbf{u}, \mathbf{v}, \mathbf{w}$ represent the gas velocity components along the three spatial coordinates; $\mathbf{p}$ is the core gas pressure field; and $p_{\mathrm{ref}}$ is the primary system pressure, governed by the global mass conservation model (Section~\ref{sec:ref-pressure}).
For transient analyses, the system reference pressure $p_{\mathrm{ref}}$ is additionally included as a global dynamic variable to capture the coupled effects of helium inventory variation and system pressure swing.

To optimize computational efficiency, the numerous temperature degrees of freedom associated with multi-batch fuel pebbles are excluded from the global vector. Instead, these are treated as local intermediate variables and eliminated using the Equivalent Low-order Nonlinear Elimination (NLE) method, the theoretical basis of which is documented in Section~\ref{sec:pebbles-temp}.

\paragraph{Primary Circuit Component Sub-Vector ($\mathbf{x}_{\mathrm{circ}}$)}
This sub-vector governs the thermal-hydraulic state of the primary circuit components, providing essential boundary conditions for the core dynamics, as defined in Eq.~\eqref{eq:circ-sub-vector}:
\begin{equation}\label{eq:circ-sub-vector}
\mathbf{x}_{\mathrm{circ}} = \left[ \begin{aligned}
&\mathbf{\dot{m}_{\mathrm{comp}}},\; \overline{\mathbf{T}_{\mathrm{g}}},\; \mathbf{T}_{\mathrm{w}}, \\
&\mathbf{p}_{\mathrm{node}},\; \mathbf{T}_{\mathrm{g,node}}
\end{aligned} \right]^{\mathrm{T}}
\end{equation}
It encompasses two categories of variables: component-level unknowns ($\mathbf{\dot{m}_{\mathrm{comp}}}$, $\overline{\mathbf{T}_{\mathrm{g}}}$, $\mathbf{T}_{\mathrm{w}}$) governed by the Component Model (Section~\ref{sec:component}), and node unknowns ($\mathbf{p}_{\mathrm{node}}$, $\mathbf{T}_{\mathrm{g,node}}$) resolved via the Node Model (Section~\ref{sec:node}).

\subsubsection{Formulation of the Nonlinear Residual Vector}\label{sec:residual-vector}

Following spatial and temporal discretization, the coupled governing equations presented in Section~\ref{sec:models} are assembled into a monolithic nonlinear algebraic system of the form:
\begin{equation}\label{eq:residual-system}
\mathbf{F}(\mathbf{x}) = \mathbf{0}
\end{equation}
where $\mathbf{x} \in \mathbb{R}^{N}$ is the global solution vector defined in Section~\ref{sec:solution-vector}, and $\mathbf{F}: \mathbb{R}^{N} \to \mathbb{R}^{N}$ maps the solution vector to the corresponding residuals. The residual vector inherits the block structure of $\mathbf{x}$ and is organized as:
\begin{equation}\label{eq:residual-blocks}
\mathbf{F}(\mathbf{x}) = \begin{bmatrix} \mathbf{F}_{\mathrm{neut}}(\mathbf{x}) \\[0.5em] \mathbf{F}_{\mathrm{ther}}(\mathbf{x}) \\[0.5em] \mathbf{F}_{\mathrm{circ}}(\mathbf{x}) \end{bmatrix}
\end{equation}
Although each residual block is nominally associated with a specific physical sub-system, it may depend on variables from any sub-vector — this cross-block coupling is precisely the motivation for adopting a monolithic Newton-Krylov solution strategy, as elaborated in Section~\ref{sec:jsnk}.

\paragraph{Neutronic Residual Block ($\mathbf{F}_{\mathrm{neut}}$)}
The neutronic residual block enforces neutron balance and the global power constraint. For each energy group at each mesh cell, the discrete multi-group diffusion residual is constructed from Eq.~\eqref{eq:diffusion} (transient) or Eq.~\eqref{eq:steady} (steady-state) using the finite-volume discretization described in Section~\ref{sec:spatial-temporal}. The delayed neutron precursor concentrations are analytically eliminated within each time step, as derived in Section~\ref{sec:diffusion}, and therefore contribute no independent residual equations. The global power constraint residual, $\iiint_{V} \dot{q}_{\mathrm{nuc}}^{\prime\prime\prime}\,\mathrm{d}V - P_{\mathrm{target}}(t) = 0$ (Eq.~\eqref{eq:power}), is appended to close the neutronic block for either steady-state or transient power-ramp scenarios.

\paragraph{Core Thermal-Hydraulic Residual Block ($\mathbf{F}_{\mathrm{ther}}$)}
The core thermal-hydraulic residual block enforces energy and momentum conservation within the reactor core. Specifically, it comprises:
\begin{itemize}
  \item \textbf{Solid-phase energy residuals:} the discrete solid energy conservation equation (Eq.~\eqref{eq:solid-energy}) is enforced at each mesh cell for the solid temperature field $\mathbf{T}_{\mathrm{s}}$.
  \item \textbf{Gas-phase energy residuals:} the discrete gas energy conservation equation (Eq.~\eqref{eq:gas-energy}) is enforced at each mesh cell for the coolant temperature field $\mathbf{T}_{\mathrm{g}}$.
  \item \textbf{Momentum residuals:} the discrete momentum equations (Eq.~\eqref{eq:flow-momentum}) are enforced at staggered cell faces for each velocity component $\mathbf{u}, \mathbf{v}, \mathbf{w}$.
  \item \textbf{Pressure Poisson residual:} the discrete pressure Poisson equation (Eq.~\eqref{eq:pressure-poisson}), derived from the mass and momentum conservation equations (Section~\ref{sec:coolant-flow}), is enforced at each cell center for the pressure field $\mathbf{p}$.
  \item \textbf{Reference pressure residual (transient only):} the global helium mass conservation equation (Eq.~\eqref{eq:ref-mass-transient}) is enforced for the system reference pressure $p_{\mathrm{ref}}$, as detailed in Section~\ref{sec:ref-pressure}.
\end{itemize}
It is noted that the multi-batch fuel pebble temperatures are treated as local intermediate variables and eliminated via the NLE procedure (Section~\ref{sec:pebbles-temp}); they do not contribute independent residual equations. Similarly, fission product poison concentrations are analytically integrated within the cross-section feedback model (Section~\ref{sec:poisons}) and are excluded from the global residual.

\paragraph{Primary Circuit Residual Block ($\mathbf{F}_{\mathrm{circ}}$)}
The primary circuit residual block enforces the conservation laws for the flow network outside the core. It consists of:
\begin{itemize}
  \item \textbf{Component momentum residuals:} the discrete momentum equation (Eq.~\eqref{eq:flow-momentum}) for each flow component, coupling the component flow rate $\mathbf{\dot{m}_{\mathrm{comp}}}$ with the adjacent node pressures.
  \item \textbf{Component gas energy residuals:} the path-averaged gas energy equation (Eq.~\eqref{eq:flow-gas-energy}) for each component, governing the average coolant temperature $\overline{\mathbf{T}_{\mathrm{g}}}$.
  \item \textbf{Component wall energy residuals:} the wall thermal inertia equation (Eq.~\eqref{eq:flow-wall-energy}) for each component, governing the wall temperature $\mathbf{T}_{\mathrm{w}}$.
  \item \textbf{Node mass conservation residuals:} the pressure Poisson equation (Eq.~\eqref{eq:node-pressure-poisson}) for each node, resolving the node pressure $\mathbf{p}_{\mathrm{node}}$.
  \item \textbf{Node energy conservation residuals:} the gas energy balance equation (Eq.~\eqref{eq:node-energy}) for each node, resolving the node gas temperature $\mathbf{T}_{\mathrm{g,node}}$.
\end{itemize}

\paragraph{Boundary Conditions}
Boundary conditions (vacuum/Albedo, no-slip, adiabatic, and mass/energy sources) are embedded directly into the residuals of the affected cells or nodes, and do not introduce separate equations.

Once assembled, the monolithic nonlinear system $\mathbf{F}(\mathbf{x}) = \mathbf{0}$ is passed to the Jacobian-Split Newton-Krylov solver, the formulation and algorithmic details of which are presented in Section~\ref{sec:jsnk}.

\subsection{Jacobian-Split Newton-Krylov Solution Framework}\label{sec:jsnk}

The monolithic nonlinear system $\mathbf{F}(\mathbf{x}) = \mathbf{0}$ assembled in Section~\ref{sec:discretization} is large and strongly coupled across multiple physics domains. Solving it efficiently requires a numerical method that can handle both the scale of the problem and the complex Jacobian structure arising from multi-physics coupling. This section presents the Jacobian-Split Newton-Krylov (JSNK) method~\cite{liu_jacobian_2025} adopted in TAIHANG, which combines the advantages of the Jacobian-Free Newton-Krylov (JFNK)~\cite{knoll_jacobianfree_2004} and the finite-Difference Jacobian-based Newton-Krylov (DJNK)~\cite{liu_finite_2020} approaches.

\subsubsection{Motivation: The Dense Row and Dense Block Problem}

Within the Newton-Krylov framework, the linearized Newton correction equation at each nonlinear iteration is:
\begin{equation}\label{eq:newton-correction}
\mathbf{J}^{(k)} \delta\mathbf{x}^{(k)} = -\mathbf{F}^{(k)}
\end{equation}
where $\mathbf{J}^{(k)} = \partial\mathbf{F}/\partial\mathbf{x}|_{\mathbf{x}^{(k)}}$ is the Jacobian matrix and $\delta\mathbf{x}^{(k)}$ is the Newton step. Equation~\eqref{eq:newton-correction} is solved approximately by a Krylov subspace method——the Generalized Minimal Residual (GMRES) algorithm——which requires only the action of Jacobian-vector products $\mathbf{J}\cdot\mathbf{v}$.

When the Jacobian is to be formed explicitly (as in the DJNK approach), the graph coloring algorithm~\cite{coleman_estimation_1983, gebremedhin_what_2005} can dramatically reduce the number of function evaluations required by grouping structurally orthogonal columns. However, the coloring number $C$ satisfies $C \ge \max_i(\mathrm{nnz}_i)$, where $\mathrm{nnz}_i$ is the number of non-zero entries in the $i$-th row. A single dense row — one in which nearly every variable contributes a non-zero partial derivative — forces $C$ to approach the total number of unknowns $N$, rendering explicit Jacobian construction prohibitively expensive.

In HTGR multi-physics systems, dense rows and blocks are not numerical artifacts; they arise directly from the physics:

\begin{itemize}
  \item \textbf{Dense rows from integral constraints.} The global power constraint (Eq.~\eqref{eq:power}) depends on $\phi_g$ in all fission-zone cells, producing one dense row per energy group. The primary-circuit mass conservation (Eq.~\eqref{eq:ref-mass-transient}) generates a similar dense row for $p_{\mathrm{ref}}$ across all core gas cells.
  \item \textbf{Dense blocks.} Two blocks in the Jacobian exhibit significantly elevated fill fractions. The off-diagonal coupling from the non-local gamma heating (Section~\ref{sec:heat-production}) produces a dense $\mathbf{J}_{\mathrm{Ts},\phi}$ block — the solid energy residual at each mesh cell depends on neutron flux variables across an extended neighborhood via the gamma deposition kernel (Eq.~\eqref{eq:gamma-heat}), yielding an 18.5\,\% fill rate. The diagonal $\mathbf{J}_{\mathrm{Ts},\mathrm{Ts}}$ block is also dense (8.6\,\% fill): through the cross-section feedback, $T_{\mathrm{s}}$ modulates the neutron flux and hence the gamma heat source, so the solid energy residual at each cell inherits an indirect dependence on $T_{\mathrm{s}}$ across a wide neighborhood. The same mechanism thus produces both dense blocks: $\mathbf{J}_{\mathrm{Ts},\phi}$ through the direct flux dependence of the gamma source, and $\mathbf{J}_{\mathrm{Ts},\mathrm{Ts}}$ through the temperature-to-flux feedback pathway.
\end{itemize}

\begin{figure}[h!]
\centering
\includegraphics[width=\textwidth]{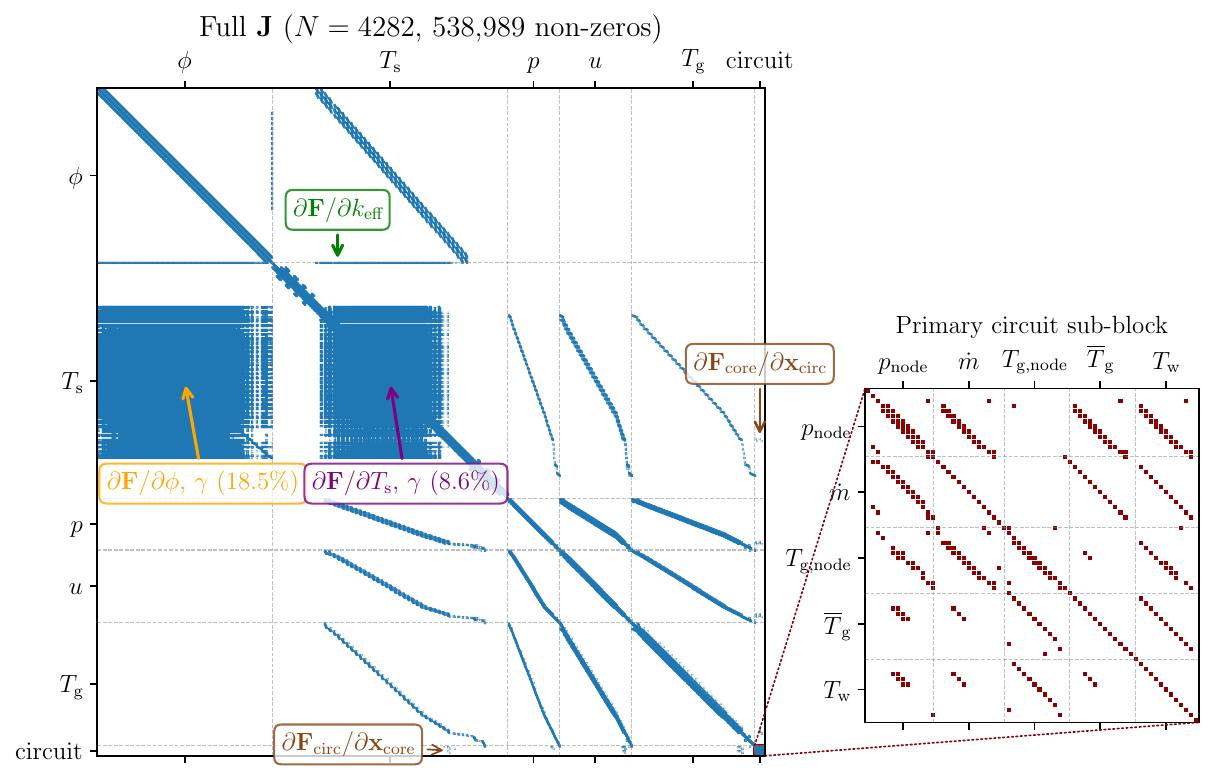}
\caption{Sparsity pattern of the Jacobian, with dense structures and the primary circuit sub-block annotated.}\label{fig:jacobian-spy}
\end{figure}

Fig.~\ref{fig:jacobian-spy} shows the sparsity pattern of the assembled Jacobian ($N = 4282$, 538,989 non-zeros), confirming the structure described above. The six physics blocks are separated by gray dashed lines; the dense $k_{\mathrm{eff}}$ row and the two dense $\gamma$-heating blocks (18.5\,\% and 8.6\,\% fill) are marked by colored arrows. The primary circuit sub-block (red outline) and its five internal sub-fields are shown in the inset.

The JFNK method~\cite{knoll_jacobianfree_2004} circumvents explicit Jacobian storage entirely by evaluating $\mathbf{J}\cdot\mathbf{v}$ via finite differences, and is therefore unaffected by dense rows. However, its major bottleneck is preconditioning: without an explicit Jacobian, only approximate preconditioners (e.g., physics-based block-diagonal) can be constructed, often leading to poor Krylov convergence. The DJNK method~\cite{liu_finite_2020} provides a high-quality preconditioner (the full Jacobian itself), but is crippled by the coloring-number explosion caused by dense rows and blocks. The JSNK method resolves this dilemma by splitting the Jacobian, treating the sparse and dense parts with different strategies.

\subsubsection{Splitting the Residual Function and Jacobian}

The core idea of the JSNK method is to partition both the nonlinear residual vector and the Jacobian matrix into sparse and dense components:
\begin{equation}\label{eq:jsnk-split}
\mathbf{F}(\mathbf{x}) = \mathbf{F}_{\mathrm{A}}(\mathbf{x}) + \mathbf{F}_{\mathrm{B}}(\mathbf{x}), \qquad \mathbf{J}(\mathbf{x}) = \mathbf{J}_{\mathrm{A}}(\mathbf{x}) + \mathbf{J}_{\mathrm{B}}(\mathbf{x})
\end{equation}
where $\mathbf{J}_{\mathrm{A}} = \partial\mathbf{F}_{\mathrm{A}}/\partial\mathbf{x}$ and $\mathbf{J}_{\mathrm{B}} = \partial\mathbf{F}_{\mathrm{B}}/\partial\mathbf{x}$.

The A-part function $\mathbf{F}_{\mathrm{A}}$ retains the local, sparse physics: the diffusion stencil for neutronics, the energy and momentum stencils for core thermal-hydraulics, the pressure Poisson operator, and the component and node conservation equations for the primary circuit. Crucially, the diagonal terms of the dense constraints (e.g., the $k_t$ term in the power constraint, the $p_{\mathrm{ref}}$ term in the mass conservation equation) are kept in $\mathbf{F}_{\mathrm{A}}$ to ensure that $\mathbf{J}_{\mathrm{A}}$ remains non-singular.

The B-part function $\mathbf{F}_{\mathrm{B}}$ collects the contributions that generate dense rows and blocks: the off-diagonal terms of the power constraint and the $p_{\mathrm{ref}}$ constraint (which couple to all neutron fluxes and all cell densities, respectively), and the non-local gamma heating terms (Eq.~\eqref{eq:gamma-heat}) whose spatial non-locality produces dense coupling blocks. It should be noted that most components of $\mathbf{F}_{\mathrm{B}}$ are zero — only the few rows corresponding to integral constraints and the gamma-heating-affected energy equations contain non-zero entries.

This split is designed to satisfy three requirements: (i) $\mathbf{F}_{\mathrm{A}}$ retains as many coupling terms as possible so that $\mathbf{J}_{\mathrm{A}} \approx \mathbf{J}$, yielding an effective preconditioner; (ii) $\mathbf{J}_{\mathrm{A}}$ contains no dense rows or blocks, so the graph coloring algorithm remains efficient; (iii) $\mathbf{J}_{\mathrm{A}}$ is non-singular and can be approximately inverted by incomplete factorization.

\subsubsection{Construction of the Sparse A-Part Jacobian}

\begin{figure}[h!]
\centering
\includegraphics[width=0.6\textwidth]{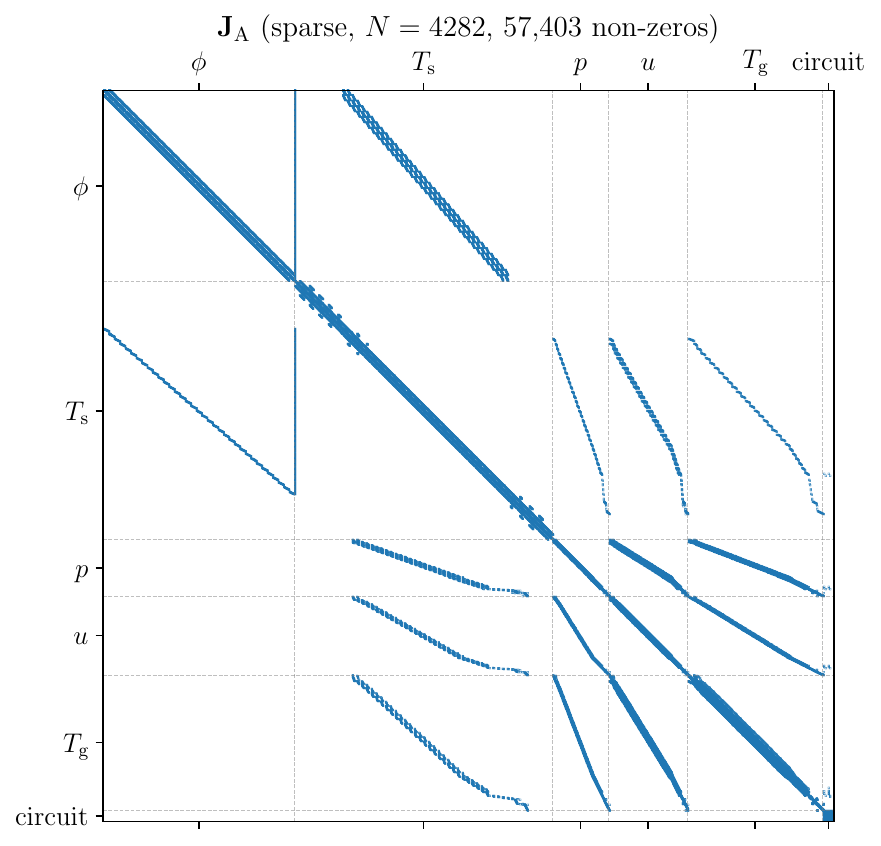}
\caption{Sparsity pattern of $\mathbf{J}_{\mathrm{A}}$ after removing the dense rows and blocks.}\label{fig:jacobian-spy-JA}
\end{figure}

The sparse Jacobian $\mathbf{J}_{\mathrm{A}}$ is constructed explicitly using the finite difference method augmented by graph coloring. The $j$-th column of $\mathbf{J}_{\mathrm{A}}$ is approximated by:
\begin{equation}\label{eq:jac-a-col}
\mathbf{J}_{\mathrm{A}} \mathbf{e}_j \approx \frac{\mathbf{F}_{\mathrm{A}}(\mathbf{x} + \varepsilon_j \mathbf{e}_j) - \mathbf{F}_{\mathrm{A}}(\mathbf{x})}{\varepsilon_j}
\end{equation}
where $\mathbf{e}_j$ is the $j$-th unit vector and the perturbation parameter is chosen individually per variable as $\varepsilon_j = \sqrt{\varepsilon_{\mathrm{mach}}} \cdot \max(1, |x_j|)$, with $\varepsilon_{\mathrm{mach}}$ denoting machine precision~\cite{liu_finite_2020}. Columns that are structurally orthogonal — i.e., share no common non-zero rows — can be evaluated simultaneously within a single function evaluation. The graph coloring algorithm partitions all columns into the minimum number of such groups, so that the total number of $\mathbf{F}_{\mathrm{A}}$ evaluations required equals the coloring number $C_{\mathrm{A}}$. Because dense rows and blocks have been isolated in $\mathbf{F}_{\mathrm{B}}$, $C_{\mathrm{A}}$ remains small and independent of the total problem size. The resulting A-part Jacobian contains only 57,403 non-zeros (10.7\,\% of the full matrix) with a maximum of 35 per row, as shown in Fig.~\ref{fig:jacobian-spy-JA}.

Once constructed, $\mathbf{J}_{\mathrm{A}}$ serves as the preconditioner matrix for the Krylov solver:
\begin{equation}\label{eq:preconditioner}
\mathbf{P} = \mathbf{J}_{\mathrm{A}}
\end{equation}
Because $\mathbf{J}_{\mathrm{A}}$ is a standard sparse matrix, various preconditioning techniques --- including LU/ILU factorization and Algebraic Multigrid (AMG) --- can be directly applied to it in a ``plug-and-play'' manner. Right preconditioning is employed: instead of solving $\mathbf{J}\delta\mathbf{x} = -\mathbf{F}$, the GMRES solver solves $(\mathbf{J}\mathbf{P}^{-1})(\mathbf{P}\delta\mathbf{x}) = -\mathbf{F}$, which clusters the eigenvalues of the iteration matrix and significantly accelerates convergence.

\subsubsection{Matrix-Free B-Part Jacobian-Vector Product}

The dense-part Jacobian $\mathbf{J}_{\mathrm{B}}$ is never explicitly formed. Instead, its action on a Krylov vector $\mathbf{v}$ is evaluated matrix-free via a first-order finite difference approximation~\cite{knoll_jacobianfree_2004}:
\begin{equation}\label{eq:jb-vec-product}
\mathbf{J}_{\mathrm{B}} \cdot \mathbf{v} \approx \frac{\mathbf{F}_{\mathrm{B}}(\mathbf{x} + \varepsilon_{\mathrm{B}} \mathbf{v}) - \mathbf{F}_{\mathrm{B}}(\mathbf{x})}{\varepsilon_{\mathrm{B}}}
\end{equation}
where the scalar perturbation is given by the Brown--Saad formula~\cite{brown_hybrid_1990}:
\begin{equation}\label{eq:eps-b}
\varepsilon_{\mathrm{B}} = \frac{\sqrt{1 + \|\mathbf{x}\|_2} \cdot \sqrt{\varepsilon_{\mathrm{mach}}}}{\|\mathbf{v}\|_2}
\end{equation}

A critical computational advantage of this split is that the evaluation of $\mathbf{F}_{\mathrm{B}}(\mathbf{x} + \varepsilon_{\mathrm{B}}\mathbf{v})$ is inexpensive: because most components of $\mathbf{F}_{\mathrm{B}}$ are identically zero, only the few non-zero rows — the power constraint, the $p_{\mathrm{ref}}$ constraint, and the gamma-heating energy rows — need to be evaluated. On the steady-state benchmark of Section~\ref{sec:jsnk-benchmark}, the total $\mathbf{J}\cdot\mathbf{v}$ cost per Newton step is 0.29\,s, of which $\mathbf{J}_{\mathrm{A}}\!\cdot\!\mathbf{v}$ (explicit sparse matrix-vector product) accounts for only 0.04\,s and the matrix-free $\mathbf{J}_{\mathrm{B}}\!\cdot\!\mathbf{v}$ for 0.25\,s. In a pure JFNK approach, the entire $\mathbf{J}\!\cdot\!\mathbf{v}$ would require a full $\mathbf{F}(\mathbf{x})$ evaluation — an order of magnitude more expensive than the combined JSNK matvec; a detailed performance analysis of the JSNK method is provided in Ref.~\cite{liu_jacobian_2025}.

\subsubsection{Combined JSNK Algorithm}

Assembling the two components, the complete Jacobian-vector product in each GMRES iteration is computed as:
\begin{equation}\label{eq:jsnk-matvec}
\mathbf{J} \cdot \mathbf{v} \;=\; \mathbf{J}_{\mathrm{A}} \cdot \mathbf{v} \;+\; \frac{\mathbf{F}_{\mathrm{B}}(\mathbf{x} + \varepsilon_{\mathrm{B}} \mathbf{v}) - \mathbf{F}_{\mathrm{B}}(\mathbf{x})}{\varepsilon_{\mathrm{B}}}
\end{equation}
where $\mathbf{J}_{\mathrm{A}} \cdot \mathbf{v}$ is an ordinary sparse matrix-vector product and the second term is the matrix-free B-part contribution.

The overall JSNK algorithm proceeds as follows:
\begin{enumerate}
  \item \textbf{Initialization.} Set initial guess $\mathbf{x}^{(0)}$ and Newton iteration counter $k = 0$.
  \item \textbf{Evaluate residuals.} Compute $\mathbf{F}_{\mathrm{A}}^{(k)}$ and $\mathbf{F}_{\mathrm{B}}^{(k)}$, and assemble $\mathbf{F}^{(k)} = \mathbf{F}_{\mathrm{A}}^{(k)} + \mathbf{F}_{\mathrm{B}}^{(k)}$. If $\|\mathbf{F}^{(k)}\|_2 < \varepsilon_{\mathrm{abs}}$ or $\|\mathbf{F}^{(k)}\|_2 / \|\mathbf{F}^{(0)}\|_2 < \varepsilon_{\mathrm{rel}}$, terminate.
  \item \textbf{Construct preconditioner.} Form $\mathbf{J}_{\mathrm{A}}^{(k)}$ explicitly using graph coloring (Eq.~\eqref{eq:jac-a-col}), then form its preconditioner, e.g.\ via ILU factorization: $\mathbf{P}^{(k)} = \mathrm{ILU}(\mathbf{J}_{\mathrm{A}}^{(k)})$.
  \item \textbf{GMRES inner solve.} Solve $\mathbf{J}^{(k)} \delta\mathbf{x}^{(k)} = -\mathbf{F}^{(k)}$ approximately via right-preconditioned GMRES. Each GMRES iteration evaluates the matrix-vector product via Eq.~\eqref{eq:jsnk-matvec} and applies $\mathbf{P}^{-1}$. The GMRES convergence tolerance is set adaptively to the forcing term $\eta_k = \|\mathbf{F}^{(k)}\|_2 / \|\mathbf{F}^{(k-1)}\|_2$, ensuring super-linear convergence of the outer Newton iteration while avoiding over-solving.
  \item \textbf{Update.} $\mathbf{x}^{(k+1)} = \mathbf{x}^{(k)} + \delta\mathbf{x}^{(k)}$, $k \leftarrow k + 1$, and return to step 2.
\end{enumerate}

As the Newton iteration approaches the root, the forcing term $\eta_k$ decreases, the GMRES tolerance tightens, and the convergence rate accelerates — the characteristic super-linear convergence of the Newton-Krylov family. In contrast, Picard (fixed-point) iteration converges at best linearly and may stagnate when physical coupling is strong.

\subsubsection{Summary Comparison}

\begin{table}[htbp]
\centering
\small
\caption{Comparison of JFNK, DJNK, and JSNK methods.}
\label{tab:jsnk-comparison}
\begin{tabular}{p{2.5cm} p{3.5cm} p{3.5cm} p{3.5cm}}
\toprule
 & \textbf{JFNK} & \textbf{DJNK} & \textbf{JSNK} \\
\midrule
Jacobian storage & None & Full $\mathbf{J}$ & $\mathbf{J}_{\mathrm{A}}$ only (sparse) \\[0.3em]
Preconditioner & Physics-based (approx.) & Full $\mathbf{J}$ & $\mathbf{J}_{\mathrm{A}}$ (sparse part) \\[0.3em]
Dense row / block & Unaffected & Coloring explodes & Split to $\mathbf{F}_{\mathrm{B}}$ (matrix-free) \\[0.3em]
J$\cdot$v cost & One full $\mathbf{F}$ eval. & One sparse MV & $\mathbf{J}_{\mathrm{A}}\!\cdot\!\mathbf{v}$ $+$ partial $\mathbf{F}_{\mathrm{B}}$ eval. \\
\bottomrule
\end{tabular}
\end{table}

Table~\ref{tab:jsnk-comparison} summarizes the key algorithmic differences among the JFNK, DJNK, and JSNK methods. JSNK inherits JFNK's robustness against dense rows and blocks while providing a substantially better preconditioner. The explicitly formed $\mathbf{J}_{\mathrm{A}}$ yields a much stronger approximation to the true Jacobian than the approximate physics-based preconditioners typically constructed in JFNK. Compared with DJNK, JSNK avoids the coloring-number explosion by relegating dense contributions to the matrix-free B-part, while still constructing an effective preconditioner from the sparse A-part. Numerical performance comparisons for TAIHANG applications are presented in Section~\ref{sec:performance}.

\subsection{Solution Stabilization and Acceleration}\label{sec:stabilization-acceleration}

\subsubsection{Globally Convergent Modified Newton Method}\label{sec:global-newton}

The Newton method as described in Section~\ref{sec:jsnk} possesses only local convergence: when the initial guess lies far from the solution, the full Newton step $\delta\mathbf{x}^{(k)}$ may increase rather than decrease the nonlinear residual~\cite{knoll_jacobianfree_2004}. For the multi-physics system assembled in Section~\ref{sec:discretization}, this issue is compounded by two factors. First, the $k$-eigenvalue formulation admits multiple mathematical solutions; only the fundamental eigenmode, whose flux and temperature distributions are everywhere positive, is physically meaningful. The standard Newton iteration may instead converge to a high-order eigenmode --- whose eigenvector contains sign changes --- if the initial guess falls within its convergence basin~\cite{liu_modified_2022}. Second, the strong nonlinearities introduced by temperature-dependent cross sections and convective heat transfer in the coolant can cause the Newton correction to overshoot, leading to divergence or residual stagnation~\cite{liu_modified_2023}. To address both difficulties, two complementary globalization strategies are adopted in TAIHANG: physical modifications to the intermediate iterate, and a backtracking line search on the Newton step.

The first strategy enforces physical admissibility of the solution vector at each Newton iteration, following Liu et al.~\cite{liu_modified_2022}:
\begin{enumerate}
  \item \textbf{Eigenvector positivity enforcement (M1).} After each Newton update, any negative components in the neutron flux and temperature sub-vectors are replaced by their absolute values. The physical basis is that the fundamental eigenmode possesses strictly positive flux and temperature distributions, whereas high-order eigenmodes inevitably contain sign changes. This operation steers the iterate away from non-physical convergence basins.
  \item \textbf{$k$-eigenvalue correction (M2).} The eigenvalue variable is replaced by $\sqrt{k \cdot \hat{k}}$, where $\hat{k}$ is the Rayleigh quotient computed from the current flux iterate --- the ratio of total neutron production rate (fission source) to total neutron disappearance rate (leakage plus absorption). Whereas the Newton correction for $k$ relies solely on local gradient information, the Rayleigh quotient injects global physical information into the search direction, preventing the eigenvalue from drifting toward a non-physical value.
\end{enumerate}

The additional cost of these modifications is negligible --- two inner-product evaluations per Newton step --- compared with the cost of a full residual evaluation. Importantly, both modifications are silent near the solution: as the iterate approaches the fundamental eigenmode, the flux and temperature components become naturally positive (M1 is silent) and the eigenvalue converges to its Rayleigh quotient (M2 is silent). The method therefore reduces to standard Newton iteration in the terminal phase, preserving the super-linear local convergence rate.

However, the physical modifications alone are insufficient when strong thermal-hydraulic nonlinearities are present~\cite{liu_modified_2023}. A backtracking line search is therefore applied to the Newton step:
\begin{equation}\label{eq:line-search}
\mathbf{x}^{(k+1)} = \mathbf{x}^{(k)} + \alpha_k\,\delta\mathbf{x}^{(k)}
\end{equation}
where the damping factor $\alpha_k \in (0, 1]$ is initialized to unity and repeatedly halved until the Armijo sufficient-decrease condition,
\begin{equation}\label{eq:armijo}
\|\mathbf{F}(\mathbf{x}^{(k)} + \alpha_k\delta\mathbf{x}^{(k)})\|_2 \le (1 - \tau\alpha_k)\,\|\mathbf{F}(\mathbf{x}^{(k)})\|_2, \quad \tau = 10^{-4}
\end{equation}
is satisfied. When the full Newton step already decreases the residual norm, $\alpha_k = 1$ is accepted without backtracking and no additional function evaluations are incurred. The backtracking parameters follow standard practice~\cite{knoll_jacobianfree_2004}. Together with the JSNK Jacobian-split preconditioner (Section~\ref{sec:jsnk}), this framework provides a robust globalization strategy: the sparse A-part Jacobian supplies an effective preconditioner for each inner GMRES iteration, while the physical modifications and line search ensure that each outer Newton step makes monotonic progress toward the physically correct solution.

\subsubsection{Sequential Field Initialization}\label{sec:initial-guess}

The globalization strategies of Section~\ref{sec:global-newton} make each Newton step robust, but the steady-state solve converges faster and more reliably when the iteration starts from a physically consistent state. A cheap strategy for producing such a state is therefore needed as well.

For the HTGR multi-physics system, this dependence is particularly strong. The equations assembled in Section~\ref{sec:discretization} couple neutronics, porous-medium flow, solid and gas heat transfer, and primary circuit hydraulics through strongly nonlinear feedback. A naive initial guess (zero or uniform fields) is typically far from the physical solution.

TAIHANG addresses this through a sequential initialization: each field is solved once in physical dependency order, consuming the output of the preceding stages. Each single-field solve uses the same JSNK framework (Section~\ref{sec:jsnk}) as the fully-coupled calculation, so no separate solver code is required. No back-coupling is performed --- the fully-coupled Newton iteration that follows handles global consistency.

The initialization proceeds as follows:
\begin{enumerate}
    \item \textbf{Pressure field.} The pressure Poisson equation~\eqref{eq:pressure-poisson} is solved via JSNK over the full primary circuit (core and circuit components) with an estimated flow resistance distribution.
    \item \textbf{Velocity field.} The momentum equations (Sections~\ref{sec:coolant-flow} and~\ref{sec:primary-circuit}) are solved via JSNK over the full primary circuit, using the pressure field from step~1.
    \item \textbf{Pressure-velocity field.} Steps~1 and~2 provide a reasonable initial guess; the pressure and momentum equations are then solved simultaneously via JSNK over the full primary circuit.
    \item \textbf{Neutron field.} The eigenvalue diffusion equation~\eqref{eq:steady} is solved (core only) with a uniform temperature guess, yielding the initial flux distribution and $k_{\mathrm{eff}}$.
    \item \textbf{Solid temperature field.} The solid energy equation~\eqref{eq:solid-energy} is solved (core only) using the fission heat source from the neutron solution.
    \item \textbf{Coolant temperature field.} The gas energy equation~\eqref{eq:gas-energy} is solved over the full primary circuit (core and components), driven by convective heat transfer from the solid to the coolant.
\end{enumerate}

The resulting field solutions are assembled into the global state vector $\mathbf{x}^{(0)}$ defined in Section~\ref{sec:solution-vector}, which serves as the initial guess for the fully-coupled JSNK Newton iteration. Because each field has been individually solved with physically consistent boundary conditions and source terms, $\mathbf{x}^{(0)}$ is typically close enough to the solution for Newton to converge within a few iterations.

For transient calculations, no separate initialization is required: the converged steady-state solution provides the initial condition. The sequential initialization is therefore a one-time pre-processing step incurred only at the start of a steady-state calculation; its cost (0.51\,s) is modest relative to the fully-coupled Newton solve (1.09\,s) that follows, as detailed in Section~\ref{sec:performance}.

\subsubsection{Non-linear Elimination Method for Multi-batch Pebbles}\label{sec:nlem}

As described in Section~\ref{sec:pebbles-temp}, the heterogeneous multi-batch fuel pebble model tracks the one-dimensional radial temperature distribution of every burnup batch together with inter-batch radiative heat exchange within each macroscopic mesh cell. Including these local variables directly in the global Newton vector $\mathbf{x}$ (Section~\ref{sec:solution-vector}) would inflate its dimension by approximately two orders of magnitude --- for a core with $M$ mesh cells, 15 batches, and 10 radial layers per pebble, the local temperature unknowns alone number $150M$, rendering the fully-coupled Newton iteration prohibitively expensive.

A natural remedy is the Nonlinear Elimination (NLE) technique~\cite{zhang_efficient_2018, wu_multi-level_2022}, which partitions the system into global variables $\mathbf{x}$ (neutronics and thermal-hydraulics) and local variables $\mathbf{x}_{\mathrm{peb}}$ (multi-batch pebble temperatures). The local variables are eliminated by solving a nested sub-problem, formally expressed as a mapping $\mathbf{x}_{\mathrm{peb}} = \mathbf{g}(\mathbf{x})$, so that the global residual function becomes:
\begin{equation}
\mathbf{F}_{\mathrm{NLE}}(\mathbf{x}) = \mathbf{F}\bigl(\mathbf{x}, \mathbf{g}(\mathbf{x})\bigr)
\label{eq:nle-residual}
\end{equation}

In the multi-batch setting, however, inter-batch radiative coupling makes each evaluation of $\mathbf{g}(\mathbf{x})$ a nonlinear system requiring nested iteration over batches. Because the standard NLE framework executes this nested solve at \emph{every} evaluation of $\mathbf{F}_{\mathrm{NLE}}$ --- including the numerous evaluations inside the Jacobian construction (Eq.~\eqref{eq:jac-a-col}) and the matrix-vector products (Eq.~\eqref{eq:jb-vec-product}) --- the cumulative cost becomes prohibitive. An alternative is the operator-splitting NLE (NLE-OS) scheme~\cite{liu_nlem_el}, which performs the local elimination only at the beginning of each Newton step and freezes the pebble-related variables during Jacobian evaluations:
\begin{equation}
\mathbf{F}_{\mathrm{NLE-OS}}(\mathbf{x}) = \mathbf{F}\bigl(\mathbf{x}, \mathbf{x}_{\mathrm{peb}}^{\mathrm{fixed}}\bigr)
\label{eq:nle-os-residual}
\end{equation}

This drastically reduces per-iteration cost, but the frozen Jacobian destroys consistency and can lead to severely degraded convergence or divergence in transient simulations with large time steps.

TAIHANG resolves this efficiency--convergence dilemma through an Equivalent Low-order Nonlinear Elimination (NLE-EL) approach~\cite{liu_nlem_el}. The key idea is to replace the expensive full multi-batch pebble model \emph{inside} the Jacobian evaluation routines with a mathematically rigorous low-order equivalent operator $\bar{\mathbf{g}}(\mathbf{x})$, which homogenizes the multiple burnup batches at each mesh cell into a single equivalent pebble with effective volumetric properties --- a homogenized volumetric heat capacity, an effective thermal conductivity, and an equivalent heat source that preserves the total fission power of all batches. The discrepancy between the low-order model and the full multi-batch model,
\begin{equation}
\boldsymbol{\delta}_{\mathrm{LO}} = \mathbf{g}(\mathbf{x}) - \bar{\mathbf{g}}(\mathbf{x})
\label{eq:delta-lo}
\end{equation}
is computed and fixed at the beginning of each Newton step. The residual function used for Jacobian evaluations then becomes:
\begin{equation}
\mathbf{F}_{\mathrm{NLE-EL}}(\mathbf{x}) = \mathbf{F}\bigl(\mathbf{x}, \bar{\mathbf{g}}(\mathbf{x}) + \boldsymbol{\delta}_{\mathrm{LO}}\bigr)
\label{eq:nle-el-residual}
\end{equation}
Because $\bar{\mathbf{g}}(\mathbf{x})$ involves only a single homogenized batch with no inter-batch radiative coupling, it eliminates the nested iteration entirely from the Jacobian construction and matrix-vector product steps. The correction term $\boldsymbol{\delta}_{\mathrm{LO}}$, held constant during each Jacobian evaluation, ensures that the converged solution is identical to that of the standard NLE scheme, preserving tight coupling consistency and Newton convergence.

\begin{figure}[h!]
    \centering
    \includegraphics[width=\columnwidth]{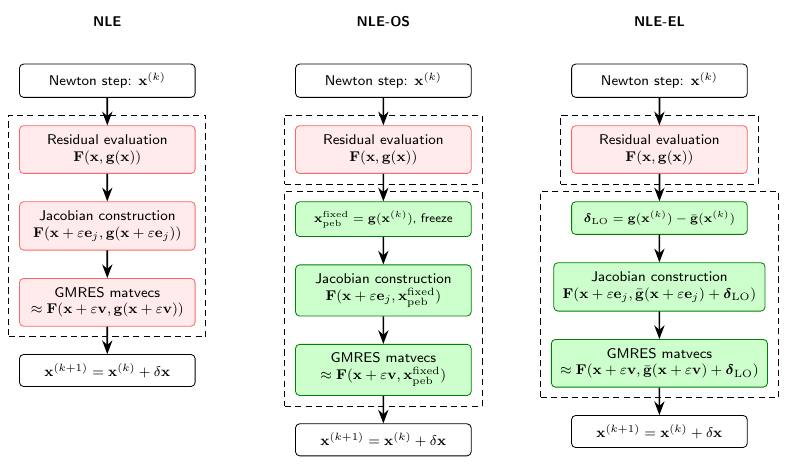}
    \caption{Per-Newton-step workflow of the three NLE variants (red: full multi-batch model; green: cheap substitute).}
    \label{fig:nle-comparison}
\end{figure}
    
Fig.~\ref{fig:nle-comparison} illustrates the per-Newton-step computational workflow for each variant. In the figure, red-bordered blocks invoke the expensive full multi-batch model $\mathbf{g}(\mathbf{x})$; green-bordered blocks use cheap substitutes. Only NLE-EL combines an exact residual (a single $\mathbf{g}$ call) with a Jacobian that preserves first-order pebble--macro coupling through the low-order operator $\bar{\mathbf{g}}$.

Table~\ref{tab:nle-comparison} summarizes the key distinctions among the three NLE variants. In all three schemes, the convergence check at each Newton step is performed on the standard NLE residual $\mathbf{F}_{\mathrm{NLE}}$ (Eq.~\eqref{eq:nle-residual}), which uses the full multi-batch model $\mathbf{g}(\mathbf{x})$. The schemes differ only in how the Jacobian matrix and its action on Krylov vectors are evaluated. 

\begin{table}[htbp]
\centering
\small
\caption{Comparison of NLE variants for multi-batch pebble temperature elimination.}
\label{tab:nle-comparison}
\begin{tabular}{p{3.0cm} p{3.4cm} p{3.4cm} p{3.4cm}}
\toprule
 & \textbf{NLE (rigorous)} & \textbf{NLE-OS (operator-split)} & \textbf{NLE-EL (equivalent low-order)} \\
\midrule
Residual model & $\mathbf{g}(\mathbf{x})$, full multi-batch & $\mathbf{g}(\mathbf{x})$, full multi-batch & $\mathbf{g}(\mathbf{x})$, full multi-batch \\[0.3em]
Jacobian model & $\mathbf{g}(\mathbf{x})$, full multi-batch & $\mathbf{x}_{\mathrm{peb}}^{\mathrm{fixed}}$, frozen & $\bar{\mathbf{g}}(\mathbf{x})+\boldsymbol{\delta}_{\mathrm{LO}}$, homogenized single-batch \\[0.3em]
Calls to $\mathbf{g}(\mathbf{x})$ per step & $C_{\mathrm{A}}+1+N_{\mathrm{Krylov}}$ & $1$ & $1$ \\[0.3em]
Jacobian accuracy & Exact & Poor (no pebble--macro feedback) & Good (preserves 1\textsuperscript{st}-order coupling) \\[0.3em]
Newton convergence & Superlinear/quadratic & Degraded linear & Superlinear \\
\bottomrule
\end{tabular}
\end{table}

Extensive numerical verification confirms that the NLE-EL scheme achieves perfect numerical equivalence to the standard NLE reference while reducing the computational cost by approximately two orders of magnitude; detailed results are provided in~\cite{liu_nlem_el}. In TAIHANG, NLE-EL serves as a dimensionality-reduction layer between the global JSNK solution framework (Section~\ref{sec:jsnk}) and the local multi-batch pebble thermal subsystem, and is applied in both steady-state and transient calculations; representative performance data are presented in Section~\ref{sec:acceleration}.

\subsubsection{Adaptive Time Stepping}\label{sec:adaptive-time}

In transient calculations, the rate of physical change can vary dramatically over the course of an accident sequence --- rapid during prompt-critical excursions or abrupt control actions, yet nearly quasi-steady during long-term decay heat removal phases. Using a fixed time step forces a compromise: small steps waste computation in slow phases, while large steps risk accuracy loss in fast phases.

Adaptive time-step control addresses this by dynamically adjusting $\Delta t$ according to the instantaneous rate of change of key physical quantities: the step is automatically reduced where physics evolve rapidly to preserve accuracy, and enlarged where physics evolve slowly to skip unnecessary computation.

TAIHANG's JSNK method is particularly well-suited for adaptive time stepping. Because JSNK is a fully-implicit, simultaneously-coupled method, it guarantees numerical stability even at large time steps --- unlike operator-splitting or semi-implicit schemes whose stability is bounded by the fastest local time scale. This means the adaptive controller has a wide dynamic range: $\Delta t$ can grow freely in slow phases without triggering numerical instability.

The adaptive time-step controller in TAIHANG operates on a general principle. Let $\phi$ be a monitored physical quantity, $\Delta\phi^{(n)}$ its change over time step $n$ (expressed in relative or absolute form as appropriate), and $\varepsilon_\phi$ a user-specified tolerance. The next time step $\Delta t^{(n+1)}$ is bounded by:

\begin{equation}
\frac{\Delta t^{(n+1)}}{\Delta t^{(n)}} \le \frac{\varepsilon_\phi}{\Delta\phi^{(n)}}
\label{eq:adaptive-dt-general}
\end{equation}

That is, the larger the change observed in the previous step, the more the next step is constrained; conversely, when the system evolves slowly ($\Delta\phi^{(n)}$ small), the controller allows the step to grow. Multiple such criteria may be applied simultaneously; the most restrictive bound is adopted. In TAIHANG, three quantities are monitored, one for each of the neutron, temperature, and flow fields: the relative change in core fission power ($\varepsilon = 0.5\%$), the maximum absolute change in macroscopic solid temperature across all mesh cells ($\varepsilon = 0.5\,^{\circ}\mathrm{C}$), and the absolute change in the system reference pressure $p_{\mathrm{ref}}$ ($\varepsilon = 5$\,kPa). Additional lower and upper bounds ($\Delta t_{\min}$, $\Delta t_{\max}$) are imposed to prevent pathologically small or large steps.

Adaptive time-step control compresses the temporal dimension by reducing the \emph{number} of time steps, but it does not reduce the cost of each individual step. To compress the per-step cost as well, TAIHANG deploys a complementary strategy: Jacobian lagging, described next.

\subsubsection{Jacobian Lagging}\label{sec:jacobian-lagging}

In the standard JSNK Newton iteration, the Jacobian matrix is recomputed at each iteration $k$ from the current solution vector $\mathbf{x}^{(k)}$, and the linear correction equation~\eqref{eq:newton-correction} is solved. This yields quadratic convergence within the convergence basin with the fewest Newton iterations per time step. However, Jacobian assembly and preconditioner construction are expensive, typically accounting for approximately 50\% of the per-iteration cost (Section~\ref{sec:cost-breakdown}). In transient calculations, where each time step requires several Newton iterations, this cost multiplies and can dominate the total runtime.

TAIHANG addresses this through an adaptive Jacobian update (Jacobian lagging) strategy. Within each time step, the Jacobian is computed only at the first Newton iteration and then frozen (lagged) for all subsequent iterations within that step. Each subsequent iteration reevaluates only the residual vector, solving
\begin{equation}
\mathbf{J}_{\mathrm{old}} \cdot \delta\mathbf{x} = -\mathbf{F}_{\mathrm{new}}(\mathbf{x})
\label{eq:jacobian-lagging}
\end{equation}
where $\mathbf{J}_{\mathrm{old}}$ is the Jacobian from the first iteration and $\mathbf{F}_{\mathrm{new}}$ is the residual evaluated at the current (updated) solution. This replaces repeated Jacobian assembly and preconditioner factorization with a single residual evaluation per iteration --- at a fraction of the cost. The convergence rate degrades from quadratic to linear, but the per-iteration savings normally outweigh the modest increase in iteration count.

The lag interval is not fixed but adapts dynamically to the local convergence behavior.
After each Newton iteration and its associated line search, the convergence-rate ratio
$r = \|\mathbf{F}_{\mathrm{new}}\|_2 \,/\, \|\mathbf{F}_{\mathrm{old}}\|_2$ is computed,
where $\|\mathbf{F}_{\mathrm{old}}\|_2$ and $\|\mathbf{F}_{\mathrm{new}}\|_2$ are the
residual norms at the previous and current Newton iterations, respectively.
Three rules, evaluated in strict priority order, govern the adjustment:
\begin{enumerate}
\item $r \ge 1.0$ --- the residual did not decrease; the Jacobian is dangerously stale.
The lag is reset to $1$, forcing an immediate Jacobian update at the next iteration.
\item $r > 0.7$ --- convergence is slow; the Jacobian is insufficiently accurate.
The lag interval is halved to restore faster convergence.
\item $r < 0.3$ --- convergence is rapid; the Jacobian remains sufficiently accurate to
permit more aggressive reuse. The lag is incremented by~1, capped at a user-specified
maximum $L_{\max}$.
\end{enumerate}
For $0.3 \le r \le 0.7$, the lag is held unchanged.
Both the Jacobian and the preconditioner are lagged in synchrony.
At the start of each time step, the Jacobian is always updated, since the change of
physical state across a time step generally warrants a fresh evaluation.
Typical $L_{\max}$ values are $10$ for transient calculations.

Adaptive time-step control (Section~\ref{sec:adaptive-time}) naturally supports Jacobian lagging by bounding the per-step solution change, so that the lagged Jacobian remains sufficiently accurate. The two strategies are therefore complementary and multiplicative in their combined effect: adaptive time stepping reduces the \emph{number} of time steps, while Jacobian lagging reduces the cost \emph{within} each time step. In TAIHANG, they are deployed together; the combined effect is quantified in Section~\ref{sec:acceleration}.

\subsection{Numerical Settings and Convergence Criteria}\label{sec:settings}

The JSNK solution framework described in the preceding sections involves three nested convergence loops: an outer nonlinear Newton iteration (Section~\ref{sec:jsnk}), an inner linear Krylov iteration for each Newton correction, and --- where the multi-batch pebble model is active --- an intermediate nonlinear elimination loop (Section~\ref{sec:nlem}). This section consolidates the convergence criteria and default tolerances adopted at each level.

\textbf{Linear (Krylov) Convergence.}
The Generalized Minimal Residual (GMRES) method with right-preconditioning is employed as the linear solver within the JSNK framework. To preserve numerical stability and orthogonality in the Krylov subspace, the Modified Gram-Schmidt (MGS) process is used during the Arnoldi procedure. The GMRES iteration terminates when the relative residual satisfies:
\begin{equation}
\frac{\|\mathbf{J}\delta\mathbf{x} + \mathbf{F}\|_2}{\|\mathbf{F}\|_2} \le \varepsilon_{\mathrm{lin}}, \quad \varepsilon_{\mathrm{lin}} = 10^{-8}
\label{eq:linear-convergence}
\end{equation}

\textbf{Nonlinear (Newton) Convergence.}
The global Newton iteration is considered converged when any of the following three conditions is satisfied:
\begin{subequations}
\begin{align}
\|\mathbf{F}(\mathbf{x})\|_2 &\le \varepsilon_{\mathrm{nl}}^r \|\mathbf{F}(\mathbf{x}_0)\|_2, \quad \varepsilon_{\mathrm{nl}}^r = 10^{-8} \label{eq:newton-conv-relres} \\
\|\delta\mathbf{x}\|_2 &\le \varepsilon_{\mathrm{nl}}^u \|\mathbf{x}\|_2, \quad \varepsilon_{\mathrm{nl}}^u = 10^{-10} \label{eq:newton-conv-relupdate} \\
\|\mathbf{F}(\mathbf{x})\|_2 &\le \varepsilon_{\mathrm{nl}}^a, \quad \varepsilon_{\mathrm{nl}}^a = 10^{-6} \label{eq:newton-conv-absres}
\end{align}
\label{eq:newton-convergence}
\end{subequations}
Criterion~\eqref{eq:newton-conv-relres} requires the residual to be reduced by ten orders of magnitude relative to its value at the beginning of the time step. Criterion~\eqref{eq:newton-conv-relupdate} guards against stalling, where the correction vector becomes negligible while the residual remains above the relative threshold. Criterion~\eqref{eq:newton-conv-absres} provides a fallback when the initial residual is already small.

\textbf{Multi-batch Pebble (NLE) Convergence.}
For the nonlinear elimination of pebble temperatures (Section~\ref{sec:nlem}), a nested two-level iteration strategy is applied:
\begin{itemize}
    \item \textbf{Inner iterations} --- Convergence is reached when the maximum variation in pebble radial layer temperatures satisfies $\max|\Delta T_{\mathrm{layer}}| < 10^{-4}$, with a hard limit of 5 iterations.
    \item \textbf{Outer iterations} --- Convergence is reached when the net radiative heat exchange summed over all pebble batches falls below $10^{-9} \times \dot{q}_{\mathrm{nuc}}^{\prime\prime\prime}$, with a hard limit of 5 iterations.
\end{itemize}
The tight outer tolerance ensures that the eliminated pebble temperatures remain consistent with the global solution to high accuracy, preserving the tight coupling property of the original fully-implicit formulation.

All tolerances reported here are the default values adopted in the numerical studies of Section~\ref{sec:verification}.

\subsection{Overall Computational Workflow}\label{sec:workflow}

The preceding sections have introduced the individual components of the TAIHANG solution framework: the JSNK split formulation (Section~\ref{sec:jsnk}), the four stabilization and acceleration techniques (Section~\ref{sec:stabilization-acceleration}), and the multi-level convergence criteria (Section~\ref{sec:settings}). This section consolidates these components into a unified computational workflow.

The overall solution procedure is summarized in Fig.~\ref{fig:workflow} and proceeds as follows. For a steady-state calculation, the Sequential Field Initialization (Section~\ref{sec:initial-guess}) is first executed to produce a physics-informed initial guess $\mathbf{x}^{(0)}$. The steady-state coupled system $\mathbf{F}(\mathbf{x}) = \mathbf{0}$ is then solved via JSNK, yielding the converged steady-state solution. For transient calculations, this converged steady-state solution serves as the initial condition at $t = 0$, and the calculation enters the transient time loop. Within each time step, the adaptive time-step controller (Section~\ref{sec:adaptive-time}) determines $\Delta t^{(n+1)}$ from the convergence history of the preceding step via Eq.~\eqref{eq:adaptive-dt-general}. For transient calculations, at the beginning of each time step, the Transient Boundary Control and Ramp module (Section~\ref{sec:boundary-control}) is applied to update boundary conditions according to the prescribed ramp models---including inlet temperature, mass flow rate, control rod position, et.al., (Table~\ref{tab:Ramp-models}). These perturbations break the steady-state equilibrium and drive the transient system response. Each time step then executes a Newton iteration loop:

\begin{figure}[htbp]
    \centering
    \includegraphics[width=0.9\columnwidth]{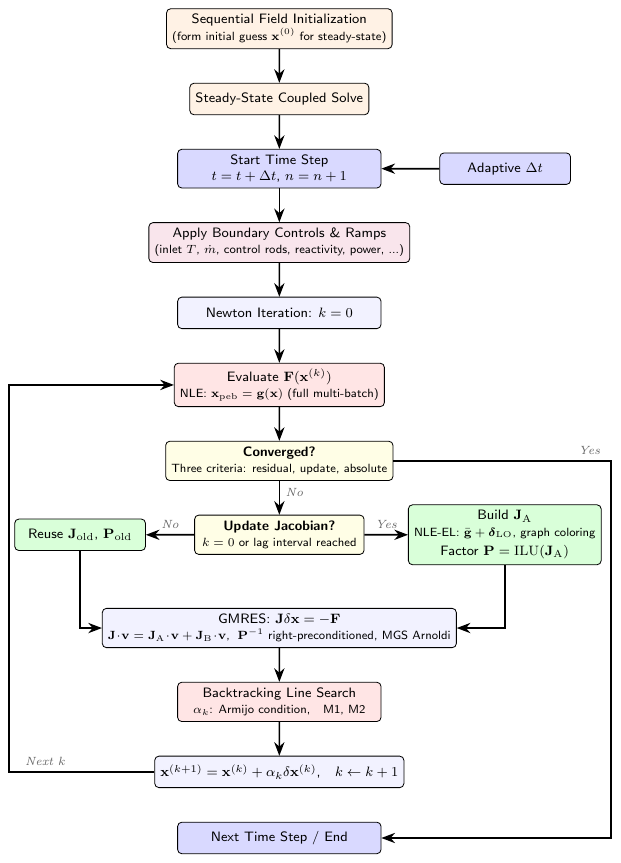}
    \caption{Overall computational workflow of the JSNK solution in TAIHANG framework.}
    \label{fig:workflow}
\end{figure}
    
\begin{enumerate}
    \item \textbf{Residual evaluation.} The full nonlinear residual $\mathbf{F}(\mathbf{x}^{(k)})$ is evaluated. Inside this evaluation, the multi-batch pebble temperatures are eliminated via standard Nonlinear Elimination (Section~\ref{sec:nlem}): given the current macroscopic fields $\mathbf{x}^{(k)}$, the nested pebble sub-problem --- including inter-batch radiative exchange and temperature-dependent material properties --- is solved to convergence, yielding $\mathbf{x}_{\mathrm{peb}} = \mathbf{g}(\mathbf{x})$ (Eq.~\eqref{eq:nle-residual}). The pebble temperatures are local intermediate variables and never enter the global Newton vector.
    \item \textbf{Convergence check.} The three Newton convergence criteria (Eqs.~\eqref{eq:newton-convergence}) are evaluated. If any is satisfied, the Newton iteration terminates and the calculation advances to the next time step.
    \item \textbf{Jacobian update decision.} If the current iteration is the first of the time step, or if the Jacobian lagging interval (Section~\ref{sec:adaptive-time}) has been reached, a new Jacobian must be constructed. At this point, the discrepancy between the full multi-batch model and its low-order equivalent is computed once: $\boldsymbol{\delta}_{\mathrm{LO}} = \mathbf{g}(\mathbf{x}^{(k)}) - \bar{\mathbf{g}}(\mathbf{x}^{(k)})$ (Eq.~\eqref{eq:delta-lo}), where $\bar{\mathbf{g}}$ is the single-batch homogenized operator. For all subsequent residual evaluations inside the Jacobian construction and GMRES matvecs, the NLE-EL formulation (Eq.~\eqref{eq:nle-el-residual}) replaces the expensive $\mathbf{g}(\mathbf{x})$ with $\bar{\mathbf{g}}(\mathbf{x}) + \boldsymbol{\delta}_{\mathrm{LO}}$; this eliminates nested iteration while preserving first-order pebble-macro coupling information. The sparse A-part Jacobian $\mathbf{J}_{\mathrm{A}}$ is then constructed via graph coloring (Eq.~\eqref{eq:jac-a-col}) and factorized to form the preconditioner $\mathbf{P}$. Otherwise, the existing Jacobian and preconditioner are reused (Eq.~\eqref{eq:jacobian-lagging}).
    \item \textbf{GMRES linear solve.} The linear correction equation $\mathbf{J}\delta\mathbf{x} = -\mathbf{F}$ is solved approximately via right-preconditioned GMRES. Each Krylov iteration evaluates the matrix-vector product as $\mathbf{J}_{\mathrm{A}}\!\cdot\!\mathbf{v} + \mathbf{J}_{\mathrm{B}}\!\cdot\!\mathbf{v}$ (Eq.~\eqref{eq:jsnk-matvec}), where the B-part contribution is matrix-free (Eq.~\eqref{eq:jb-vec-product}). Modified Gram-Schmidt orthogonalization is used throughout. The GMRES tolerance follows Eq.~\eqref{eq:linear-convergence}.
    \item \textbf{Backtracking line search.} The full Newton step $\delta\mathbf{x}^{(k)}$ is damped by a factor $\alpha_k$ (Eq.~\eqref{eq:line-search}), initialized to unity and repeatedly halved until the Armijo sufficient-decrease condition (Eq.~\eqref{eq:armijo}) is satisfied. The physical admissibility modifications (positivity enforcement and $k$-eigenvalue correction, Section~\ref{sec:global-newton}) are applied after the update.
    \item \textbf{Update and iterate.} $\mathbf{x}^{(k+1)} = \mathbf{x}^{(k)} + \alpha_k\delta\mathbf{x}^{(k)}$, $k \leftarrow k+1$; return to step~1.
\end{enumerate}

This nested structure — time-step loop, Newton iteration, and GMRES inner solve — is the defining characteristic of the TAIHANG solution framework. Each of the techniques described in Sections~\ref{sec:stabilization-acceleration} and~\ref{sec:settings} occupies a well-defined position within this hierarchy: standard NLE eliminates the pebble temperatures from the residual evaluation (step~1), NLE-EL accelerates the Jacobian construction and GMRES matvecs (steps~3 and~4), Jacobian lagging governs the update decision (step~3), the backtracking line search and globalization safeguard each Newton update (step~5), and the convergence criteria control termination at both the linear and nonlinear levels (steps~2 and~4). Adaptive time-step control operates one level higher, regulating the transient loop itself. Representative numerical performance data for the complete workflow, including the relative cost breakdown among these components, are presented in Section~\ref{sec:performance}.

\section{Code Architecture and Features}\label{sec:architecture}

The mathematical models of Section~\ref{sec:models} and the coupling-solving methodology of Section~\ref{sec:methodology} are realized in TAIHANG through a layered software architecture that separates physics modeling from numerical solution. This section describes the architectural design, the coupling framework, and the code capabilities that support the verification and performance results presented in Section~\ref{sec:verification}.

\subsection{Software Framework and Architecture}\label{sec:framework}

\textbf{Design philosophy.}
TAIHANG is written in C++, employing a modular, object-oriented design with abstract interfaces, and adopts a layered architecture that cleanly separates physics modeling from numerical solution:
\begin{itemize}
\item \textbf{Physics module developer}: defines governing equations, identifies three elements---unknown variables, residual function, Jacobian sparsity pattern---and implements them through a unified abstract interface. Once these three elements are provided, the framework handles all numerical solution automatically. No solver code is written by the physics developer.
\item \textbf{End user}: configures the physics model, transient scenario, and solver settings entirely through input files. No recompilation is required; the same executable serves all physics configurations.
\end{itemize}

\textbf{Unified solver interface.}
All physics subsystems implement a common abstract interface providing three elements: the unknown vector, the residual function, and the Jacobian sparsity pattern.
The framework layer — Jacobian construction via graph-coloring, Krylov subspace iteration, preconditioning, and convergence management — is shared across all subsystems.
This three-element contract is the foundation of TAIHANG as a \emph{platform}: any new physics module satisfying it integrates immediately into the full JSNK framework without altering the solver infrastructure.

\textbf{Multi-method compatibility.}
Beyond the primary Jacobian-split Newton-Krylov method, the platform supports JFNK, DJNK, and Picard iteration---individually or in hybrid combinations, selectable at runtime.
This enables method verification, cross-comparison, and problem-tailored solver strategies within a single code base.

\textbf{Hierarchical coupling architecture.}
TAIHANG organizes physics subsystems in a hierarchical tree that mirrors the physical structure of an HTGR plant.
At the top level, a multi-module plant contains several NSSS modules and a shared secondary circuit.
Each NSSS module holds a reactor core, primary circuit components (helium circulator, steam generator primary side, ducts, valves), and the steam generator secondary side.
Within the core, neutron diffusion, solid and gas heat transfer, and multi-batch pebble tracking are assembled into a single global residual.
A parent coupling container orchestrates its children and manages all cross-system data transfer---boundary conditions, interface fluxes, and conservation constraints.
Each subsystem contributes independently to the coupled nonlinear system; the framework assembles and solves the global problem automatically.

\textbf{Extensibility.}
The three-element contract and hierarchical coupling architecture are designed for extensibility: any new module implemented against the same interface integrates directly into the coupling tree.
Beyond the present scope, this enables simulation of hydrogen production, industrial heat supply, and other cogeneration processes---all solved simultaneously within a single coupled nonlinear system, without re-engineering the solver infrastructure.

\begin{figure}[htbp]
\centering
\includegraphics[width=\textwidth]{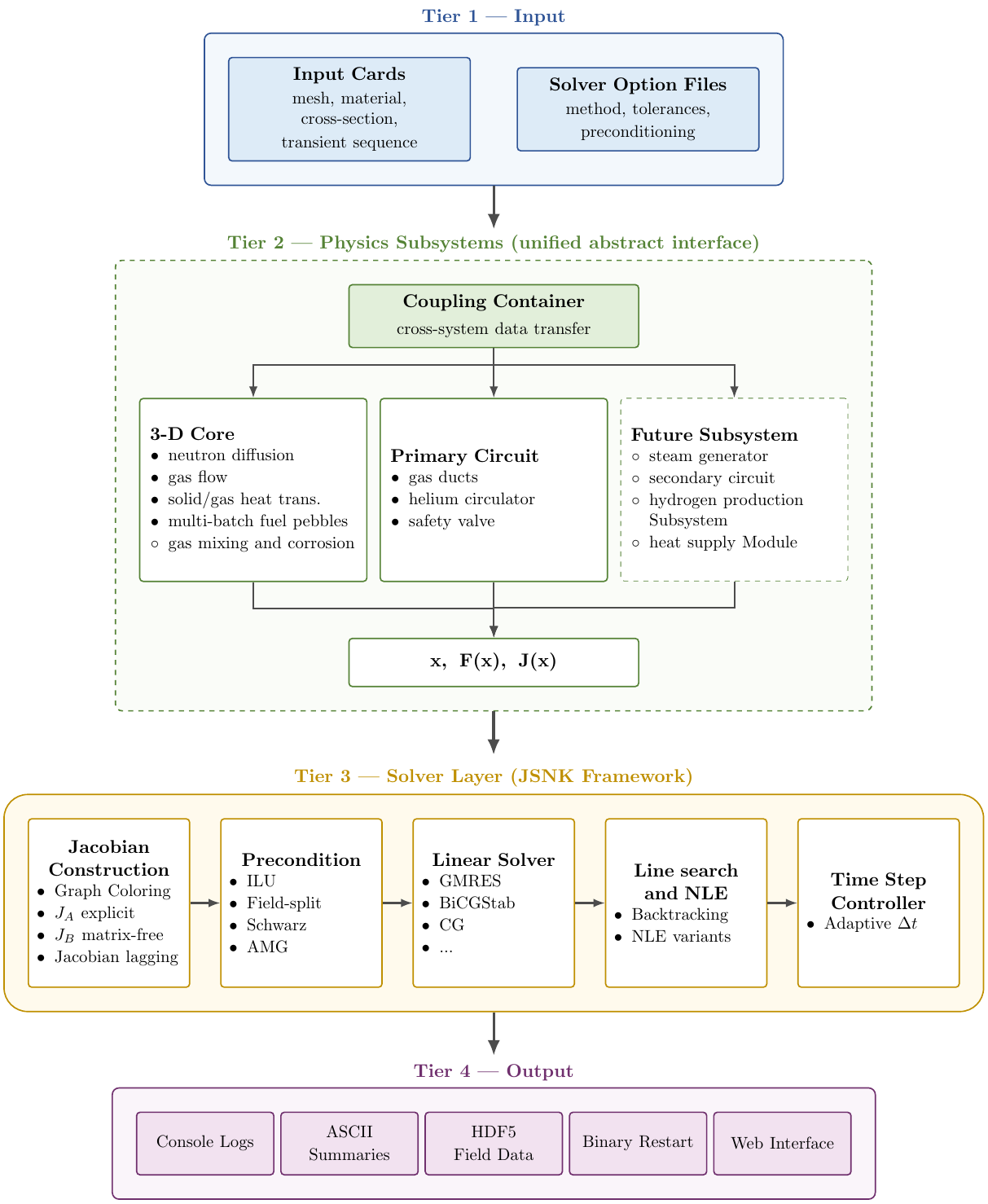}
\caption{Layered architecture of the TAIHANG platform.}\label{fig:architecture}
\end{figure}

The overall architecture is illustrated in Fig.~\ref{fig:architecture}. The four-tier structure comprises: Input cards (mesh, material, cross-section data) and solver option files; a Physics Subsystems layer where each module exposes its unknowns, residual, and sparsity pattern through the unified abstract interface; the Solver Layer housing the JSNK framework (Jacobian construction, preconditioning, Krylov solver, line search, and convergence management); and the Output layer (console logs, ASCII summaries, HDF5 field data, binary restart files, and a web-based interface for real-time monitoring and visualization).

\subsection{Code Features and Capabilities}\label{sec:features}

While Section~\ref{sec:framework} described the architectural design and long-term extensibility of the platform, the present subsection summarizes the capabilities implemented and verified in the current version, whose physical scope covers the reactor core and primary circuit components.

\textbf{Physical and analysis capabilities.}
The current version supports steady-state $k_{\mathrm{eff}}$ eigenvalue calculations with full multi-physics coupling, as well as time-dependent transient simulation with adaptive time stepping (Section~\ref{sec:adaptive-time}).
Checkpoint-based warm restart from any saved time step enables resumption of interrupted long-running simulations.
Physics fields can be selectively activated---neutronics-only, thermal-hydraulics-only, coupled neutronics-thermal-hydraulics, or full core-plus-circuit---from a single input file without recompilation.
The coupling method is also runtime-selectable per subsystem: JSNK, JFNK, DJNK, Picard iteration, or operator-split.
Supported transient scenarios include inlet temperature and flow variations, reactivity insertion, control rod movement, PLOFC, DLOFC, ATWS superimposed on loss-of-flow, and safety valve actuation with automatic time-step recalculation.
All physical models of Section~\ref{sec:models}---neutron diffusion, core thermal-hydraulics, multi-batch pebble flow and heat transfer, primary circuit network, graphite chemistry, and boundary ramp models---are integrated in a single coupled framework.

\textbf{Numerical capabilities.}
The JSNK framework (Section~\ref{sec:jsnk}) with graph-coloring finite-difference Jacobian construction is the primary nonlinear solver.
Custom preconditioners include standard ILU, field-split, additive Schwarz, and algebraic multigrid variants. The code is already parallelized; due to space limitations, parallel computing aspects are deferred to a subsequent publication.
Three NLE variants---rigorous NLE, NLE-OS, and NLE-EL (Section~\ref{sec:nlem})---are implemented for efficient treatment of the multi-batch pebble temperature field.
Additional numerical features include globally convergent backtracking line search (Section~\ref{sec:global-newton}), adaptive time stepping (Section~\ref{sec:adaptive-time}) with Jacobian lagging (Section~\ref{sec:jacobian-lagging}), sequential field initialization (Section~\ref{sec:initial-guess}), and three-level Newton convergence criteria (Section~\ref{sec:settings}).

\begin{table}[h!]
\centering
\caption{Summary of TAIHANG code features and capabilities.}\label{tab:features}
\begin{tabular}{p{3.0cm} p{9cm} p{1.5cm}}
\toprule
Category & Feature & Reference \\
\midrule
Physical \& analysis & Steady-state $k_{\mathrm{eff}}$ eigenvalue, transient simulation & --- \\
& Flexible coupling scope (neutronics-only to full core-plus-circuit) & \S\ref{sec:models} \\
& Flexible coupling method (JSNK, JFNK, DJNK, Picard) & \S\ref{sec:jsnk} \\
& Transient scenarios (PLOFC, DLOFC, ATWS, control rod movement, etc.) & \S\ref{sec:tinte-dlofc}, \S\ref{sec:plofc} \\
\midrule
Numerical & JSNK with graph-coloring Jacobian construction & \S\ref{sec:jsnk} \\
& Custom preconditioners (ILU, field-split) & \S\ref{sec:jsnk} \\
& Backtracking line search with globalization & \S\ref{sec:global-newton} \\
& Sequential field initialization & \S\ref{sec:initial-guess} \\
& NLE-EL for multi-batch pebble temperature & \S\ref{sec:nlem} \\
& Adaptive time stepping \& Jacobian lagging & \S\ref{sec:adaptive-time}, \S\ref{sec:jacobian-lagging} \\
& Three-level Newton convergence criteria & \S\ref{sec:settings} \\
\midrule
Engineering utility & TINTE input compatibility & \S\ref{sec:tinte} \\
& Checkpoint restart & --- \\
& HDF5, ASCII, binary output formats & --- \\
& Matplotlib / ParaView visualization & --- \\
& Web-based interface (monitoring, input generation, visualization) & --- \\
& Command-line HPC batch workflow & --- \\
\bottomrule
\end{tabular}
\end{table}

\textbf{Engineering utility.}
TAIHANG accepts TINTE-compatible input cards for mesh, material mapping, cross-section data, and transient sequences; existing TINTE models run with minimal modification, and compatibility with TINTE's exponential convective scheme and decay heat model supports the code-to-code verification presented in Section~\ref{sec:tinte}.
Output formats include console logs, structured ASCII summaries, HDF5 archival field data, and binary restart files.
Third-party visualization is supported through Matplotlib for two-dimensional plots and ParaView for three-dimensional field exploration.
The code is command-line driven with an option-file hierarchy, suitable for HPC batch job submission.
A web-based interface has also been developed for TAIHANG, providing real-time monitoring of iterative convergence, tracking of key physical quantities during transient simulation, interactive visualization of computational results, and web-form-based input card generation and solver configuration---all accessible through a standard browser without local installation, reducing the barrier to entry for non-expert users.

\section{Code Verification and Validation}\label{sec:verification}

The mathematical models of Section~\ref{sec:models} and the solution methodology of Section~\ref{sec:methodology} are realized in the TAIHANG code described in Section~\ref{sec:architecture}. This section assesses the correctness and performance of that implementation in three stages. First, a systematic code-to-code verification against the industry-standard TINTE code establishes the accuracy of the coupled physics models across steady-state and transient conditions (Section~\ref{sec:tinte}). Second, a detailed numerical performance evaluation quantifies the computational cost, identifies the primary cost drivers, and measures the effectiveness of the acceleration mechanisms introduced in Section~\ref{sec:stabilization-acceleration}, including a direct efficiency comparison against TINTE (Section~\ref{sec:tinte-efficiency}). Third, two capability demonstrations extend the assessment beyond the verified envelope: a loss-of-forced-cooling transient in which the core flow reverses and the flow direction is determined by buoyancy alone, and a fully three-dimensional transient on a model that resolves discrete control-rod and helium channels (Section~\ref{sec:capability}).

\subsection{Code-to-code Verification with TINTE}\label{sec:tinte}

This section presents a systematic code-to-code verification of TAIHANG against the industry-standard TINTE code~\cite{gerwin_tinte_2009}, which has been extensively validated against AVR pebble-bed reactor experiments over several decades.

The verification proceeds from the simplest case---steady-state full-power operation---through increasingly challenging transients: control rod withdrawal (reactivity-driven), loss of heat sink (pressure and inventory dynamics), and a 30{,}000\,s depressurized loss of forced cooling accident with anticipated transient without scram (the most demanding coupled scenario).

\begin{figure}[!h]
    \centering
    \includegraphics[width=\textwidth]{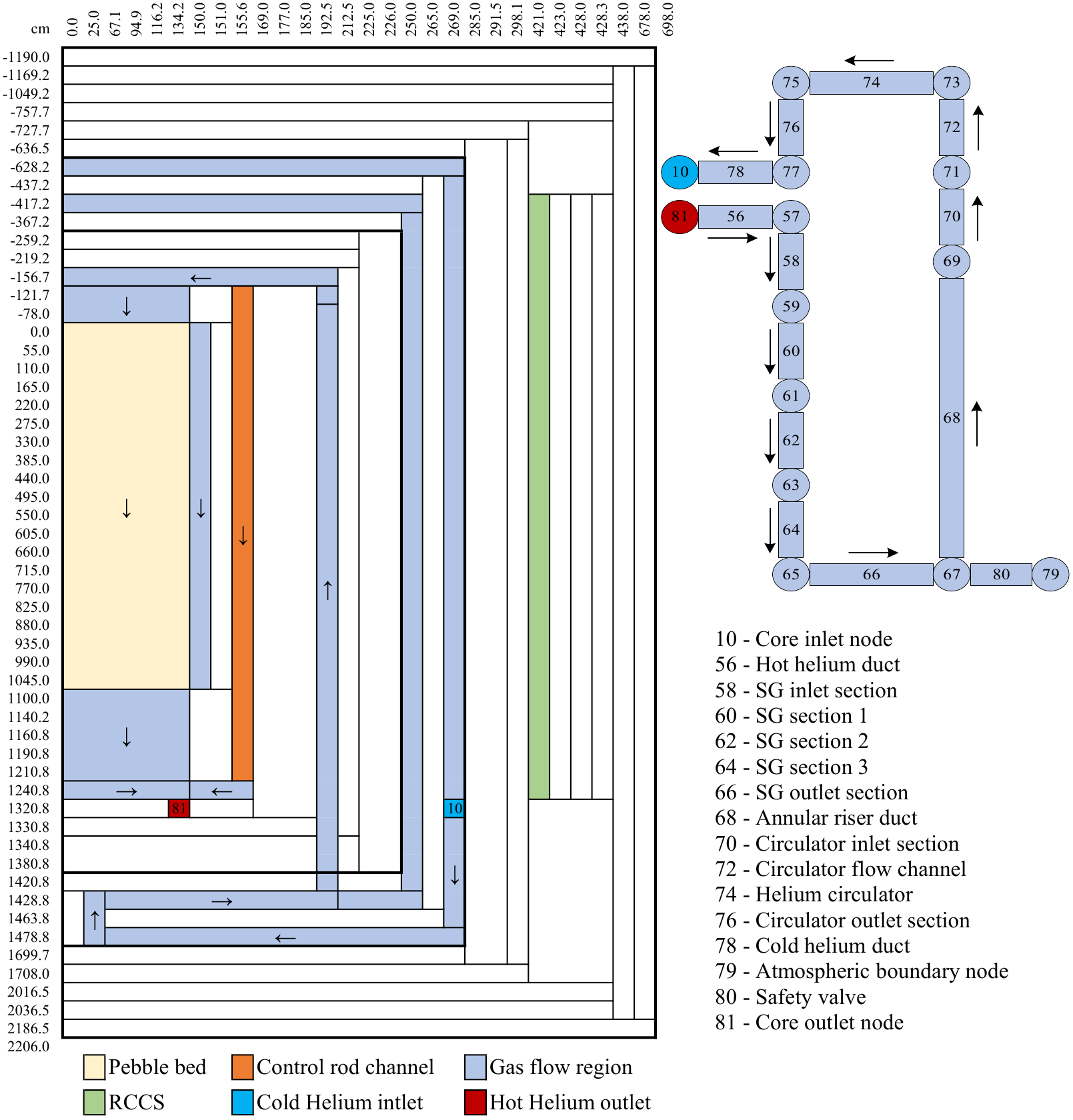}
    \caption{The 2-D R-Z core layout and the primary circuit of the reactor model.}\label{fig:htrpm-geometry}
\end{figure}

For each case, TAIHANG and TINTE are compared on global integral quantities and on field distributions and transient time histories.
The same reactor model, based on the HTR-PM design, is used for all cases except DLOFC, which uses a model based on HTR-10, consistent with the performance evaluation of Section~\ref{sec:performance}.
Fig.~\ref{fig:htrpm-geometry} collects the two geometry references used throughout the remainder of the paper: the 2-D R-Z layout of the core and the primary circuit with its component and node identifiers.

\FloatBarrier

\subsubsection{Steady-State Full-Power}\label{sec:tinte-steady}

The steady-state full-power condition establishes the baseline for all subsequent verification cases.
At equilibrium, every coupled model described in Section~\ref{sec:models}---neutron diffusion (\S\ref{sec:neutronic}), core thermal-hydraulics (\S\ref{sec:thermal-hydraulic}), multi-batch pebble heat transfer (\S\ref{sec:pebbles-temp}), and the primary circuit network (\S\ref{sec:primary-circuit})---is simultaneously active.
TINTE~\cite{gerwin_tinte_2009} serves as the reference code; it has been extensively validated for pebble-bed HTGR analysis over several decades. It is run for this study on the same input model as TAIHANG, so each comparison isolates the solution method rather than differences in the model. The numerical settings for TAIHANG are described in Section~\ref{sec:settings}.

\begin{table}[!h]
\centering
\caption{TAIHANG vs.\ TINTE steady-state full-power comparison.}\label{tab:tinte-steady}
\begin{tabular}{lrrr}
\toprule
Quantity & TAIHANG & TINTE & Rel.\ diff. \\
\midrule
$k_{\mathrm{eff}}$ & 1.00369639 & 1.00369641 & $-0.002$\,pcm \\
Max fast flux $\max\phi_1$ & $1.6031\times10^{14}$ & $1.6031\times10^{14}$ & $1.6\times10^{-4}$\,\% \\
Max thermal flux $\max\phi_2$ & $1.3541\times10^{14}$ & $1.3541\times10^{14}$ & $9.0\times10^{-5}$\,\% \\[3pt]
Max solid temp.\ $\max T_{\mathrm{s}}$ & 885.57\,$^\circ$C & 885.57\,$^\circ$C & $4.2\times10^{-4}$\,\% \\
Max gas temp.\ $\max T_{\mathrm{g}}$ & 878.68\,$^\circ$C & 878.68\,$^\circ$C & $9.0\times10^{-5}$\,\% \\
Max TRISO fuel kernel temp.\ $\max T_{\mathrm{fue},k,i}$ & 919.36\,$^\circ$C & 919.36\,$^\circ$C & $<10^{-5}$\,\% \\
Max nucl.\ power density $\max\dot{q}'''$ & 5.066\,W/cm$^3$ & 5.066\,W/cm$^3$ & $9.5\times10^{-5}$\,\% \\[3pt]
Core and primary circuit pressure drop $\Delta P$ & 1.9507$\times 10^5$\,Pa & 1.9507$\times 10^5$\,Pa & $8.0\times10^{-5}$\,\% \\
\bottomrule
\end{tabular}
\end{table}

\begin{figure}[!h]
    \centering
    \includegraphics[width=\textwidth]{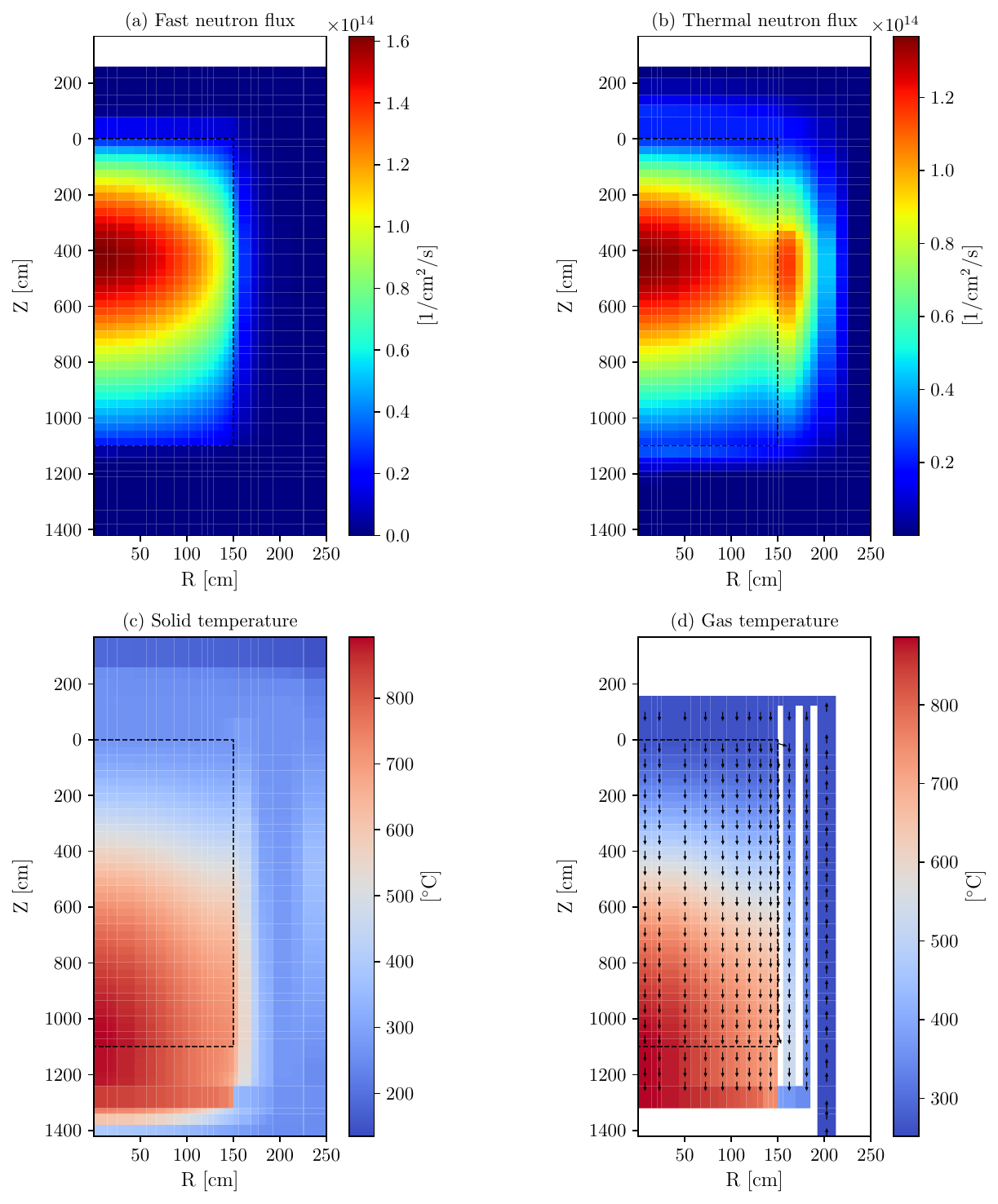}
    \caption{TAIHANG steady-state 2D distributions: (a) fast flux $\phi_1$, (b) thermal flux $\phi_2$, (c) solid temperature $T_{\mathrm{s}}$, (d) gas temperature $T_{\mathrm{g}}$, with arrows showing the direction of the coolant flow.
    The arrows indicate direction only.}\label{fig:tinte-steady-2d}
\end{figure}

Table~\ref{tab:tinte-steady} summarizes the global comparison.
The effective multiplication factor $k_{\mathrm{eff}}$ agrees to $-0.002$\;pcm---essentially identical.
All field maxima---fast and thermal flux, solid and gas temperatures, TRISO fuel kernel temperature, and nuclear power density---differ by less than $10^{-3}$\,\%, which is at the level of numerical round-off.
Fig.~\ref{fig:tinte-steady-2d} shows the full two-dimensional distributions of fast flux, thermal flux, solid temperature, and gas temperature; the dashed rectangle outlines the active core (pebble bed) region ($r = 0$--$150$\,cm, $z = 0$--$1100$\,cm). The TAIHANG distributions are visually indistinguishable from the TINTE reference.
These results jointly verify the neutron diffusion solver, the porous-medium heat transfer model, the power-coupling calculation, and the cross-section feedback mechanism.

\begin{figure}[!h]
\centering
\includegraphics[width=1\textwidth]{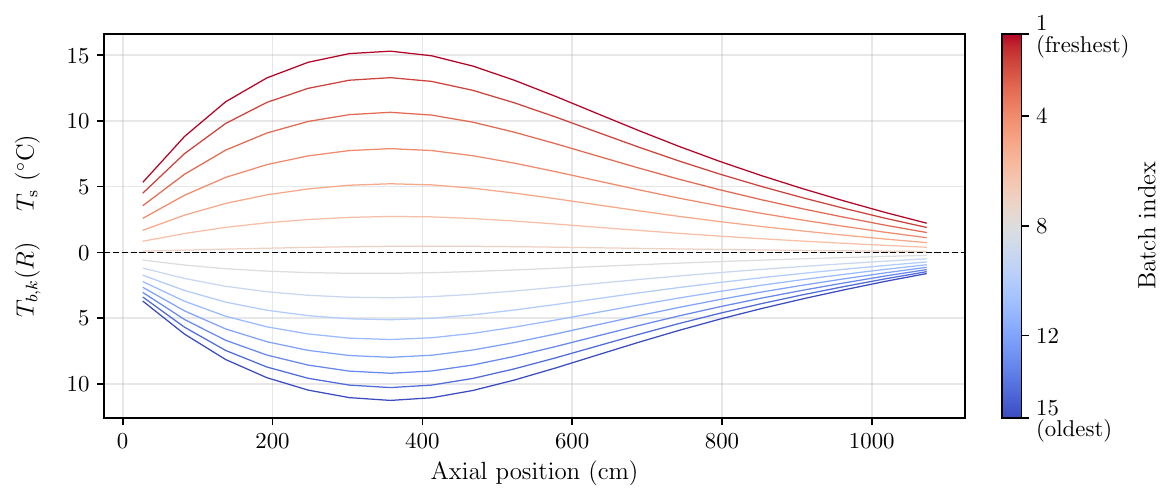}
\caption{Per-batch pebble surface temperature deviation from $T_{\mathrm{s}}$ at the core centerline.}\label{fig:pebble-deviation}
\end{figure}

Fig.~\ref{fig:pebble-deviation} examines the multi-batch pebble model of Section~\ref{sec:pebbles-temp}.
At the core centerline, the per-batch pebble surface temperatures are plotted as deviations from the macroscopic solid temperature $T_{\mathrm{s}}$.
All 15 batches are shown, color-coded from fresh (hot, red) to irradiated (cool, blue).
The batch-to-batch spread is approximately 4\,$^\circ$C. Deviations relative to $T_{\mathrm{s}}$ decrease from approximately 15\,$^\circ$C near the core midplane to approximately 2\,$^\circ$C at the core outlet, following the trend of decreasing temperature gradient along the flow direction.
As a consistency check, the batch-fraction-weighted ensemble average $\sum_k p_k T_{b,k}(R)$ equals $T_{\mathrm{s}}$ to within $10^{-6}\,^\circ$C across all pebble-containing cells, confirming that the heterogeneous multi-batch model of Section~\ref{sec:pebbles-temp} is numerically equivalent to the macroscopic thermal-hydraulic solution in terms of the ensemble-averaged surface temperature.

Several additional verification items are noted briefly.
The primary circuit pressure drop (core plus circuit components) is $1.9507\times10^{5}$\;Pa in both codes (Table~\ref{tab:tinte-steady}), confirming the correct implementation of the component and node models of Section~\ref{sec:primary-circuit} at steady state.
Steady-state Xe-135 and Sm-149 poison concentrations agree with TINTE to within numerical precision.
The cavity radiation treatment is consistent with TINTE's equivalent-conductivity model.

\subsubsection{Control Rod Withdrawal}\label{sec:tinte-crw}

The control rod withdrawal transient verifies the reactivity-driven coupling pathway described in Sections~\ref{sec:neutronic} and~\ref{sec:boundary-control}.
Starting from the steady-state full-power condition, the control rods are withdrawn over the first 10\;s, introducing positive reactivity.
Control rod movement is simulated via the overlaid cross-section model described in Section~\ref{sec:control-rod}.
The total nuclear power rises to a peak of 299.8\;MW at $t \approx 17$\;s, then falls back as the negative fuel temperature (Doppler) feedback compensates the inserted reactivity, settling at 250.9\;MW by 100\;s.

\begin{figure}[!h]
\centering
\includegraphics[width=\textwidth]{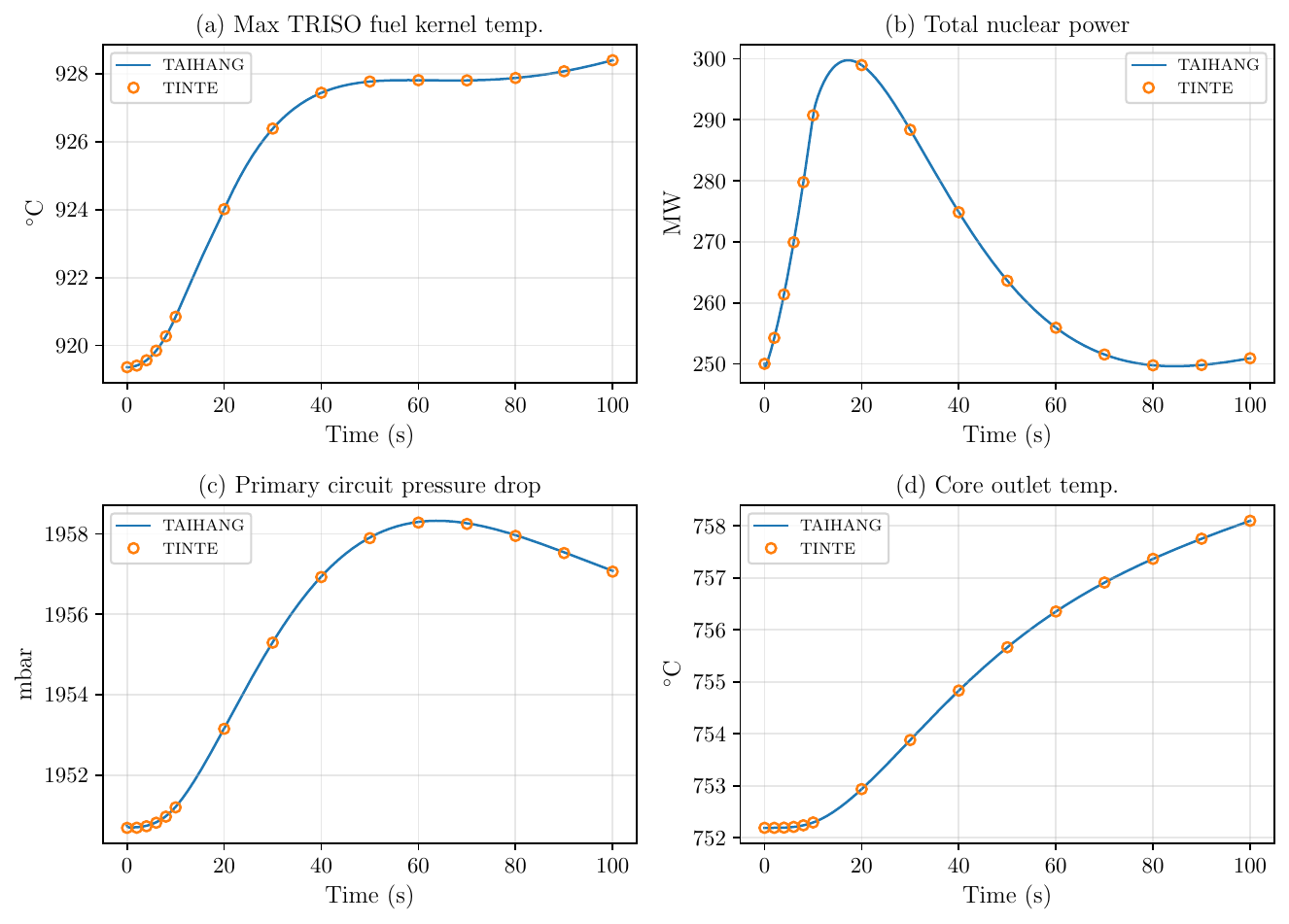}
\caption{TAIHANG vs.\ TINTE control rod withdrawal transient.
(a) Maximum TRISO fuel kernel temperature,
(b) total nuclear power,
(c) primary circuit pressure drop,
(d) core outlet coolant temperature.}\label{fig:tinte-crw}
\end{figure}

Fig.~\ref{fig:tinte-crw} compares the time histories of four key quantities between TAIHANG and TINTE over the 100\;s transient.
The maximum TRISO fuel kernel temperature $T_{\mathrm{fue},k,i}$ rises from 919.36\;$^\circ$C to 928.40\;$^\circ$C, with the two codes agreeing to within 0.004\;$^\circ$C throughout the entire transient.
The total nuclear power peaks at 299.8\;MW before settling to 250.9\;MW; the maximum discrepancy is 0.022\;MW ($<0.01$\,\%).
The primary circuit pressure drop $\Delta P$ rises from 1950.7\;mbar to a peak of 1958.3\;mbar before settling at 1957.1\;mbar, with a maximum discrepancy of 0.05\;mbar.
The core outlet coolant temperature rises from 752.2\;$^\circ$C to 758.1\;$^\circ$C, agreeing to within $1.1\times10^{-3}\,^\circ$C.
The near-identical transient histories confirm that the control rod model, the time-dependent neutron diffusion solver, the Doppler feedback mechanism, and the primary circuit transient coupling are correctly implemented.

\subsubsection{Loss of Heat Sink}\label{sec:tinte-lohs}

The loss-of-heat-sink transient verifies the steam generator heat removal ramp model of Section~\ref{sec:boundary-control} and the relief valve model of Section~\ref{sec:primary-circuit}.
Starting from the steady-state full-power condition, the secondary-side heat removal rate is ramped linearly from its nominal value to zero over the first 120\;s, simulating a complete loss of the normal heat sink.
Simultaneously, a step insertion of $-0.0224$ reactivity is applied within the first 1\;s to simulate full control rod insertion (SCRAM), bringing the reactor to a subcritical state.
The primary coolant mass flow rate is held constant at its steady-state value, and the sole remaining heat removal path is conduction through the core structures to the atmospheric environment.
The resulting temperature rise in the primary circuit causes the system pressure to increase, eventually reaching the relief valve setpoint.
The relief valve opens, releasing helium to the containment and reducing the primary inventory until the pressure falls below the re-seat threshold.

\begin{figure}[!h]
\centering
\includegraphics[width=\textwidth]{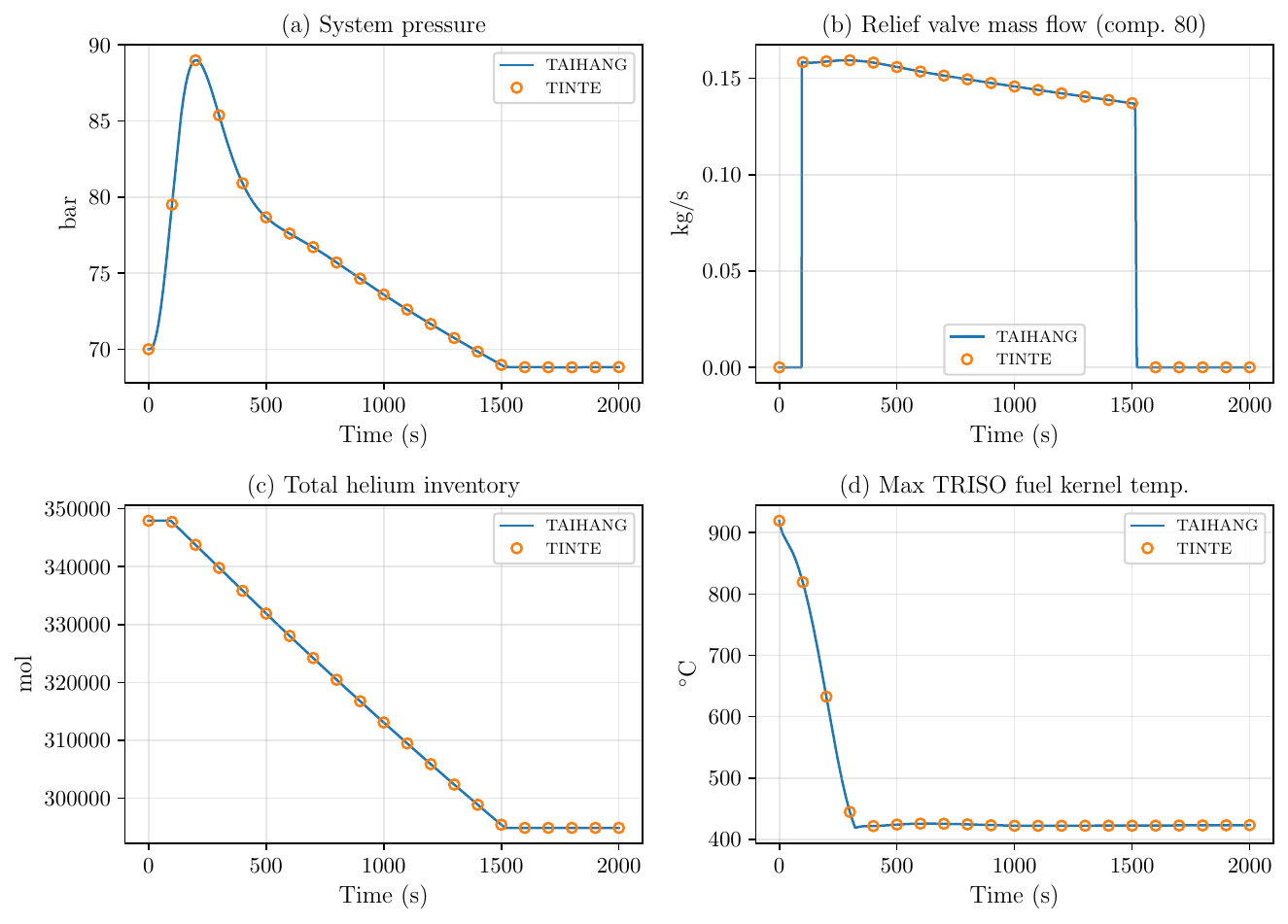}
\caption{TAIHANG vs.\ TINTE loss of heat sink transient.
(a) System pressure,
(b) relief valve mass flow,
(c) total helium inventory,
(d) maximum TRISO fuel kernel temperature.}\label{fig:tinte-lohs}
\end{figure}

Fig.~\ref{fig:tinte-lohs} compares the time histories of four key quantities over the 2000\;s transient.
The system pressure rises from 70\;bar to 88.99\;bar at 203\;s, then decays to 68.8\;bar by 2000\;s; the two codes agree to within $1.6\times10^{-4}$\;bar throughout.
The relief valve opens at 96\;s (79\;bar), with the mass flow peaking at 0.159\;kg/s at 278\;s and returning to zero at 1521\;s; TAIHANG and TINTE predict identical opening, peak, and closing times.
The total helium inventory decreases from $3.48\times10^{5}$\;mol to $2.95\times10^{5}$\;mol---a 15\,\% reduction---with a maximum discrepancy of 0.3\;mol.
The maximum TRISO fuel kernel temperature decreases from 919.36\;$^\circ$C to 423.32\;$^\circ$C, with a maximum transient discrepancy of 1.65\;$^\circ$C.
These results confirm that the steam generator heat removal ramp, the primary circuit pressure dynamics, the relief valve model, and the helium inventory tracking are all correctly implemented.

\subsubsection{DLOFC}\label{sec:tinte-dlofc}

The DLOFC (Depressurized Loss of Forced Cooling Accident) transient is the most demanding verification case: a
depressurization accident combined with ATWS (Anticipated Transient Without Scram), in which
no control rod insertion occurs and power reduction relies entirely on negative temperature
(Doppler) feedback.
Starting from the steady-state full-power condition, the entire helium inventory is assumed to be lost instantaneously at $t=0$\;s.
The coolant flow field and gas temperature field are thereafter not computed, and gas--solid heat transfer is neglected.
Heat removal transitions to purely passive mechanisms---conduction and radiation through the reactor vessel to the cavity
cooling system.
The transient spans 30,000\;s (8.3 hours), during which the core cools from approximately 905\;$^\circ$C
to 735\;$^\circ$C and the nuclear power decreases by nearly two orders of magnitude.
As the core cools, the negative temperature feedback partially reverses, leading to a distinctive
re-criticality phenomenon: the nuclear power temporarily rises by a factor of 3--4 between
8,000 and 18,000\;s before settling to the decay heat level.
This case exercises all coupled physics modules over an extended time scale with no external
reactivity control---the purest test of the platform's inherent safety prediction capability.

\begin{figure}[h!]
\centering
\includegraphics[width=\textwidth]{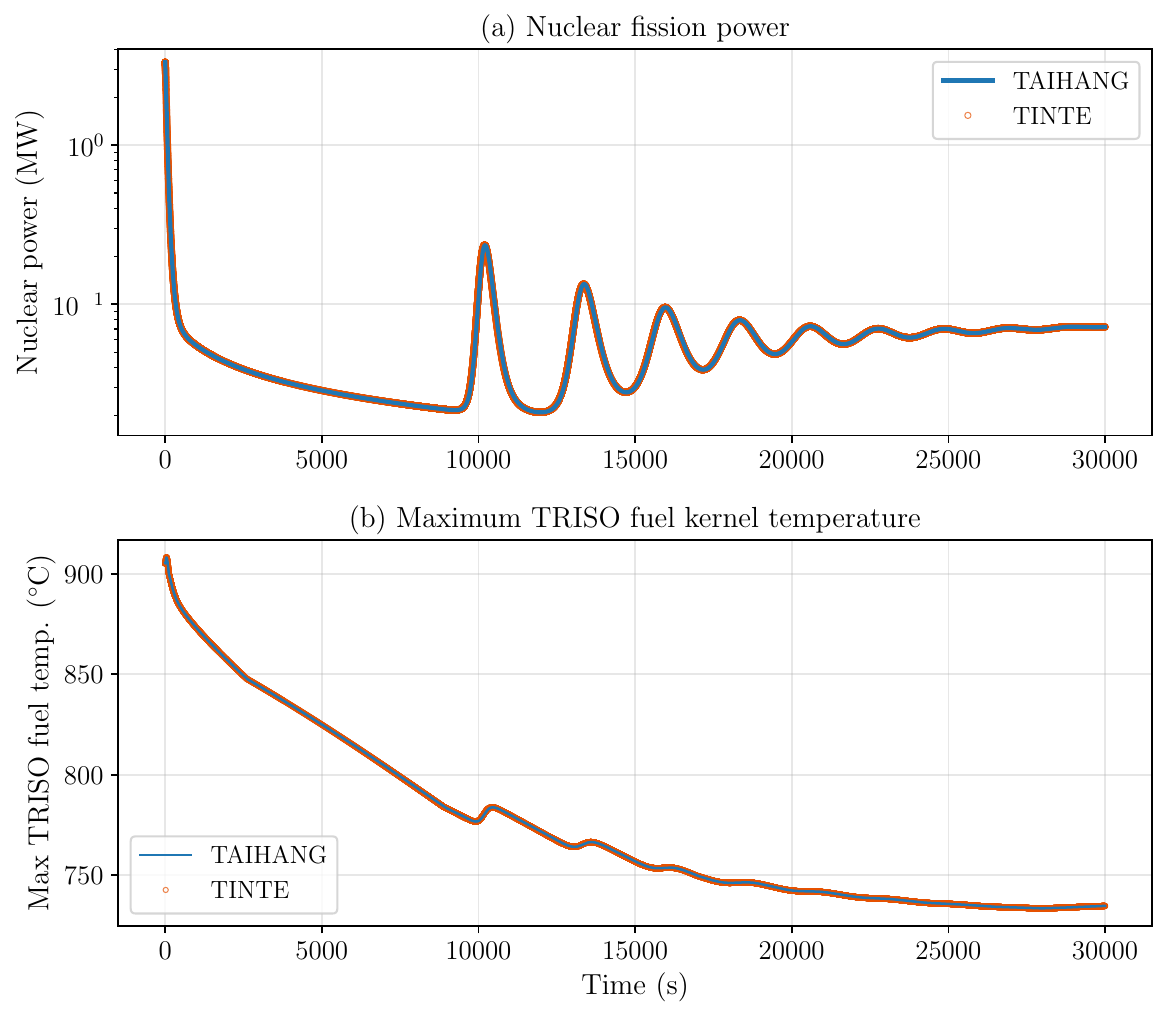}
\caption{TAIHANG vs.\ TINTE DLOFC transient.
(a) Nuclear fission power (log scale),
(b) maximum TRISO fuel kernel temperature.}\label{fig:tinte-dlofc}
\end{figure}

\begin{table}[htbp]
\centering
\caption{TAIHANG vs.\ TINTE re-criticality peak comparison.}\label{tab:tinte-dlofc-peaks}
\begin{tabular}{c c c c c}
\toprule
Peak & & Time (s) & Nuclear power (MW) & Max TRISO temp.\ ($^\circ$C) \\
\midrule
1 & TAIHANG & 10212.7 & 0.2360 & 780.87 \\
  & TINTE   & 10193.3 & 0.2357 & 780.86 \\
  & $\Delta$ & $+$19.4 & $3\times10^{-4}$ & 0.01 \\
\midrule
2 & TAIHANG & 13374.4 & 0.1342 & 765.61 \\
  & TINTE   & 13358.2 & 0.1341 & 765.61 \\
  & $\Delta$ & $+$16.2 & $1\times10^{-4}$ & 0.00 \\
\midrule
3 & TAIHANG & 15973.2 & 0.0956 & 753.71 \\
  & TINTE   & 15957.6 & 0.0956 & 753.70 \\
  & $\Delta$ & $+$15.6 & $1\times10^{-4}$ & 0.01 \\
\bottomrule
\end{tabular}
\end{table}

Fig.~\ref{fig:tinte-dlofc} compares TAIHANG and TINTE on the two most integrated quantities:
nuclear fission power and maximum TRISO fuel kernel temperature.
The nuclear fission power drops from 3.32\;MW to 0.072\;MW over the 30,000\;s transient, with the
two codes agreeing to within 0.015\;MW ($<0.5\,\%$ of initial power) at all times.
The re-criticality behavior is faithfully reproduced: both codes predict the same multi-peak
structure between 8,000 and 18,000\;s.
Table~\ref{tab:tinte-dlofc-peaks} compares the three major re-criticality peaks.
The peak timing agrees to within 20\;s, and the peak power and
temperature agree to within $3\times10^{-4}$\;MW and 0.01\;$^\circ$C, respectively.
The maximum TRISO fuel kernel temperature decreases from 905.3\;$^\circ$C to 734.7\;$^\circ$C,
with a maximum transient discrepancy of 0.46\;$^\circ$C.
These results confirm that the coupled neutronics, core thermal-hydraulics, and multi-batch pebble
heat transfer models correctly capture the slow passive cooldown dynamics, and that the negative
temperature feedback mechanism and its partial reversal during re-criticality are accurately
implemented.
This case also serves as the benchmark for the numerical performance evaluation in
Section~\ref{sec:performance}, where the same DLOFC transient is used to quantify the
acceleration provided by Jacobian lagging and adaptive time stepping.

\subsection{Numerical Performance Evaluation}\label{sec:performance}

Section~\ref{sec:tinte} established that TAIHANG reproduces TINTE results to numerical precision, confirming the correctness of the coupled physical models. This section examines the computational cost of achieving that accuracy. It decomposes where time is spent in the JSNK solver, quantifies the effectiveness of the acceleration mechanisms introduced in Section~\ref{sec:stabilization-acceleration}, and compares TAIHANG's total efficiency against the TINTE reference.

\subsubsection{JSNK Convergence Behavior}\label{sec:jsnk-benchmark}

\textbf{JSNK convergence behavior.}
The Jacobian-split Newton-Krylov formulation described in Section~\ref{sec:jsnk} is motivated by the complementary limitations of the two classical Newton-Krylov variants: the fully matrix-free JFNK method and the fully explicit DJNK method.
JFNK avoids Jacobian construction entirely but relies on a weak preconditioner (typically formed from a lower-fidelity operator), which leads to a large number of GMRES iterations per Newton step; DJNK constructs the full Jacobian explicitly, yielding the best possible preconditioner; however, dense rows or blocks in the coupled multi-physics Jacobian inflate the coloring-based construction cost to prohibitive levels.
JSNK resolves this trade-off by explicitly forming only the well-structured $\mathbf{J}_{\mathrm{A}}$ component for preconditioning while treating the complex $\mathbf{J}_{\mathrm{B}}$ component matrix-free.

\begin{table}[h!]
\centering
\caption{JFNK, DJNK, and JSNK performance comparison on a representative steady-state benchmark.}\label{tab:jsnk-benchmark}
\begin{tabular}{lrrrrr}
\toprule
Method & Newton & GMRES & Jacobian (s) & Mat-vec (s) & Total (s) \\
\midrule
JFNK  & 8 & 518 & ---     & 1.63 & 2.54 \\
DJNK  & 8 & 100 & 7.957   & 0.030 & 8.41 \\
JSNK  & 8 & 104 & 0.576   & 0.073 & 1.09 \\
\bottomrule
\end{tabular}
\end{table}
    
Table~\ref{tab:jsnk-benchmark} compares the three methods on a representative steady-state benchmark.
All three converge in 8 Newton iterations. JFNK requires 5.0$\times$ more GMRES iterations than JSNK (518 vs.\ 104) because its weaker preconditioner slows the Krylov convergence.
DJNK achieves the fewest GMRES iterations (100) but spends 7.96\;s on explicit Jacobian construction, 13.8$\times$ JSNK's 0.58\;s.
JSNK achieves the best overall balance: 1.09\;s total wall-clock time, 7.7$\times$ faster than DJNK and 2.3$\times$ faster than JFNK.
The explicit $\mathbf{J}_{\mathrm{A}}$ provides sufficient preconditioning quality to keep the GMRES count near DJNK's optimum, while the matrix-free $\mathbf{J}_{\mathrm{B}}$ avoids the prohibitive construction cost.
Further details on the JSNK coloring-based Jacobian construction algorithm and its performance characteristics are documented in Ref.~\cite{liu_jacobian_2025}.

\subsubsection{Computational Cost Breakdown}\label{sec:cost-breakdown}

\textbf{Computational cost breakdown.}
This section decomposes the steady-state baseline cost from the benchmark case of Section~\ref{sec:tinte-steady}.
The data include the NLE-EL pebble elimination (Section~\ref{sec:nlem}); Jacobian lagging (Section~\ref{sec:jacobian-lagging}) and adaptive time stepping (Section~\ref{sec:adaptive-time}) are not active in steady state.
This per-step cost serves as the atomic performance baseline: the total transient wall-clock time is approximately this value multiplied by the compression factors from Jacobian lagging and adaptive time stepping, both quantified in Section~\ref{sec:acceleration}.

The six-step sequential field initialization described in Section~\ref{sec:initial-guess} incurs the cost listed in Table~\ref{tab:init-cost}.

The initialization cost (0.51~s) accounts for 32\% of the total wall-clock time (1.60~s).
The flow-related steps---Pressure, Velocity, and P--V coupled---dominate initialization, together contributing 0.38~s (75\% of the initialization cost).
This is because the flow field is strongly nonlinear and requires several single-field JSNK solves before the pressure and velocity fields become mutually consistent.
The remaining steps (Neutronics, Solid$+$Pebble, Coolant) each require only one JSNK solve and are correspondingly cheap, together accounting for 0.13~s.

\begin{table}[!h]
\centering
\caption{Wall-clock time for the sequential field initialization and the fully-coupled solve (total 1.60~s).
Percentages are of that total.}\label{tab:init-cost}
\begin{tabular}{lrr}
\toprule
Step & Time (s) & \% \\
\midrule
Flow (P, V, P--V coupled)       & 0.38 & 23.8 \\
Remaining single-field solves   & 0.13 &  8.1 \\
\midrule
Total initialization   & 0.51 & 31.9 \\
Fully coupled solve    & 1.09 & 68.1 \\
\midrule
Overall                & 1.60 & 100 \\
\bottomrule
\end{tabular}
\end{table}

Table~\ref{tab:cost-breakdown} breaks down the per-Newton-step cost of the fully-coupled JSNK solve.
Jacobian construction and NLE-EL together consume 0.92~s of the per-step time---these are the two dominant cost drivers.
The GMRES accounts for only 11.0\% (0.12~s), confirming that the $\mathbf{J}_{\mathrm{A}}$ preconditioner described in Section~\ref{sec:jsnk} is effective.
With approximately 13~GMRES iterations per Newton step (104~total across 8~Newton steps, Table~\ref{tab:jsnk-benchmark}), the preconditioned solve achieves rapid convergence.
Residual evaluation and line search together contribute less than 5\% of the total cost, representing negligible overhead.

\begin{table}[!h]
\centering
\caption{Per-Newton-step cost breakdown of the fully-coupled JSNK solve (total 1.09~s).}\label{tab:cost-breakdown}
\begin{tabular}{lrr}
\toprule
Component & Time (s) & \% \\
\midrule
Jacobian construction  & 0.55 & 50.5 \\
NLE-EL (pebble solve)  & 0.37 & 33.9 \\
GMRES              & 0.12 & 11.0 \\
Residual evaluation   & 0.02 & 1.8 \\
Line search           & 0.03 & 2.8 \\
\midrule
Total                 & 1.09 & 100 \\
\bottomrule
\end{tabular}
\end{table}
\subsubsection{Acceleration Mechanisms}\label{sec:acceleration}

The cost breakdown of Section~\ref{sec:cost-breakdown} identifies Jacobian construction and the pebble temperature solve (84.4\%) as the primary computational bottleneck.
Three complementary acceleration mechanisms operate at different levels of the JSNK hierarchy, with multiplicative effect on total wall-clock time: NLE-EL reduces the cost per Jacobian evaluation (Section~\ref{sec:nlem}), Jacobian lagging reduces the number of Jacobian evaluations (Section~\ref{sec:jacobian-lagging}), and adaptive time stepping reduces the number of time steps (Section~\ref{sec:adaptive-time}).

The NLE-EL method (Section~\ref{sec:nlem}) replaces the expensive full multi-batch pebble model with a cheap homogenized low-order model during Jacobian construction, while retaining the exact model for the residual evaluation.
Table~\ref{tab:nle-perf} reproduces the three-way performance comparison from Ref.~\cite{liu_nlem_el}, obtained from a representative transient benchmark.

\begin{table}[h!]
\centering
\small
\caption{Performance comparison of NLE variants for multi-batch pebble temperature elimination on a representative transient benchmark. Data from Ref.~\cite{liu_nlem_el}.}
\label{tab:nle-perf}
\begin{tabular}{lrrr}
\toprule
& \textbf{NLE} & \textbf{NLE-OS} & \textbf{NLE-EL} \\
\midrule
Total CPU (s) & 4140.70 & 56.67 & 33.67 \\
Jacobian eval.\ (s) & 3350.30 & 33.06 & 14.29 \\
Multi-batch model (s) & 4124.40 & 19.70 & 16.01 \\
Low-order model (s) & --- & --- & 2.34 \\
Avg.\ Newton iterations & 6.17 & 8.01 & 6.41 \\
Speed-up & 1$\times$ & 73$\times$ & 123$\times$ \\
\bottomrule
\end{tabular}
\end{table}

NLE-EL achieves a 123$\times$ speedup over rigorous NLE while recovering near-identical Newton convergence (6.41 vs.\ 6.17 average iterations, compared to NLE-OS's degraded 8.01).
The multi-batch model accounts for 99.6\% of rigorous NLE's total CPU time---driving the necessity for elimination.
The low-order model costs only 2.34\;s, representing just 7\% of NLE-EL's total runtime.
These data are from a representative transient benchmark; the per-step saving accumulates multiplicatively over thousands of transient time steps.

\textbf{Jacobian lagging and adaptive time stepping.}
Both mechanisms are evaluated on an HTR-10 DLOFC transient spanning 30{,}000\;s.
Three configurations are compared: a fixed $\Delta t$ without Jacobian lagging (fixed $\Delta t = 0.01$\;s for the first 100\;s, then 0.1\;s; Jacobian updated at every Newton iteration), a fixed $\Delta t$ with Jacobian lagging (same $\Delta t$; Jacobian updated only at the first Newton iteration of each time step, Section~\ref{sec:adaptive-time}), and an adaptive $\Delta t$ with Jacobian lagging (adaptive $\Delta t$ via Eq.~\eqref{eq:adaptive-dt-general}, Jacobian updated only at the first Newton iteration per time step).

\begin{table}[htbp]
\centering
\small
\caption{Performance comparison of Jacobian lagging and adaptive time stepping on an HTR-10 DLOFC transient.}\label{tab:dlofc-perf}
\begin{tabular}{@{}lrrr@{}}
\toprule
& \textbf{Fixed $\Delta t$, no lag.} & \textbf{Fixed $\Delta t$, lag.} & \textbf{Adaptive $\Delta t$, lag.} \\
\midrule
Time steps & 309,000 & 309,000 & 18,453 \\
Newton iterations & 667,402 & 676,682 & 59,843 \\
GMRES iterations & 5,190,853 & 5,265,106 & 483,155 \\
Jacobian updates & 667,402 & 309,000 & 18,643 \\
Jacobian compute (s) & 17,363.00 & 8,020.00 & 481.00 \\
Total wall-clock (s) & 25,847.00 & 16,193.00 & 1,183.00 \\
Speed-up & 1$\times$ & 1.6$\times$ & 21.9$\times$ \\
\addlinespace
\multicolumn{4}{@{}l@{}}{\textit{First re-criticality peak}} \\
Peak time (s) & 10,212.7 & 10,212.7 & 10,213.9 \\
Peak power (MW) & 0.2360 & 0.2360 & 0.2361 \\
TRISO temp.\ ($^\circ$C) & 780.87 & 780.87 & 780.83 \\
\bottomrule
\end{tabular}
\end{table}

\begin{figure}[h!]
\centering
\includegraphics[width=\textwidth]{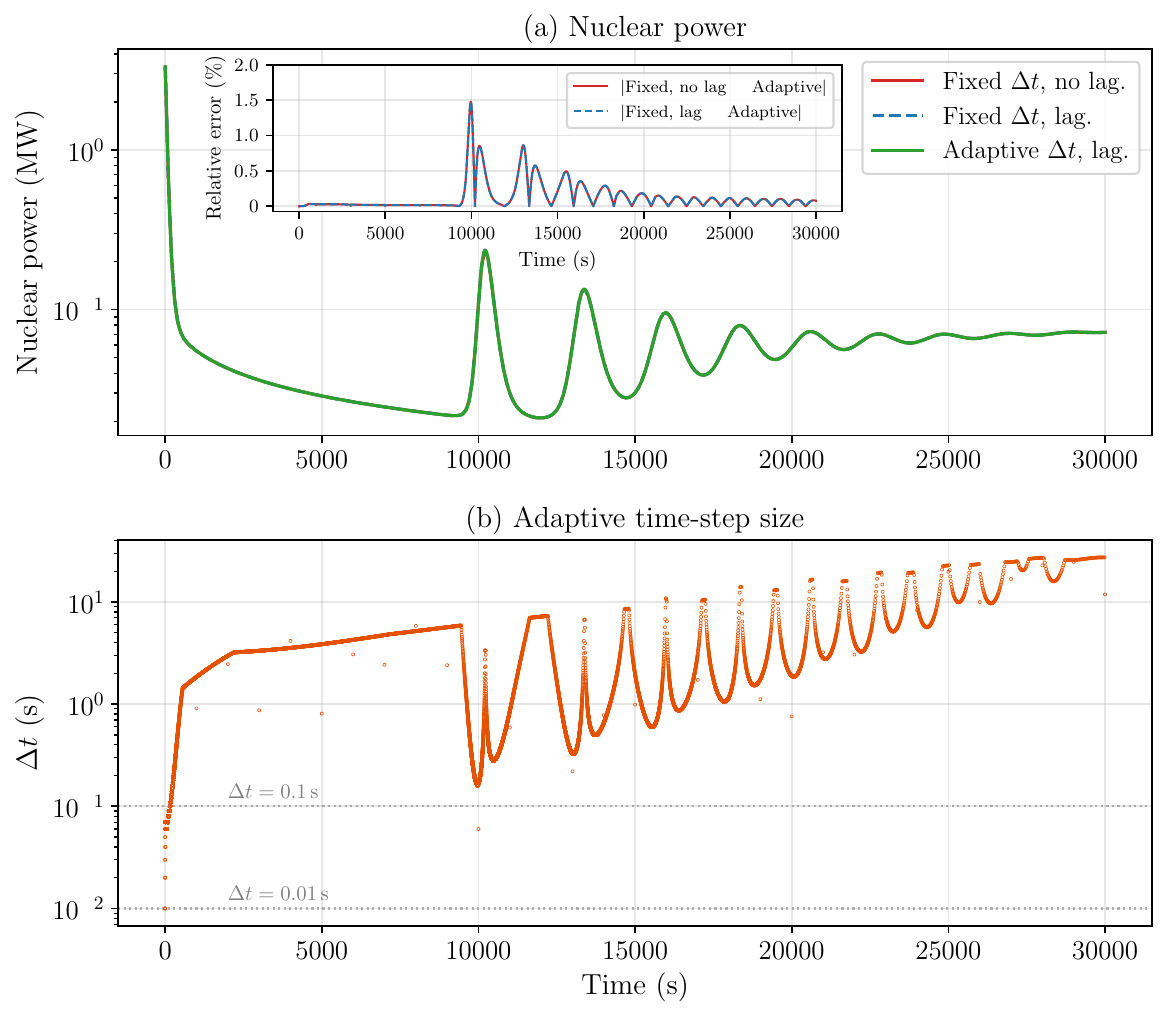}
\caption{HTR-10 DLOFC transient: (a) nuclear power for the three configurations, (b) adaptive time-step size $\Delta t$.}\label{fig:perf-dlofc-power}
\end{figure}
    
Jacobian lagging alone (Fixed, no lag. $\rightarrow$ Fixed, lagging) yields a 1.6$\times$ speedup.
Jacobian updates are reduced by 53.7\% (one per time step instead of one per Newton iteration), yet Newton iterations increase by only 1.4\%, confirming that the lagged Jacobian remains sufficiently accurate for the linearized system.

Adaptive time stepping (Fixed, lagging $\rightarrow$ Adaptive, lagging) provides an additional 13.7$\times$ speedup.
The number of time steps is reduced by 94.0\% (309{,}000 $\rightarrow$ 18{,}453).
Newton iterations per time step increase from 2.2 to 3.2---larger $\Delta t$ makes each step slightly harder---but the dramatic reduction in step count dominates the total cost.
This ability to take large time steps is a direct consequence of the monolithic Newton-Krylov formulation: by solving all physical fields simultaneously within a single nonlinear system, the fully-coupled Newton method eliminates the splitting errors inherent in operator-split (Picard-type) approaches, allowing the adaptive controller to increase $\Delta t$ by orders of magnitude without triggering numerical instability.

The combined effect of all three mechanisms is a 21.9$\times$ total speedup.
Jacobian computation time is reduced by 97.2\% (17{,}363.00\;s $\rightarrow$ 480.50\;s).
The first re-criticality peak---the most physically significant feature of the DLOFC transient---occurs at 10,213\;s with a peak power of 0.236\;MW and a TRISO fuel temperature of 780.9\;$^\circ$C. All three configurations predict identical peak timing (within 1.2\;s), power (within $1.3\times10^{-4}$\;MW), and temperature (within 0.04\;$^\circ$C), confirming that the 21.9$\times$ acceleration introduces no detectable loss of physical accuracy.
The two mechanisms act multiplicatively: Jacobian lagging reduces the per-step Jacobian cost, while adaptive time stepping reduces the number of steps.
Fig.~\ref{fig:perf-dlofc-power} shows the nuclear power histories for all three configurations and the adaptive time-step profile.

\subsubsection{Efficiency and Accuracy Comparison with TINTE}\label{sec:tinte-efficiency}

Section~\ref{sec:tinte} established that TAIHANG reproduces TINTE results to numerical precision across four verification cases.
This section examines the computational cost required to achieve those results.
TINTE is not merely a reference for physical accuracy---it is a mature, heavily optimized industrial code refined over decades of development, validated against AVR experiments~\cite{gerwin_tinte_2009}.
Its operator-split scheme advances each field sequentially, so an individual field solve is cheap; but because the physics is split, the coupled fields must be iterated to convergence within every time step, and these inner iterations---recorded separately in TINTE's own output---dominate the cost of a step.
TAIHANG instead assembles and solves the global system directly, and this subsection quantifies how the JSNK framework, NLE-EL, Jacobian lagging, and adaptive time stepping perform against this mature reference.

The TINTE convergence tolerances used in all verification cases are: $\mathrm{EPSNI} = 10^{-8}$, $\mathrm{EPSNO} = 10^{-8}$, $\mathrm{EPSFT} = 10^{-8}$, $\mathrm{EPSBT} = 10^{-8}$, $\mathrm{EPSGT} = 10^{-5}$, representing tight iterative convergence criteria that enforce strict convergence of each individual physics field. The GM block in the TINTE tn3 input card specifies that each coarse mesh cell is not further subdivided.

To quantify this, both codes are advanced over the same transient---the control rod withdrawal of Section~\ref{sec:tinte-crw}, spanning 100\,s---with the \emph{same} fixed step size, $\Delta t \in \{0.05, 0.1, 0.2, 0.5, 1\}$\,s.
Both codes run on a single core, so the comparison contains no contribution from parallel speedup, and both use the mesh and the tolerances listed above.
Temperature errors are measured against a converged reference solution computed by TINTE at $\Delta t = 0.01$\,s.
The error metric is the maximum over all time steps of the deviation in the peak fuel kernel temperature $\max T_{\mathrm{fue},k,i}$.

\begin{table}[htbp]
\centering
\caption{Fixed-$\Delta t$ comparison, both codes single-core; errors are the peak fuel kernel temperature deviation from a $\Delta t = 0.01$\,s TINTE reference. TINTE diverges at $\Delta t = 2$\,s.}\label{tab:dt-sweep}
\begin{tabular}{lcccccc}
\toprule
$\Delta t$ (s) & \multicolumn{2}{c}{TAIHANG} & \multicolumn{2}{c}{TINTE} & & \\
\cmidrule(lr){2-3} \cmidrule(lr){4-5}
 & Time (s) & Error ($^\circ$C) & Time (s) & Error ($^\circ$C) & Error ratio & Speedup \\
\midrule
0.05 & 319.5 & 0.126 & 3{,}519.1 & 0.212 & 1.68 & 11.0$\times$ \\
0.1 & 185.2 & 0.278 & 1{,}863.0 & 0.618 & 2.22 & 10.1$\times$ \\
0.2 & 92.3 & 0.575 & 950.3 & 1.520 & 2.64 & 10.3$\times$ \\
0.5 & 44.0 & 1.318 & 451.4 & 4.414 & 3.35 & 10.3$\times$ \\
1 & 23.8 & 2.447 & 259.6 & 10.770 & 4.40 & 10.9$\times$ \\
2 & 13.4 & 4.730 & \multicolumn{4}{c}{--- (TINTE diverges)} \\
\bottomrule
\end{tabular}
\end{table}

Table~\ref{tab:dt-sweep} reports the result.
Because both codes take the same number of steps at each $\Delta t$, the wall-clock ratio is exactly the ratio of per-step costs.
That ratio is essentially constant---10.1--11.0$\times$---across a fortyfold range of $\Delta t$.
TAIHANG costs 0.16--0.27\,s per step against TINTE's 1.76--2.60\,s, and the advantage neither grows nor erodes as the step size changes.

At $\Delta t = 2$\,s, TINTE's operator-split scheme becomes numerically unstable and the solution diverges, so no TINTE result is available at that step size; TAIHANG completes the same transient without difficulty.
This is consistent with the accuracy trend below: the splitting error that TAIHANG removes by construction is precisely what destabilizes the sequential scheme once the step becomes large enough.

The accuracy comparison is more striking.
At every $\Delta t$, TAIHANG is not only faster but more accurate: its error in the peak fuel kernel temperature is 1.7--4.4$\times$ smaller than TINTE's.
The margin also widens monotonically with $\Delta t$, from 1.68 at $\Delta t = 0.05$\,s to 4.40 at $\Delta t = 1$\,s.
This is the signature of the operator-splitting error in TINTE's sequential semi-implicit scheme: the error committed by advancing each field separately accumulates within a step and grows with the step size, whereas the monolithic JSNK solve of Section~\ref{sec:methodology} eliminates it by construction.
The fully-coupled formulation is therefore most valuable exactly where it matters most---at the large time steps that make long transients affordable.

Because TAIHANG is more accurate at every step size, it can reach a given accuracy with a coarser step---and therefore fewer steps---than TINTE.

\begin{table}[htbp]
\centering
\caption{Comparison at equivalent accuracy; TAIHANG reaches comparable accuracy with a coarser time step. Both codes single-core, errors as in Table~\ref{tab:dt-sweep}.}\label{tab:equal-accuracy}
\begin{tabular}{ccccccc}
\toprule
\multicolumn{3}{c}{TAIHANG} & \multicolumn{3}{c}{TINTE} & \\
\cmidrule(lr){1-3} \cmidrule(lr){4-6}
$\Delta t$ (s) & Error ($^\circ$C) & Time (s) & $\Delta t$ (s) & Error ($^\circ$C) & Time (s) & Speedup \\
\midrule
0.2 & 0.575 & 92.3 & 0.1 & 0.618 & 1{,}863.0 & 20.2$\times$ \\
0.5 & 1.318 & 44.0 & 0.2 & 1.520 & 950.3 & 21.6$\times$ \\
2 & 4.730 & 13.4 & 0.5 & 4.414 & 451.4 & 33.8$\times$ \\
\bottomrule
\end{tabular}
\end{table}

Table~\ref{tab:equal-accuracy} compares the two codes at equivalent accuracy.
In the first three rows TAIHANG is advanced with a time step at least twice that of TINTE and still attains a smaller error, giving a 19--22$\times$ wall-clock advantage.
The last row extends the comparison to $\Delta t = 2$\,s, where TINTE cannot produce a result at all: TAIHANG completes the transient in 13.4\,s, 34$\times$ faster than TINTE's closest comparable run.
The advantage at equivalent accuracy therefore exceeds the equal-$\Delta t$ advantage of Table~\ref{tab:dt-sweep}, because it multiplies the per-step gain by the coarser step that the accuracy margin permits.

Together with the accuracy verification of Section~\ref{sec:tinte}, this comparison completes the argument: the JSNK framework, through NLE-EL, Jacobian lagging, and adaptive time stepping, delivers the same results as the mature TINTE code with substantially less total computational effort. The advantage is structural---rooted in the elimination of operator-splitting errors---not an artifact of implementation or hardware.
\FloatBarrier

\subsection{Capability Demonstrations}\label{sec:capability}

The two demonstrations in this section extend the assessment beyond the cases verified in Section~\ref{sec:tinte}.
Both apply the same physics models and solver infrastructure, without modification, to transients that the preceding sections do not cover.
Section~\ref{sec:plofc} examines a loss-of-forced-cooling transient in which natural circulation develops with the flow direction determined by buoyancy alone; Section~\ref{sec:3d-demo} examines a fully three-dimensional transient in which discrete control-rod and helium channels are individually resolved.

\subsubsection{Core Flow Reversal: Verification and Reference-Code Convergence Failure}\label{sec:plofc}

The final transient is a hypothetical scenario: the main circulator trips, its flaps fail to close, and the secondary heat sink is lost at the same time. It is selected because the concurrent failures drive the primary circuit into a regime that the verification cases of Section~\ref{sec:tinte} never reach.
Two features make that regime demanding.
The flow direction reverses, so the momentum convection term changes sign, and the velocity, pressure, and temperature fields become mutually dependent through the buoyancy head, with a coupling direction that is not known a priori.
The buoyancy head that sustains the circulation is also generated around the whole primary circuit---across the steam generator, the circulator, and the connecting ducts---rather than within the core alone, so the core and the circuit are tightly coupled and must be solved together.
Operator splitting is therefore most stressed in this configuration, and the fully-coupled formulation most advantageous.
This section reports both outcomes: TINTE reproduces the flow reversal, in agreement with TAIHANG, but does not converge on the longer transient that follows.

Starting from the steady-state full-power condition (250\,MW, 96\,kg/s, 7\,MPa), an emergency shutdown is assumed at $t = 0$ together with a trip of the main helium circulator.
Two prescribed ramps of Section~\ref{sec:boundary-control} are applied simultaneously: the inlet mass flow rate falls linearly from 96 to 0\,kg/s over the first 40\,s (circulator coast-down), and the steam generator thermal load falls from its nominal value to zero over the first 30\,s (loss of the secondary heat sink).
The combination differs from the loss-of-heat-sink case of Section~\ref{sec:tinte-lohs}, which applies the steam generator ramp alone.
The transient is followed for 10\,h on a 2-D R--Z model of the core and primary circuit, using the same physics models and solver settings as the verification cases of Section~\ref{sec:tinte}.

\begin{figure}[!h]
    \centering
    \includegraphics[width=\textwidth]{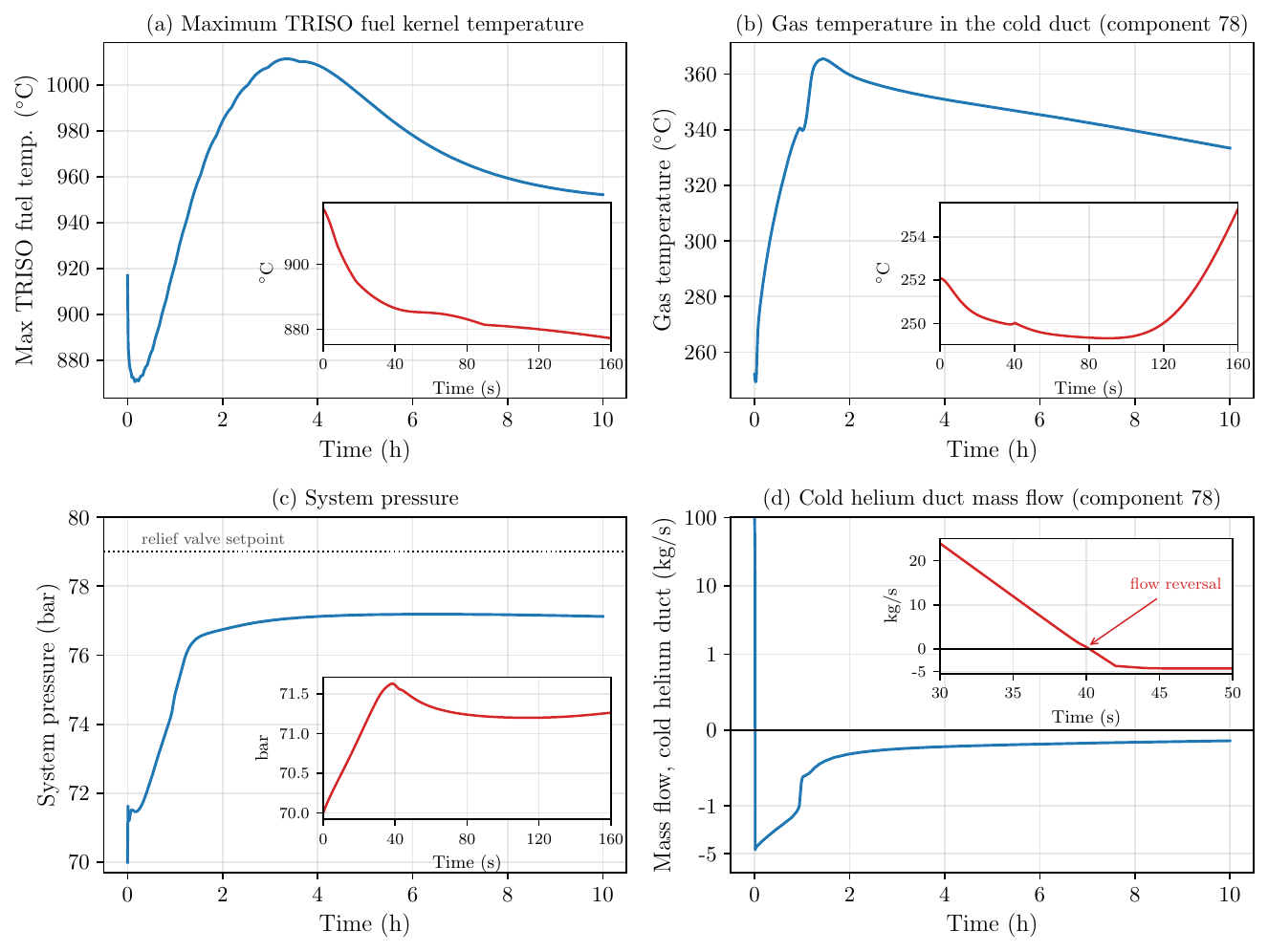}
    \caption{PLOFC with core flow reversal.
    The insets show the first 160\,s, except in (d), where the window is 30--50\,s to resolve the flow reversal.}\label{fig:plofc-transient}
\end{figure}

Fig.~\ref{fig:plofc-transient} tracks the transient over its full 10\,h duration.
The fission power falls from 250\,MW to 2.32\,MW by $t = 12{,}060$\,s and to 1.69\,MW at the end of the transient, the residual level being set by decay heat.
The maximum TRISO fuel kernel temperature (Fig.~\ref{fig:plofc-transient}a) dips to 870.6\,$^\circ$C at $t = 560$\,s, rises to a peak of 1011.5\,$^\circ$C at $t = 12{,}060$\,s once the steam generator heat sink has been lost, and then declines to 952.2\,$^\circ$C.
The gas temperature in the cold helium duct (Fig.~\ref{fig:plofc-transient}b) dips only 2.8\,$^\circ$C, reaching its minimum of 249.3\,$^\circ$C at $t = 90$\,s, then rises to 365.5\,$^\circ$C at $t = 5200$\,s before relaxing to 333.4\,$^\circ$C at the end of the transient.
The system pressure (Fig.~\ref{fig:plofc-transient}c) rises from 70.00\,bar to a peak of 77.19\,bar at $t = 22{,}970$\,s and relaxes to 77.12\,bar.
The peak remains below the 79\,bar relief valve setpoint, and the relief valve mass flow is identically zero throughout the transient, so the primary pressure boundary is never challenged.
The mass flow in the cold helium duct (Fig.~\ref{fig:plofc-transient}d) is the quantity that defines the case.
It falls linearly with the circulator coast-down and crosses zero at $t \approx 40$\,s, as the coast-down ramp completes and the forced circulation head disappears.
It then reverses, reaching $-4.376$\,kg/s at $t = 46$\,s---4.6\% of the nominal mass flow in magnitude---before decaying to $-0.140$\,kg/s at the end of the transient, as the buoyancy head weakens with the cooling core.

\begin{figure}[!h]
    \centering
    \includegraphics[width=\textwidth]{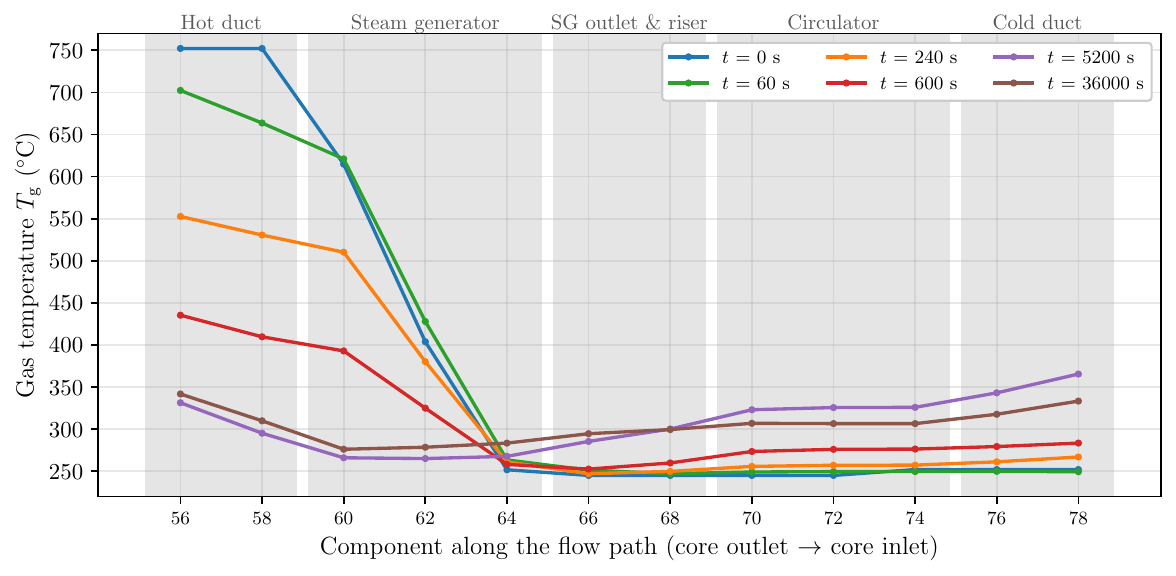}
    \caption{Gas temperature along the primary circuit at six times during the transient.
    The circuit is unrolled in the direction of the initial forced flow}\label{fig:plofc-loop}
\end{figure}

Fig.~\ref{fig:plofc-loop} unrolls the circuit along the flow path and shows why the reversal matters.
At $t = 0$ the profile is the familiar staircase: the gas leaves the core at 752\,$^\circ$C, is cooled to 245\,$^\circ$C across the steam generator, and returns through the cold helium duct at 252\,$^\circ$C.
The 7\,$^\circ$C recovery between the steam generator outlet and the cold helium duct is the compression work imparted by the helium circulator.
Over the first 10\,min the hot end of the profile collapses from 752 to 435\,$^\circ$C as the forced flow stagnates.
Thereafter the profile is nearly flat---spanning 100\,$^\circ$C at $t = 5200$\,s and 66\,$^\circ$C at the end of the transient---and the steam generator remains its coldest point.
Because the flow has reversed, however, the gas now enters the circuit from the right-hand end of the figure, is cooled in the steam generator, and is reheated to 330--340\,$^\circ$C by the still-warm metal of the steam generator inlet section and the hot helium duct before re-entering the core.

\begin{figure}[!h]
    \centering
    \includegraphics[width=0.95\textwidth]{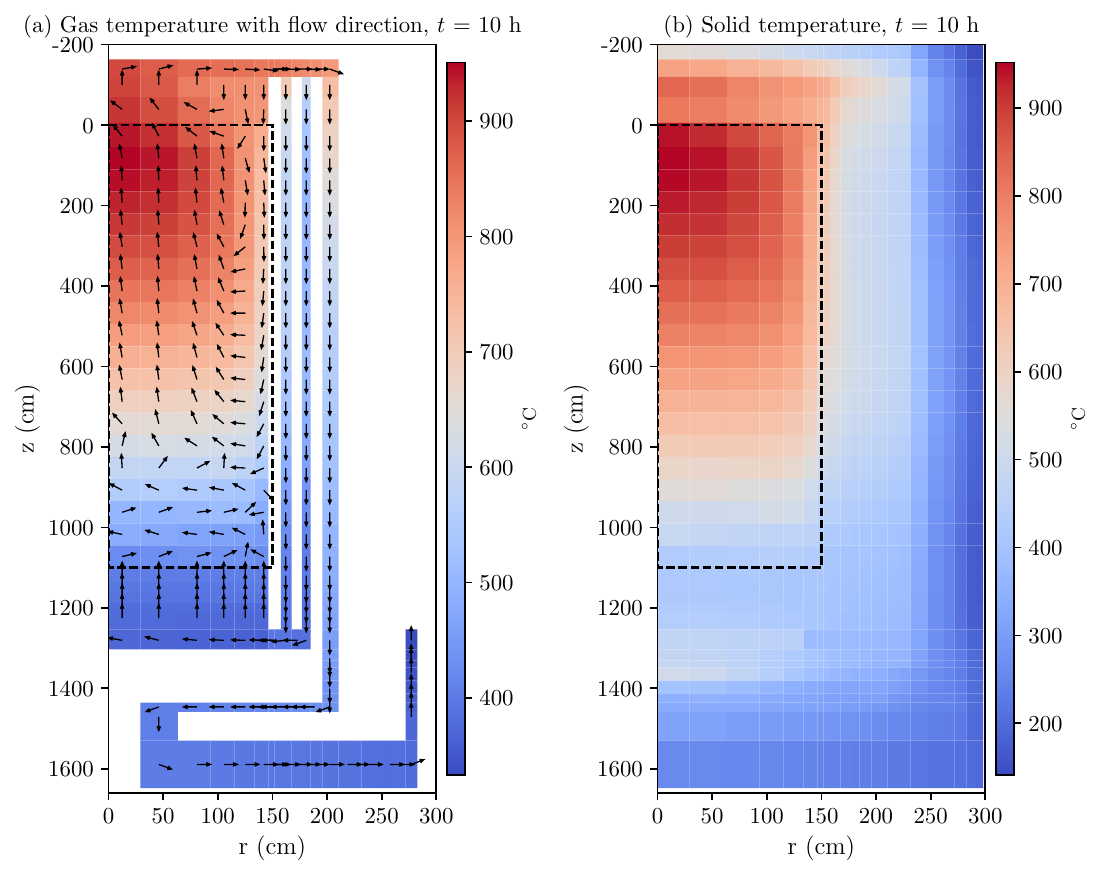}
    \caption{Core fields at $t = 10$\,h.
    The dashed box marks the pebble-bed region.}\label{fig:plofc-fields}
\end{figure}

Fig.~\ref{fig:plofc-fields} shows the corresponding temperature fields at $t = 10$\,h.
The flow-direction vectors (Fig.~\ref{fig:plofc-fields}a) point up the bed, where in the steady state (Fig.~\ref{fig:tinte-steady-2d}d) they point down; only the bed's outermost cells still flow the original way.
The cold helium channels reverse with it, from 96.0\,kg/s in the steady state to 0.14\,kg/s at $t = 10$\,h, the latter matching the 0.140\,kg/s obtained independently for the cold helium duct of the primary circuit (Fig.~\ref{fig:plofc-transient}d).
Both fields (Fig.~\ref{fig:plofc-fields}a,b) retain a strong axial gradient across the bed: the bed-averaged gas temperature falls from 859\,$^\circ$C at the hot end to 467\,$^\circ$C at the cold end, so the gas gains about 390\,$^\circ$C as it traverses the bed in the reversed direction, and the solid temperature follows it within 2\,$^\circ$C.

\begin{figure}[!h]
    \centering
    \includegraphics[width=\textwidth]{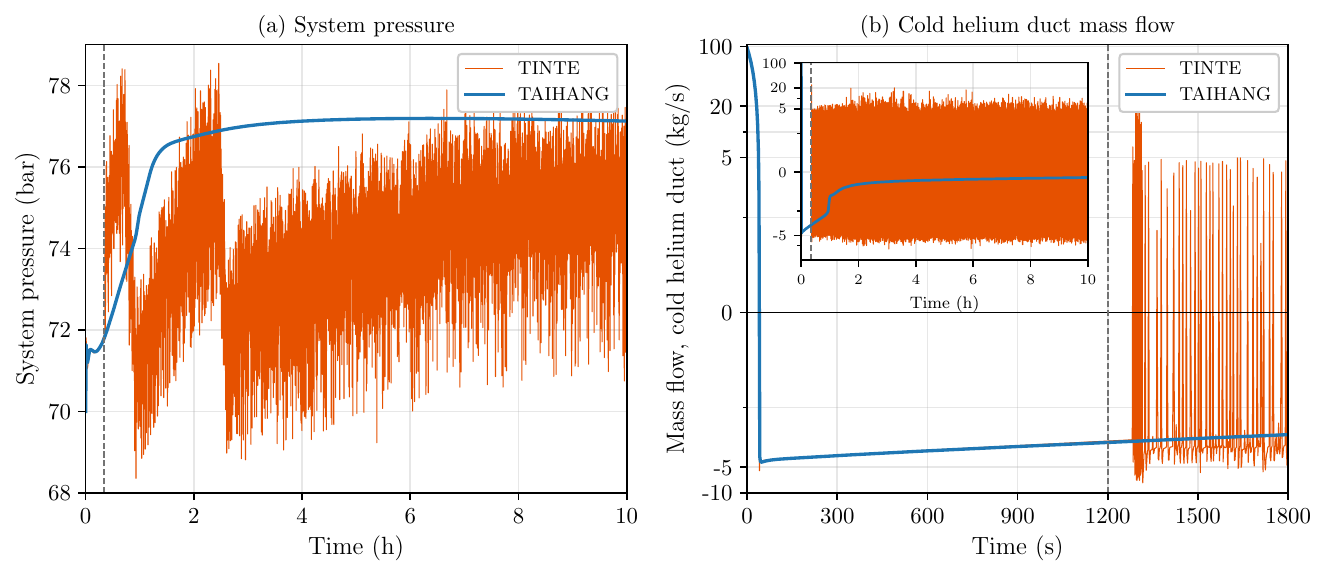}
    \caption{TAIHANG and TINTE on the flow-reversal transient.
    The inset in (b) covers the full 10\,h.}\label{fig:plofc-tinte}
\end{figure}

The reversal itself is verified against TINTE (Fig.~\ref{fig:plofc-tinte}).
The two codes agree through the coast-down, the zero crossing, the reversal peak, and the establishment of natural circulation: at $t = 44$\,s TINTE gives $-4.32$\,kg/s in the cold helium duct against TAIHANG's $-4.26$\,kg/s, and the duct gas temperatures differ by at most 1.7\,$^\circ$C over the first 1000\,s.

Beyond $t \approx 1200$\,s, however, TINTE does not converge.
Its system pressure and cold-duct mass flow begin to oscillate at that instant and never settle: over the remaining 9.5\,h the pressure spans 68.4--78.5\,bar and the duct flow swings between $-12.4$ and $+24.3$\,kg/s, where TAIHANG predicts a smooth rise to 77.19\,bar and a smooth decay of the reversed flow to $-0.14$\,kg/s.
The oscillation is numerical rather than physical---its period follows the time step, the signature of a per-step non-convergence rather than of a density-wave or acoustic mode---and reducing the time step does not help: the oscillation persists at maximum steps from 2\,s down to 0.1\,s.
The pressure TINTE reports peaks at 78.5\,bar, just below the 79\,bar setpoint, yet the relief valve---which TAIHANG never actuates---opens in two episodes, at $t = 0.71$--$0.93$\,h and $t = 2.46$--$2.59$\,h, discharging 52{,}164\,mol of helium in total, 15.0\,\% of the primary inventory.

\FloatBarrier

\subsubsection{Three-Dimensional Modelling}\label{sec:3d-demo}

All verification and performance evaluation presented in Sections~\ref{sec:tinte} and~\ref{sec:performance} used 2-D R-Z axisymmetric geometry.
While sufficient for the axisymmetric transients verified against TINTE, 2-D models cannot capture scenarios involving azimuthal asymmetry---partial control rod movement, azimuthal power non-uniformity induced by pebble flow, and bypass flow through narrow gaps between graphite blocks.
To demonstrate TAIHANG's native 3-D capability, a 3-D core model is constructed that explicitly resolves the discrete control rod and helium channels.
In its full 360$^\circ$ geometry, the core contains 30 control rod channels and 30 cold helium channels, each individually resolved in the mesh.

\begin{figure}[!h]
    \centering
    \includegraphics[width=0.75\textwidth]{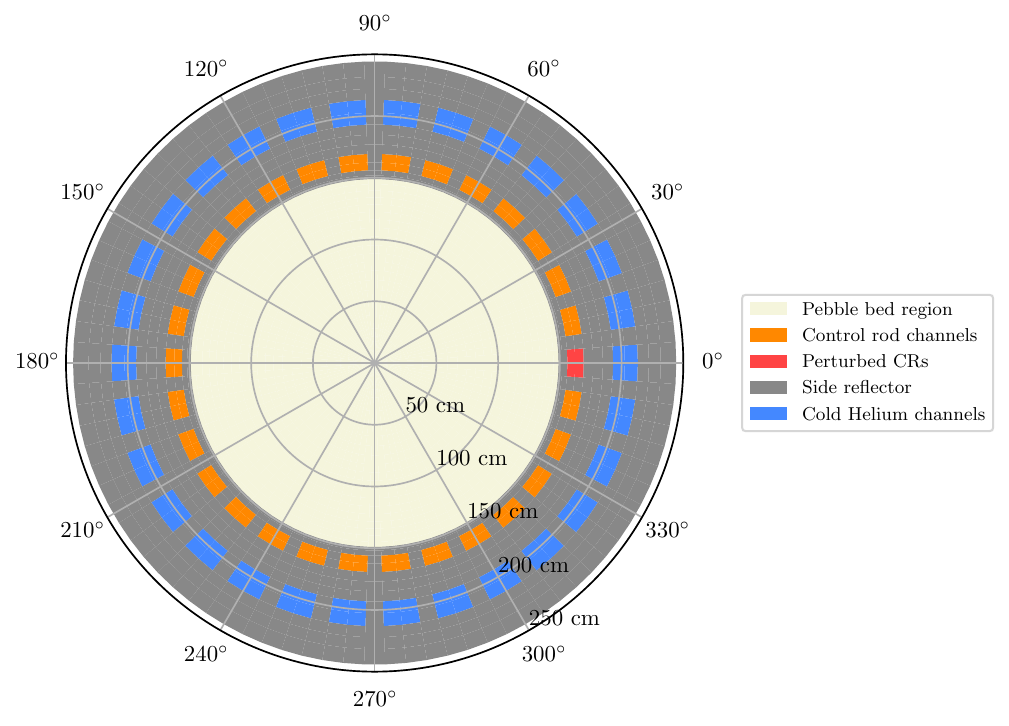}
    \caption{Material zones at the core midplane.}\label{fig:3d-material}
\end{figure}

Two sector types populate the core:
Type~A (30 sectors) spans 8$^\circ$ and contains one helium channel and one control rod channel (resolved with two circumferential fine mesh cells);
Type~B (30 sectors) spans 4$^\circ$ and contains no helium channel---the position is filled by graphite reflector, representing the solid region between adjacent helium channels.
Sectors alternate circumferentially as A--B--A--B, producing 60 sectors in total.
In the actual HTR-PM design, six of the Type~A sectors contain absorber ball channels instead of control rods; for simplicity, the present model assigns control rods to all 30 Type~A sectors, which does not affect the qualitative features of the 3-D demonstration.
The discrete channel layout produces a circumferentially non-uniform steady-state flux distribution, a feature absent in axisymmetric models.
The same physics models (Section~\ref{sec:models}) and solver methods (Section~\ref{sec:methodology}) are used without modification.

Exploiting the core symmetry, the computational domain spans one half ($0^\circ$--$180^\circ$) of the full core.
The computational mesh of the half-core domain contains $N_r \times N_z \times N_\theta = 45 \times 94 \times 45 = 190{,}350$ cells, with 789{,}979 coupled degrees of freedom; the full 360$^\circ$ equivalent contains 90 azimuthal cells ($30 \times 2$ for Type~A plus $30 \times 1$ for Type~B) at $4^\circ$ resolution.
Fig.~\ref{fig:3d-material} shows the material layout at the core midplane: control rod channels appear in orange (unperturbed) and red (withdrawn), cold helium channels in blue, and the pebble bed in beige.

\begin{figure}[!h]
    \centering
    \includegraphics[width=\textwidth]{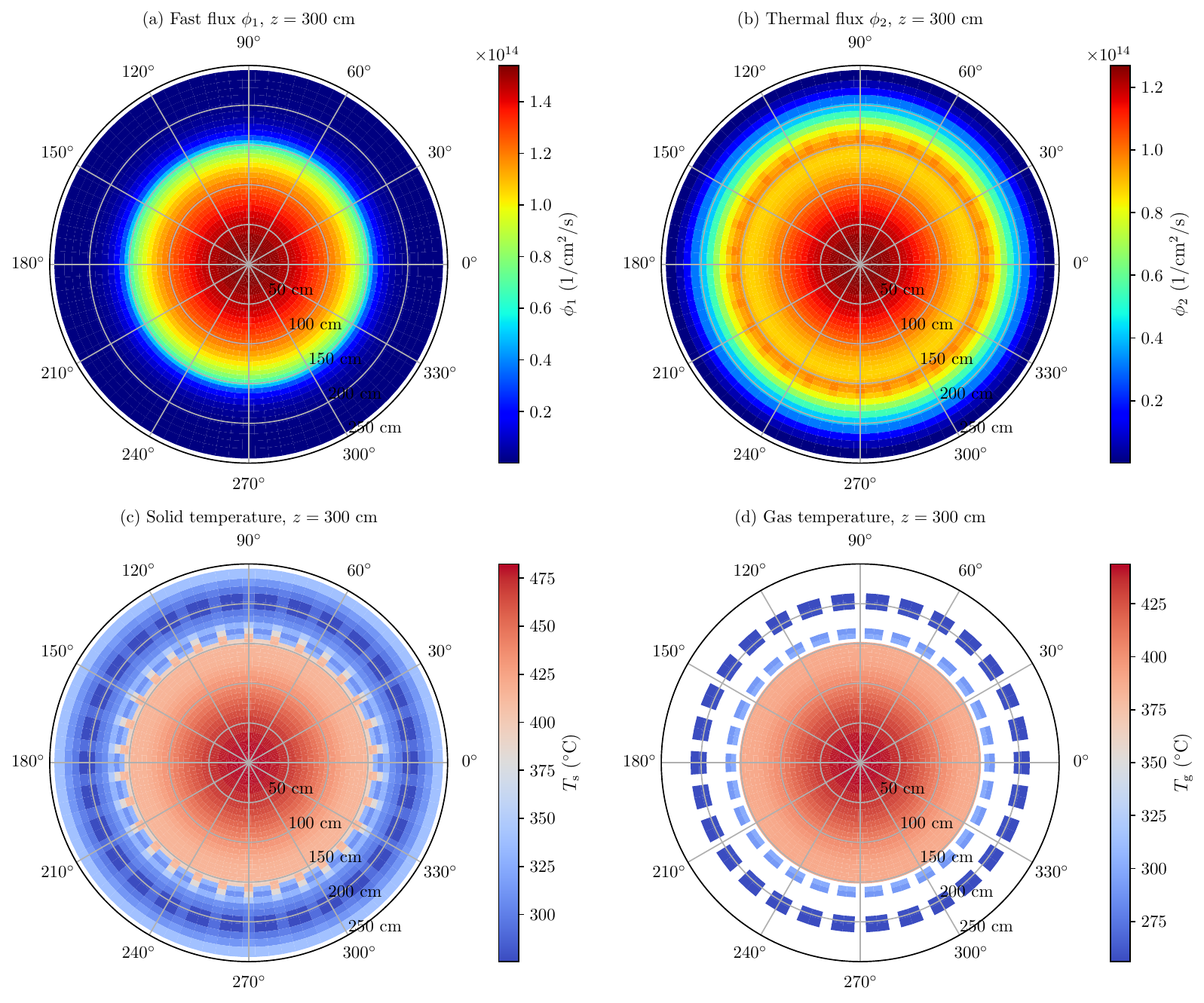}
    \caption{Steady-state $r$--$\theta$ distributions at $z=300$\,cm.}\label{fig:3d-steady}
\end{figure}

Fig.~\ref{fig:3d-steady} shows the steady-state $r$--$\theta$ distributions from which the transient begins.
The fast and thermal neutron fluxes (Fig.~\ref{fig:3d-steady}a,b) at the core midplane exhibit pronounced azimuthal variation, with flux variation tracing the alternating A--B sector pattern, with depressions at the control rod positions.

Starting from the full-power steady-state condition, a single control rod in the $\pm4^\circ$ sector (red region in Fig.~\ref{fig:3d-material}) is withdrawn over 70\,s, introducing a localized positive reactivity insertion.
The physical sequence is straightforward: the local reduction in neutron absorption produces an asymmetric flux and power peak in the affected region; the resulting fuel and moderator temperature rise activates negative Doppler and moderator temperature feedback, which limits the excursion.
No rod movement occurs in the remaining 29 control rod channels.
The transient is followed for 1000\,s, using adaptive time stepping with Jacobian lagging throughout.

\begin{figure}[!h]
    \centering
    \includegraphics[width=\textwidth]{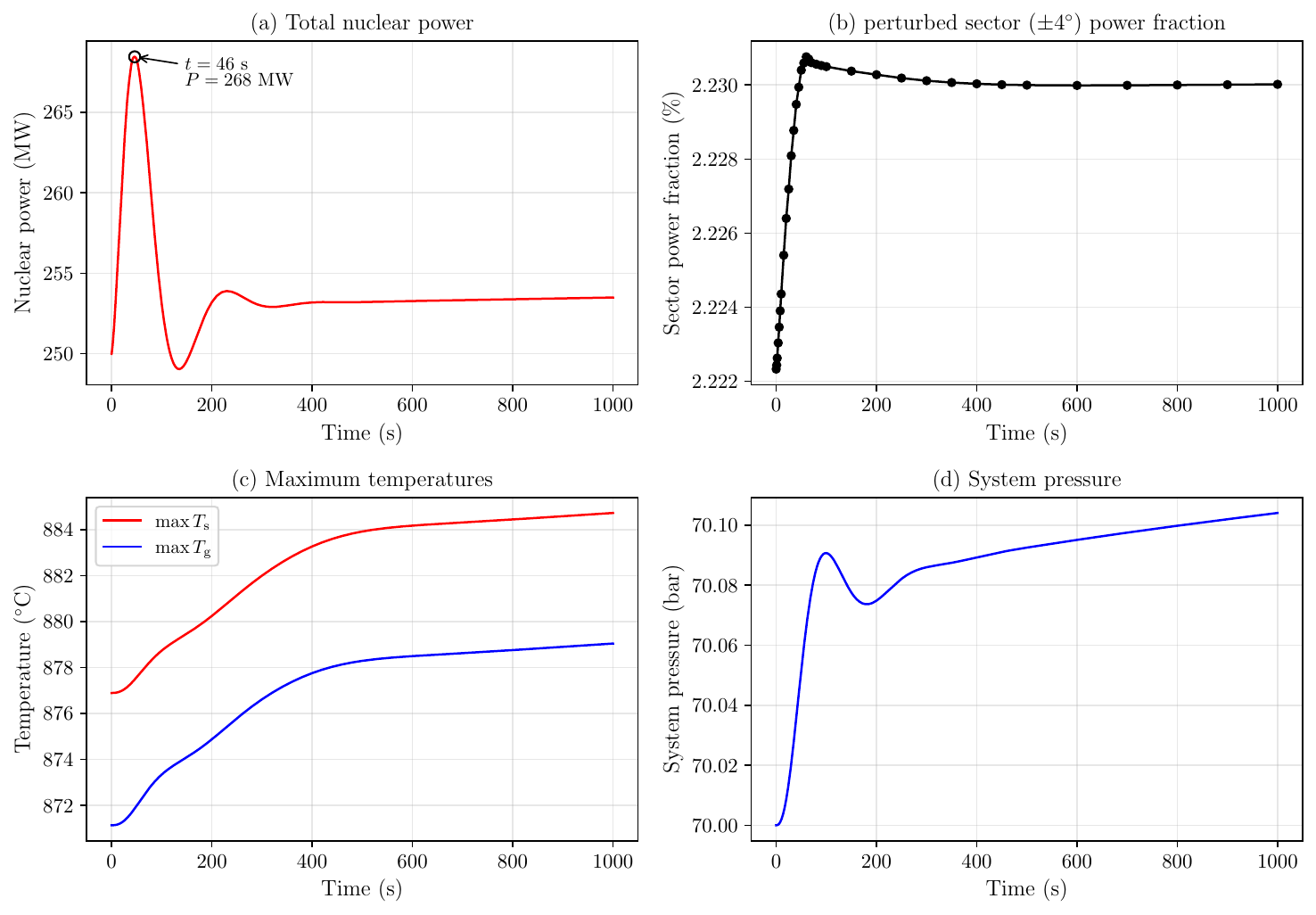}
    \caption{Partial control rod withdrawal transient.
    The power peak is marked.}\label{fig:3d-transient}
\end{figure}

Fig.~\ref{fig:3d-transient} tracks four quantities over the 1000\,s transient.
The total nuclear power (Fig.~\ref{fig:3d-transient}a) increases from 250\,MW to a peak of 270\,MW (+8.1\%) at $t \approx 46$\,s, driven by the flux redistribution toward the rod-withdrawn region; negative Doppler feedback then brings the power back down, and it settles to approximately 254\,MW by the end of the transient.
The fraction of total fission power generated in the $\pm4^\circ$ withdrawn sector (Fig.~\ref{fig:3d-transient}b) remains near 2.2\% (the $8^\circ/360^\circ$ geometric share) throughout the transient.
The maximum solid temperature (Fig.~\ref{fig:3d-transient}c) rises from 869\,$^\circ$C to 878\,$^\circ$C and the maximum gas temperature from 864\,$^\circ$C to 873\,$^\circ$C, both increasing modestly as the elevated power level heats the core.
The system pressure (Fig.~\ref{fig:3d-transient}d) rises from 70.0\,bar to 70.1\,bar.
The bounded, non-diverging evolution of all four quantities demonstrates that the negative temperature feedback successfully limits the perturbation.

\begin{figure}[h!]
    \centering
    \includegraphics[width=\textwidth]{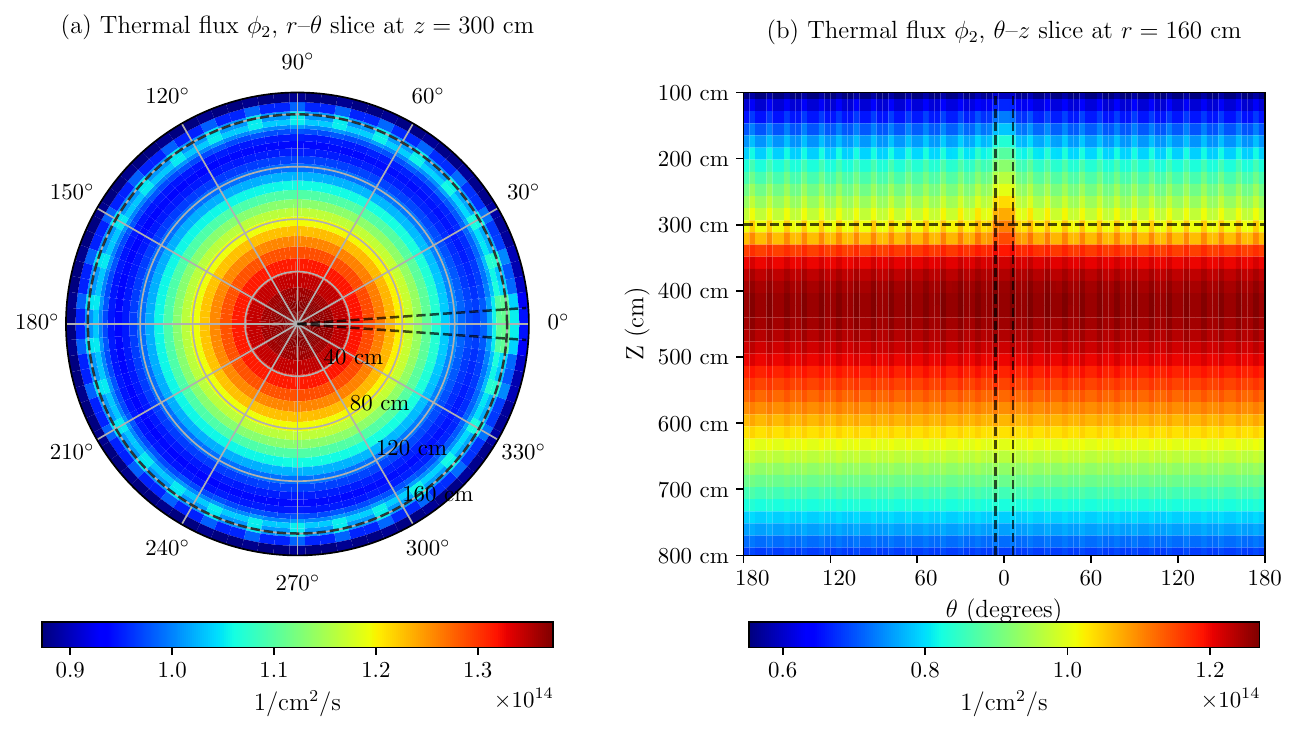}
    \caption{Thermal neutron flux $\phi_2$ at $t = 45$\,s.
    The dashed circle at $r = 160$\,cm marks the side reflector, near the control rods.}\label{fig:3d-rtheta}
\end{figure}

The spatial structure of the asymmetry is examined near the power peak, at $t = 45$\,s.
Fig.~\ref{fig:3d-rtheta} shows the thermal neutron flux $\phi_2$ in polar ($r$--$\theta$) and $\theta$--$z$ coordinates.
The elevated flux in the rod-withdrawn angular sectors is clearly visible in the $r$--$\theta$ plane (panel~a), and the $\theta$--$z$ slice at $r = 160$\,cm (panel~b) shows that the elevated flux spans the axial extent of the control rod channels.
The perturbation is therefore spatially localized to the affected channels.

\begin{figure}[h!]
    \centering
    \includegraphics[width=\textwidth]{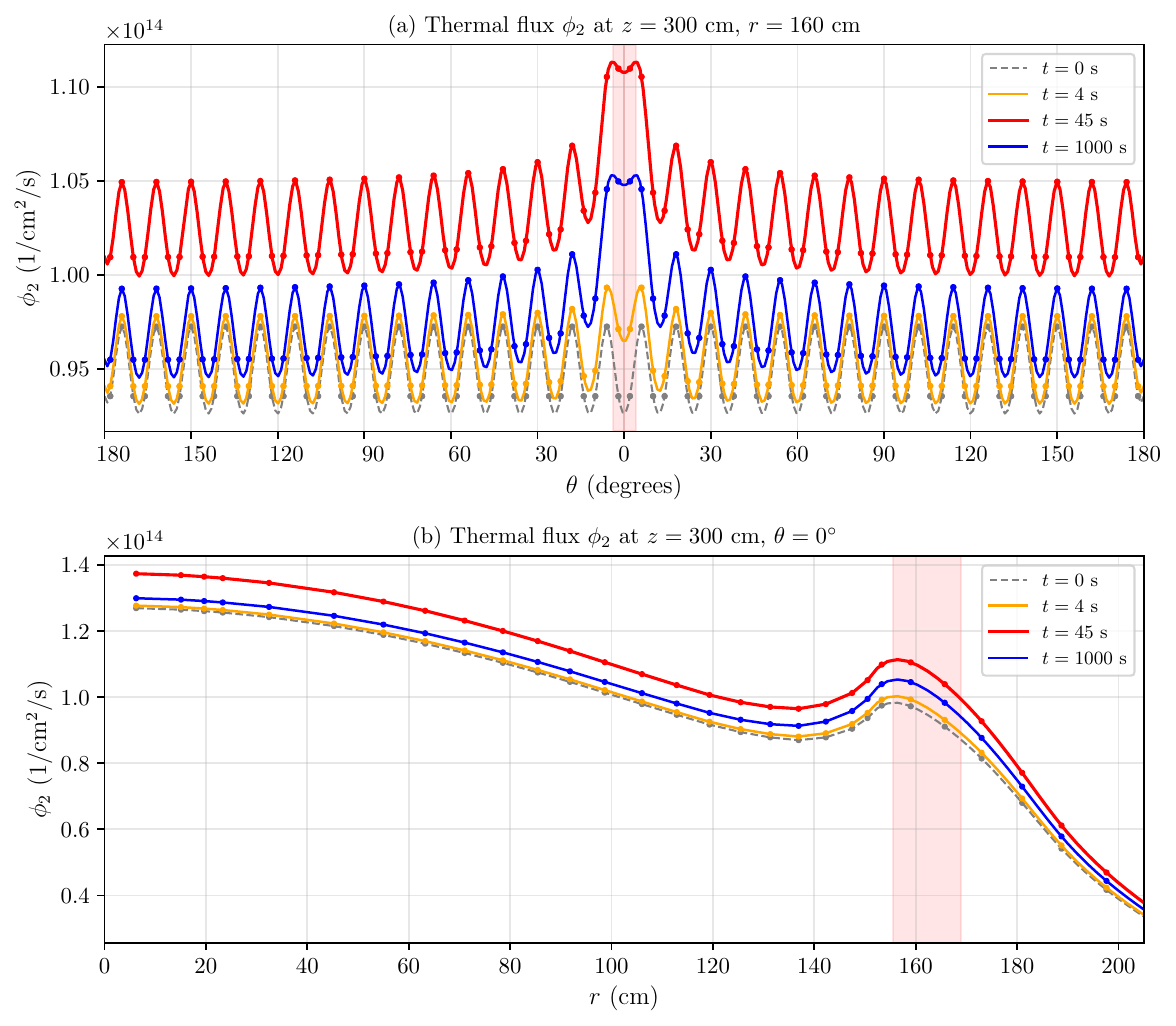}
    \caption{Temporal evolution of thermal flux $\phi_2$ at $z = 300$\,cm.}\label{fig:3d-evolution}
\end{figure}

Fig.~\ref{fig:3d-evolution} shows the temporal evolution of the thermal flux $\phi_2$ in both azimuthal and radial directions at $z = 300$\,cm, at $t = 0$, 4, 45, and 1000\,s.
At $t = 0$, the azimuthal profile (panel~a, gray dashed curve) exhibits 30 valleys and 30 peaks of equal amplitude, reflecting the 30 evenly spaced Type~A (control rod) and Type~B (graphite reflector) sectors with identical control rod insertion depths.
At $t = 4$\,s (orange curve), the flux rises locally within the $\pm4^\circ$ withdrawn sector, while the remainder of the profile remains essentially unchanged.
By $t = 45$\,s (red curve), the flux at the withdrawn sector reaches its maximum and the entire azimuthal profile is elevated, indicating that the perturbation has propagated globally through the fully-coupled system.
At $t = 1000$\,s (blue curve), the profile has partially relaxed, though the flux at the $\pm4^\circ$ location remains above the neighboring angular positions.
The radial profile (panel~b) rises above the steady-state baseline at $t = 4$\,s, peaks near $t = 45$\,s, and declines through $t = 1000$\,s as the system relaxes, with the flux increase concentrated in the pebble-bed region ($r \leq 150$\,cm).

Together, these results establish that the 3-D simulation is physically self-consistent.
The steady-state distributions resolve individual channels and capture the resulting circumferential non-uniformity (Fig.~\ref{fig:3d-steady}).
The transient global quantities remain bounded and converge to a stable post-perturbation state (Fig.~\ref{fig:3d-transient}).
The perturbation is spatially confined to the rod-withdrawn sector (Fig.~\ref{fig:3d-rtheta}), and the azimuthal and radial flux evolution is smooth and physically reasonable (Fig.~\ref{fig:3d-evolution}).

Taken together, the verification against TINTE in 2-D (Section~\ref{sec:tinte}), the numerical performance characterization (Section~\ref{sec:performance}), and the physically self-consistent 3-D results presented here demonstrate a consistent capability: the same platform, using identical physics models and solver infrastructure, scales from 2-D axisymmetric verification to 3-D models with explicitly resolved discrete channels---capturing circumferential heterogeneity that is inaccessible to axisymmetric representations---without any code modification.
\FloatBarrier

\section{Conclusion and Future Work}\label{sec:conclusion}

This paper has presented TAIHANG, a self-developed 3-D multi-physics fully-coupled analysis platform for pebble-bed HTGRs.
TAIHANG adopts the Jacobian-Split Newton-Krylov (JSNK) method as its foundational numerical algorithm, establishing a unified coupling framework that treats multi-physics, multi-scale, and multi-component coupling within a single nonlinear system.
A globally convergent modified Newton method, employing Rayleigh quotient positivity preservation and backtracking line search with the Armijo condition, ensures robust nonlinear convergence.
The equivalent low-order nonlinear elimination method (NLE-EL) resolves the accuracy-efficiency trade-off in multi-batch pebble temperature elimination.
Adaptive time stepping and Jacobian lagging act multiplicatively to compress both the number of time steps and the cost per step.
A layered software architecture with a unified abstract physics-solver interface separates physical modeling from numerical solution, supporting both 2-D $(r,z)$ and 3-D $(r,z,\theta)$ cylindrical geometry and accommodating future physics modules---steam generator, secondary circuit, multi-module plant configurations, and beyond---through the same coupling framework.
The platform's physical models mirror those of TINTE, ensuring that the analysis is grounded in engineering-grade formulations, not simplified academic idealizations.
TINTE input compatibility ensures that existing validated reactor models can be used directly, preserving the engineering investment in these models while upgrading the solution methodology from operator-split to fully-coupled Newton-Krylov.

Code-to-code verification against TINTE demonstrates near-identical results across all test cases.
At steady state, $k_{\mathrm{eff}}$ agrees to $-0.002$\,pcm and all field maxima differ by less than $10^{-3}$\,\%.
Transient verification covers control rod withdrawal, loss of heat sink, and a 30,000\,s DLOFC sequence with multiple re-criticality peaks; TAIHANG reproduces the TINTE time histories to within numerical precision throughout.

Numerical performance evaluation confirms the JSNK framework's effectiveness: it achieves the best balance among JFNK, DJNK, and JSNK, with 7.7$\times$ less wall-clock time than DJNK at equivalent Newton convergence.
NLE-EL reduces the multi-batch pebble computational cost by 123$\times$ compared to the rigorous nonlinear elimination.
On an HTR-10 DLOFC transient, the combination of adaptive time stepping and Jacobian lagging reduces the total wall-clock time by 21.9$\times$---from 25,847\,s to 1,183\,s---with no detectable loss of accuracy in the predicted re-criticality peak timing, power, or fuel temperature.
Against the reference code itself, and on a single core, a control rod withdrawal transient completes 10--11$\times$ faster at matched time steps and 20--34$\times$ faster at matched accuracy.

Two capability demonstrations extend the assessment beyond this verified envelope.
A PLOFC is computed in which natural circulation develops with the temperature and flow fields tightly coupled.
TAIHANG agrees with TINTE through the coast-down, the zero crossing and the reversal peak, but TINTE then fails to converge: its pressure and cold-duct flow oscillate at maximum time steps ranging from 2\,s down to 0.1\,s, and its relief valve actuates spuriously, discharging 15\,\% of the helium inventory, whereas TAIHANG completes the transient with its relief valve never actuating.
A 3-D core model based on HTR-PM resolving 30 discrete control rod channels and 30 helium channels produces a circumferentially non-uniform steady-state flux distribution, and the withdrawal of a single control rod yields a total power peak of 270\,MW (+8.1\,\%) confined to the rod-withdrawn sector; the smooth evolution of the azimuthal and radial flux profiles across four time snapshots confirms the consistency of the 3-D discretization and time integration.

Taken together, the verification, performance evaluation, and capability demonstrations presented above identify three advantages of the fully-coupled formulation over the reference code: greater efficiency, greater robustness, and greater capability.

Several directions for future work are underway.
The multi-circuit (level~4) and multi-module (level~5) coupling capabilities have been implemented in the code base and are undergoing comprehensive verification; they will be reported in subsequent publications.
A full steam generator secondary-side model with phase change is being integrated to close the primary-to-secondary energy conversion loop.
Extension to water and air ingress accidents will further exercise the chemical corrosion and multi-component gas transport models already in place.
In the longer term, the platform's extensible architecture positions it to address Very-High-Temperature Gas-cooled Reactors (VHTGR), nuclear-hydrogen-electricity-heat cogeneration plants, and other advanced multi-module energy systems---substantially shortening the simulation tool development cycle and providing key computational support for the continued evolution of HTGR technology.

\section*{Nomenclature}
\phantomsection
\addcontentsline{toc}{section}{Nomenclature}

\subsubsection*{Abbreviations}
\noindent\begin{tabular}{@{}p{0.25\linewidth} p{0.69\linewidth}@{}}
ATWS & Anticipated Transient Without Scram \\
DJNK & Finite Difference Jacobian-based Newton-Krylov \\
DLOFC & Depressurized Loss of Forced Cooling Accident \\
FVM & Finite Volume Method \\
GMRES & Generalized Minimal Residual \\
HDF5 & Hierarchical Data Format, version 5 \\
HTGR & High-Temperature Gas-cooled Reactor \\
HTR-10 & 10\,MW${}_{\mathrm{th}}$ test reactor (Tsinghua) \\
HTR-PM & High-Temperature Gas-cooled Reactor Pebble-bed Module \\
HTR-PM600 & 600\,MWe commercial HTR-PM plant \\
JFNK & Jacobian-Free Newton-Krylov \\
JSNK & Jacobian-Split Newton-Krylov \\
LOHS & Loss of Heat Sink \\
NLE & Nonlinear Elimination \\
NLE-EL & Equivalent Low-order Nonlinear Elimination \\
NLE-OS & Operator-Split Nonlinear Elimination \\
NSSS & Nuclear Steam Supply System \\
PLOFC & Pressurized Loss of Forced Cooling Accident \\
SCRAM & Safety Control Rod Axe Man (emergency shutdown) \\
TINTE & Reactor physics and thermal-hydraulic transient analysis code for HTGRs, developed at Forschungszentrum J\"{u}lich, Germany \\
TRISO & Tri-structural Isotropic (coated fuel particle) \\
VHTGR & Very-High-Temperature Gas-cooled Reactor \\
\end{tabular}

\vspace{1.5em}
\subsubsection*{Greek Symbols}
\noindent\begin{tabular}{@{}p{0.22\linewidth} p{0.72\linewidth}@{}}
$\alpha$ & Heat transfer coefficient, $\mathrm{W}{\cdot}\mathrm{m}^{-3}{\cdot}\mathrm{K}^{-1}$ \\
$\beta$ & Total delayed neutron fraction \\
$\beta_i$ & Delayed neutron fraction of precursor group $i$ \\
$\Delta$ & Temporal interval $\Delta = t_{n+1} - t_n$, s \\
$\delta\mathbf{x}$ & Newton correction step \\
$\boldsymbol{\delta}_{\mathrm{LO}}$ & Zero-order correction in NLE-EL \\
$\epsilon$ & Emissivity \\
$\varepsilon$ & Porosity; generic convergence tolerance \\
$\varepsilon_{\mathrm{lin}}$ & Linear (GMRES) convergence tolerance ($10^{-8}$) \\
$\zeta$ & Control rod insertion fraction ($0 \le \zeta \le 1$) \\
$\lambda$ & Thermal conductivity, $\mathrm{W}{\cdot}\mathrm{m}^{-1}{\cdot}\mathrm{K}^{-1}$ \\
$\lambda_i$ & Decay constant of precursor group $i$, $\mathrm{s}^{-1}$ \\
$\lambda_{\mathrm{eff},b}$ & Effective pebble-bed thermal conductivity, $\mathrm{W}{\cdot}\mathrm{m}^{-1}{\cdot}\mathrm{K}^{-1}$ \\
$\nu$ & Average number of neutrons emitted per fission \\
$\rho$ & Density, $\mathrm{kg}{\cdot}\mathrm{m}^{-3}$ \\
$\sigma$ & Stefan--Boltzmann constant, $5.67\times10^{-8}$\,$\mathrm{W}{\cdot}\mathrm{m}^{-2}{\cdot}\mathrm{K}^{-4}$ \\
$\Sigma$ & Macroscopic cross-section, $\mathrm{m}^{-1}$ \\
$\tau$ & Armijo condition parameter ($\tau = 10^{-4}$) \\
$\phi_g$ & Neutron scalar flux in energy group $g$, $\mathrm{m}^{-2}{\cdot}\mathrm{s}^{-1}$ \\
$\chi_g$ & Fission spectrum (fraction into group $g$) \\
$\Omega$ & TRISO particle overheating parameter, $\mathrm{K}{\cdot}\mathrm{m}^{3}{\cdot}\mathrm{W}^{-1}$ \\
\end{tabular}

\vspace{1.5em}
\subsubsection*{Latin Symbols}
\noindent\begin{tabular}{@{}p{0.22\linewidth} p{0.72\linewidth}@{}}
$C_i$ & Delayed neutron precursor concentration, $\mathrm{m}^{-3}$ \\
$c_p$ & Specific heat capacity, $\mathrm{J}{\cdot}\mathrm{kg}^{-1}{\cdot}\mathrm{K}^{-1}$ \\
$D_g$ & Neutron diffusion coefficient (group $g$), m \\
$\mathbf{F}(\mathbf{x})$ & Nonlinear residual vector \\
$f_k$ & Fission power fraction of pebble batch $k$ \\
$G$ & Number of neutron energy groups \\
$\mathbf{J}$ & Jacobian matrix \\
$\mathbf{J}_{\mathrm{A}}, \mathbf{J}_{\mathrm{B}}$ & A-part (sparse) and B-part (dense) Jacobian components \\
$k_{\mathrm{eff}}$ & Effective multiplication factor \\
$\dot{m}$ & Gas mass flow rate, $\mathrm{kg}{\cdot}\mathrm{s}^{-1}$ \\
$N$ & Total number of co-existing pebble batches \\
$p$ & Pressure, Pa \\
$p_k$ & Volume fraction of pebble batch $k$ \\
$P_{\mathrm{fis}}$ & Total nuclear fission power, W \\
$\dot{q}'''$ & Volumetric heat source density, $\mathrm{W}{\cdot}\mathrm{m}^{-3}$ \\
$R$ & Pebble radius, m \\
$T_{\mathrm{s}}, T_{\mathrm{g}}$ & Macroscopic solid and gas temperature, $^\circ\mathrm{C}$ \\
$T_{\mathrm{fue}}$ & Representative fuel kernel temperature, $^\circ\mathrm{C}$ \\
$T_{\mathrm{mod}}$ & Representative moderator temperature, $^\circ\mathrm{C}$ \\
$t$ & Time, s \\
$\Delta t$ & Time step size, s \\
$U, V, W$ & Radial, axial, azimuthal velocity components, $\mathrm{m}{\cdot}\mathrm{s}^{-1}$ \\
$\mathbf{x}$ & Global solution vector \\
$\mathbf{x}_{\mathrm{neut}}, \mathbf{x}_{\mathrm{ther}}, \mathbf{x}_{\mathrm{circ}}$ & Neutronic, thermal-hydraulic, and primary circuit sub-vectors \\
$v_g$ & Neutron velocity (group $g$), $\mathrm{m}{\cdot}\mathrm{s}^{-1}$ \\
\end{tabular}

\vspace{1.5em}
\subsubsection*{Subscripts}
\noindent\begin{tabular}{@{}p{0.22\linewidth} p{0.72\linewidth}@{}}
$b$, $k$, $m$ & Pebble batch indices \\
$\mathrm{circ}$ & Primary circuit \\
$\mathrm{fue}$ & Fuel kernel \\
$g$, $g'$ & Gas/coolant; neutron energy group indices \\
$i$ & Delayed neutron precursor group index (1--6) \\
$\mathrm{mod}$ & Moderator \\
$\mathrm{neut}$ & Neutronic field \\
$s$ & Macroscopic solid field \\
$\mathrm{ther}$ & Thermal-hydraulic field \\
$0$ & Initial / steady-state / reference value \\
\end{tabular}

\section*{Acknowledgments}
\phantomsection
\addcontentsline{toc}{section}{Acknowledgments}

\noindent This work was supported by the Nuclear Technology R\&D Program (No. HNKF202307(60)), National Natural Science Foundation of China 12275150, National Key R\&D Program of China number 2022YFB1903000, Beijing Natural Science Foundation number 1212012, and Research Project of China National Nuclear Corporation. The authors gratefully acknowledge the contributions of the TAIHANG development team at INET, Tsinghua University. 

\phantomsection
\addcontentsline{toc}{section}{References}
\bibliographystyle{style/ans_js}
\bibliography{bibliography}

\end{document}